\documentclass[%
 reprint,
 amsmath,amssymb,
 aps,
 prxquantum,
 superscriptaddress,
 nofootinbib,
 floatfix,
 longbibliography
]{revtex4-2}

\usepackage{amsthm}
\usepackage{graphicx}
\usepackage{dcolumn}
\usepackage{bm}
\usepackage{hyperref}
\usepackage{mathtools}
\usepackage{booktabs}
\usepackage{braket}
\usepackage{amssymb}
\usepackage{xcolor}

\newtheorem{theorem}{Theorem}
\newtheorem{lemma}[theorem]{Lemma}

\newtheorem{proposition}[theorem]{Proposition}
\newtheorem{conjecture}[theorem]{Conjecture}
\newtheorem{problem}[theorem]{Problem}

\newcommand{\Per}{\mathrm{Per}}

\newcommand{\Haf}{\mathrm{Haf}}

\newcommand{\poly}{\mathrm{poly}}
\newcommand{\unif}{\mathrm{Unif}}

\begin{document}

\preprint{APS/123-QED}

\title{Approximate Sampling Hardness of Ising Spin Dynamics at Polynomially Short Times}

\author{Minhyeok Kang}
\affiliation{SKKU Advanced Institute of Nanotechnology (SAINT), Sungkyunkwan University, Suwon 16419, Republic of Korea}

\author{Joonsuk Huh}
\email{joonsukhuh@gmail.com}
\affiliation{Department of Chemistry, Yonsei University, Seoul 03722, Republic of Korea}
\affiliation{Department of Quantum Information, Yonsei University, Incheon 21983, Republic of Korea}
\affiliation{Department of Computational Science and Engineering, Yonsei
University, Seoul 03722, Republic of Korea}

\date{\today}

\begin{abstract}
We show the conditional approximate sampling hardness of Ising spin dynamics at polynomially short times in the average case over i.i.d.\ real Gaussian coupling strengths. For \(2n\) spins starting from the all-up state, the suitably rescaled output probability of a state with \(m\) down-spins in each group for the balanced bipartite case, or of a state with \(2m\) down-spins for the general case, at time \(t = O((mn)^{-1/2})\) estimates the squared permanent or the squared hafnian, respectively, within additive error of a constant fraction of its mean. Based on this, under a variant of the permanent-of-Gaussians conjecture with the matrix size drawn uniformly from a window, the permanent anticoncentration conjecture and their hafnian analogues, an efficient approximate classical sampler of Ising spin dynamics at a polynomially short time within an inverse-polynomial total variation distance would collapse the polynomial hierarchy to the third level. The hard instance is hidden among these states for \(m\) in a window. We further show that the probability of obtaining a state in this window is bounded below by a constant independent of the system size for a large fraction of Gaussian coupling strengths, by computing the average and variance of the sum of the squared matrix functions over all submatrices of the same size.
\end{abstract}

\maketitle

\section{Introduction}
\label{sec:Introduction}

A quantum sampling problem is a prominent task for showing the computational power of quantum computers over classical ones. It is the task of sampling from the output distribution of a quantum system that cannot be efficiently sampled by a classical computer~\cite{Hangleiter}. Its classical intractability rests on the difference in computational complexity between estimating a classical probability and estimating a quantum probability, which arises from quantum interference~\cite{hangleiter2021thesis}. Several quantum sampling models have been proposed and demonstrated, including boson sampling~\cite{aaronson2011, Justin2013,Tillmann2013,Crespi2013,Jacques2015,Wang2017,Wang2019}, Gaussian boson sampling~\cite{hamilton2017gaussian,quesada2018,Zhong2020,ZHONG2019511,Paesani2019,li2020benchmarking,Arrazola2021,Grier2022complexity}, instantaneous quantum polynomial-time (IQP) circuits~\cite{bremner2011classical,bremner2016average}, random circuit sampling~\cite{Boixo2018,Arute2019quantum}, and quantum spin models~\cite{fefferman2017exact,park2023}.

Among them, two representative models are boson sampling~\cite{aaronson2011} and IQP circuits~\cite{bremner2011classical,bremner2016average}.
Boson sampling is based on linear optical networks, and the output probability of a collision-free photon configuration is the squared modulus of the permanent of a submatrix of the interferometer unitary, where the size of the submatrix is the number of photons~\cite{scheel2004}. The permanent is defined like the determinant but without the sign factors, and computing it is \#P-hard~\cite{Valiant1979}. An IQP circuit consists of gates diagonal in the \(z\) basis placed between two layers of Hadamard gates, and its hardness is derived from the \#P-hardness of approximating the imaginary-temperature Ising partition function~\cite{Goldberg2017,Fujii2017}.

Ising spin dynamics is one of the simplest quantum dynamics that can be implemented efficiently, and it has been realized on various quantum computing platforms~\cite{Bohnet2016,Zeiher2016,Zeiher2017,Lu2025implementing,Guo2024siteresolved,Zhang2017observation,Labuhn2016,Bernien2017,Kim2023evidence}. It is related to both models. Ising spin dynamics with \(\hat{\sigma}^x\hat{\sigma}^x\) interactions can be viewed as an IQP circuit consisting of ZZ gates whose angles are the coupling strengths multiplied by the propagation time, since applying the Hadamard gates turns the time evolution under a Hamiltonian that consists of \(\hat{\sigma}^x\) into the diagonal gates. The permanent also appears in the dynamics of quantum spin models~\cite{fefferman2017exact,park2023}. The Ising spin model maps to a graph, with spins as vertices and coupling strengths as edge weights, and the quantum interference gives the weighted sum over all perfect matchings in a subgraph of the graph~\cite{kang2026}, which is the permanent of a submatrix of the coupling matrix for a balanced bipartite graph.

Specifically, consider the balanced bipartite Ising spin model on \(2n\) spins with \(\hat{\sigma}^x\hat{\sigma}^x\) interactions instead of \(\hat{\sigma}^z\hat{\sigma}^z\). The spins are split into two groups, the first \(n\) spins and the last \(n\) spins, and each spin interacts only with spins in the other group. Starting from the all-up state, the output probability of a state with \(m\) down-spins in each group at time \(t\) is proportional to the squared permanent of an \(m \times m\) submatrix of the coupling matrix, up to a correction that depends on \(t\)~\cite{kang2026,park2023,fefferman2017exact}. Therefore, the suitably rescaled output probability estimates the squared permanent within additive error at a short propagation time, so the sampling hardness of the balanced bipartite Ising spin dynamics can be shown from the hardness of the permanent, as in boson sampling~\cite{fefferman2017exact}.

\Citet{fefferman2017exact} established the exact sampling hardness, the hardness of sampling from the ideal output distribution, of the balanced bipartite Ising spin dynamics of \(2n\) spins, where the coupling strengths are in \(\{-1,0,+1\}\). They showed that, starting from the all-down state, the output probability of the all-up state is proportional to the squared permanent of the coupling matrix up to an \(o(1)\) error at a time \(t = o(e^{-2n\ln n})\), and that estimating this output probability within a constant multiplicative factor is \#P-hard. Note that the sampling hardness also holds when starting from the all-up state and considering the output probability of the all-down state.

In experiments, however, noise is present and the output distribution deviates from the ideal one. Therefore, we have to consider the approximate sampling hardness, the hardness of sampling within a small total variation distance from the output distribution. The exact sampling hardness above cannot be extended to approximate sampling, since at an exponentially short time the probability of obtaining a state other than the initial state is exponentially small.

For boson sampling, the approximate sampling hardness was considered in the average case over Haar-random unitary matrices~\cite{aaronson2011}, and the argument rests on two properties. First, when the number of optical modes is sufficiently large compared to the number of photons, the submatrices of a Haar-random unitary matrix are approximately complex-valued Gaussian. Second, as linear optical networks preserve the number of photons, the output probability of every collision-free photon configuration is the squared modulus of the permanent of a submatrix of the same size, so a Gaussian matrix can be hidden among these configurations. This property is called the hiding property, and it prevents a classical sampler from concentrating its error on a chosen configuration. From these properties, an efficient approximate classical sampler within an inverse-polynomial total variation distance would estimate the squared modulus of the permanent of a Gaussian matrix within the third level of the polynomial hierarchy~\cite{Stockmeyer1983}. This estimation is \#P-hard under the hardness conjecture and the anticoncentration conjecture on the permanents of Gaussian matrices, so the polynomial hierarchy would collapse to the third level~\cite{toda1991}, which is believed to be false. Moreover, when the number of optical modes is sufficiently large compared to the number of photons, a collision-free photon configuration is obtained with high probability.

For IQP circuits, the approximate sampling hardness was shown in the average case over constant rotation angles chosen uniformly at random~\cite{bremner2016average}, which correspond to Ising spin dynamics at a propagation time \(t = \Theta(1)\). At short propagation times, the output distribution is concentrated on the states with a small number of down-spins and does not anticoncentrate over all spin states, so the argument based on the Ising partition function does not directly apply, and the approximate sampling hardness can instead be considered from the permanent, as in boson sampling.

For quantum spin dynamics, \citet{park2023} considered the approximate sampling hardness based on the permanent, including the balanced bipartite Ising spin dynamics, in the average case over i.i.d.\ real Gaussian coupling strengths. In this case, the output probability of a state with \(m\) down-spins in each group is related to the squared permanent of an \(m \times m\) real-valued Gaussian matrix. However, in contrast to boson sampling, the balanced bipartite Ising spin dynamics does not conserve the number of down-spins, and the matrix size depends on this number. Therefore, the hiding property holds only among the states with the same number of down-spins, and not over all spin states. \Citet{park2023} considered \(m = n/2\) and introduced conjectures on the output probabilities for the approximate sampling hardness.

In this paper, we show the conditional approximate sampling hardness of Ising spin dynamics in the average case over i.i.d.\ real Gaussian coupling strengths. In the balanced bipartite Ising spin dynamics, we show that the suitably rescaled output probability of any fixed spin state with \(m\) down-spins in each group estimates the squared permanent of an \(m \times m\) Gaussian matrix within additive error at time \(t = O((mn)^{-1/2})\). For a single \(m\), the probability of obtaining a state with \(m\) down-spins in each group decreases as the system size increases. However, we show that there are a window of \(m\) and a corresponding polynomially short propagation time at which this estimation holds for every \(m\) in the window, and at which the probability of obtaining a state whose number of down-spins in each group lies in the window is bounded below by a constant for a large fraction of Gaussian coupling strengths. We thus extend the hiding property over the window by choosing \(m\) uniformly at random from the window, drawing an \(m \times m\) Gaussian matrix, and hiding the matrix among the states with \(m\) down-spins in each group. Therefore, we extend the hardness conjecture on the permanents of Gaussian matrices by allowing the matrix size to be chosen uniformly from the window, instead of introducing conjectures on the output probabilities. As a result, we show that if there is an efficient approximate classical sampler of the balanced bipartite Ising spin dynamics at a polynomially short time within an inverse-polynomial total variation distance, the polynomial hierarchy collapses to the third level under the window version of the hardness conjecture and the anticoncentration conjecture on the permanents of Gaussian matrices.

We then turn to the Ising spin dynamics on a general graph. In this case the permanent is replaced by the hafnian, the weighted sum over all perfect matchings of the graph, which is also \#P-hard to compute since it contains the permanent as a special case~\cite{Valiant1979,bjorklund2019faster}. The hafnian plays the same role in Gaussian boson sampling~\cite{hamilton2017gaussian} as the permanent does in boson sampling. The i.i.d.\ real Gaussian coupling strengths form a real symmetric Gaussian matrix with zero diagonal, and the same argument applies with the hafnian analogues of the conjectures. Therefore, the approximate sampling hardness of Ising spin dynamics is not restricted to the balanced bipartite structure.

\begin{figure*}
\includegraphics[width=\textwidth]{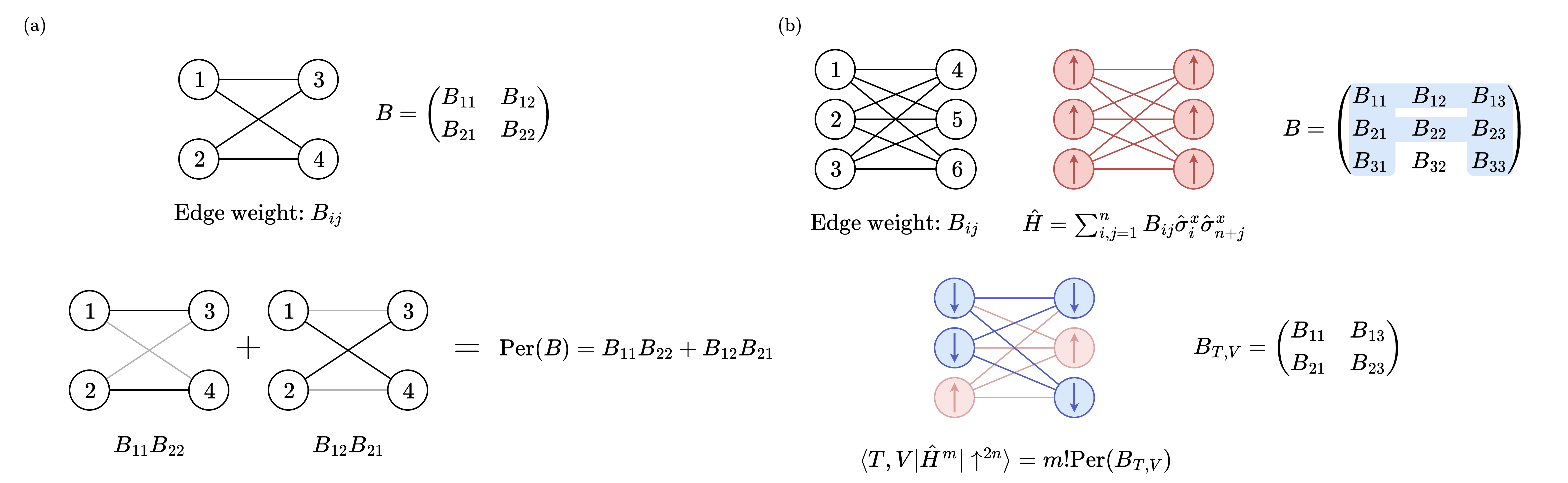}
\caption{(a) The permanent as the weighted sum over all perfect matchings of the balanced bipartite graph, for \(n = 2\). (b) Balanced bipartite Ising spin model for \(n = 3\). Top: the balanced bipartite graph with edge weights \(B_{ij}\) between the \(i\)th and \((n+j)\)th vertices, the corresponding spins in the all-up state, and the coupling matrix \(B\). Bottom: for \(T = \{1,2\}\) and \(V = \{1,3\}\), the spin state \(\ket{T,V}\) and the submatrix \(B_{T,V}\).}
\label{fig:perm}
\end{figure*}

\section{Main results}

\label{sec:main}

\subsection{Setup for balanced bipartite Ising spin dynamics}
\label{subsec:setup}

Consider the balanced bipartite Ising spin model on \(2n\) spins. The spins are split into two groups, the first \(n\) spins and the last \(n\) spins, and each spin interacts only with spins in the other group. The Hamiltonian is
\begin{align}
    \label{eqn:balanced_ham}
    \hat{H} = \sum_{i,j=1}^n B_{ij}\hat{\sigma}_i^x\hat{\sigma}_{n+j}^x,
\end{align}
where \(B_{ij}\) is the coupling strength between the \(i\)th and \((n+j)\)th spins. The model thus corresponds to a balanced bipartite graph on \(2n\) vertices, with spins as vertices and coupling strengths as edge weights, and the coupling matrix \(B \in \mathbb{R}^{n \times n}\) is the biadjacency matrix of the graph.

Each term in the Hamiltonian flips one spin in each group and contributes a factor \(B_{ij}\), so \(\hat{H}^k\) flips at most \(2k\) spins. We denote up- and down-spin states by \(\ket{\uparrow}\) and \(\ket{\downarrow}\), respectively. For two subsets \(T,V \subseteq [n]\), we write \(\ket{T,V}\) for the spin state in which the spins \(i \in T\) of the first group and spins \(n+j\) for \(j \in V\) of the second group are down, and all other spins are up. For \(|T|=|V|=m\), define \(\mu_k := \braket{T,V|\hat{H}^k | \uparrow^{2n}}\). Then \(\mu_k =0\) for \(k <m\) or \(k - m\) odd, and
\begin{align}
    \label{eqn:mu_perm}
    \mu_m = m!\Per(B_{T,V}),
\end{align}
where \(\Per(B_{T,V})\) is the permanent of the submatrix \(B_{T,V}\) of \(B\) with rows in \(T\) and columns in \(V\). Hence \(\mu_m\) gives the permanent of the subgraph induced by \(T\) in the first group and \(V\) in the second group, and it is the lowest-order term of the transition amplitude
\begin{gather}
    f_{\ket{T,V}}(t) := \braket{T,V|e^{-i\hat{H}t}|\uparrow^{2n}}\nonumber\\
    \label{eqn:balanced_ft}
    = (-it)^m\Per(B_{T,V}) + \sum_{\alpha=1}^\infty\frac{(-it)^{m+2\alpha}\mu_{m+2\alpha}}{(m+2\alpha)!}.
\end{gather}
The output probability is therefore
\begin{gather}
    p_{\ket{T,V}}(t) := |f_{\ket{T,V}}(t)|^2 
    = t^{2m}\left[\Per(B_{T,V})^2 + O(t^2)\right],
    \label{eqn:balanced_pt}
\end{gather}
that is, the output probability is proportional to the squared permanent up to a correction of relative order \(t^2\). The derivations are given in Appendix~\ref{subapp:balanced_setup}. Figure~\ref{fig:perm} shows the permanent, the balanced bipartite Ising spin model, and the spin state \(\ket{T,V}\).

\subsection{Output probability as an additive estimator of the squared permanent}
\label{subsec:balanced_prob}

We first show that the suitably rescaled output probability at a polynomially short time estimates the squared permanent within additive error in the average case, where the coupling matrix is a real Gaussian matrix \(B \sim \mathcal{N}(0,1)^{n \times n}\).

For the spin state \(\ket{T,V}\) with \(|T|=|V|=m\), instead of the lowest-order term \((-it)^m\Per(B_{T,V})\) of the transition amplitude, we consider its rescaled version \(\tilde{a}_{\ket{T,V}}(t) := e^{-n^2t^2/2}(-it)^m\Per(B_{T,V})\). The transition amplitude is then rewritten as
\begin{align}
    f_{\ket{T,V}}(t) = \tilde{a}_{\ket{T,V}}(t) + \delta \tilde{f}_{\ket{T,V}}(t),
\end{align}
where \(\delta \tilde{f}_{\ket{T,V}}(t):= f_{\ket{T,V}}(t) - \tilde{a}_{\ket{T,V}}(t)\), and the output probability becomes 
\begin{multline}
    p_{\ket{T,V}}(t) \\= |\tilde{a}_{\ket{T,V}}(t)|^2 + 2\mathrm{Re}\left(\tilde{a}_{\ket{T,V}}(t)^*\delta\tilde{f}_{\ket{T,V}}(t)\right)
    +|\delta \tilde{f}_{\ket{T,V}}(t)|^2.
\end{multline}
If we write \(\delta p_{\ket{T,V}}(t) := p_{\ket{T,V}}(t) - |\tilde{a}_{\ket{T,V}}(t)|^2\), then the output probability is written as
\begin{align}
    p_{\ket{T,V}}(t) &= |\tilde{a}_{\ket{T,V}}(t)|^2 + \delta p_{\ket{T,V}}(t) \nonumber\\
    &= e^{-n^2t^2}t^{2m}\Per(B_{T,V})^2 + \delta p_{\ket{T,V}}(t) \nonumber\\
    &= e^{-n^2t^2}t^{2m}\left[\Per(B_{T,V})^2 + \frac{\delta p_{\ket{T,V}}(t)}{e^{-n^2t^2}t^{2m}}\right].
\end{align}
We show that, for given \(B \sim \mathcal{N}(0,1)^{n \times n}\), together with \(\delta,\epsilon >0\), the rescaled output probability \(p_{\ket{T,V}}(t)/(e^{-n^2t^2}t^{2m})\) estimates the squared permanent \(\Per(B_{T,V})^2\) within additive error \(|\delta p_{\ket{T,V}}(t)/(e^{-n^2t^2}t^{2m})| \leq \epsilon m!\) with probability at least \(1 - \delta\) over \(B\) at a polynomially short propagation time. This is the additive estimation that defines the \(|\mathrm{GPE}|_{\pm}^2\) problem in boson sampling~\cite{aaronson2011}, and it holds for any fixed spin state \(\ket{T,V}\) with \(|T|=|V|=m\), since every submatrix of a Gaussian matrix is again a Gaussian matrix. To show this, we first have to compute the averages of the output probability and its components.

The average of \(|\tilde{a}_{\ket{T,V}}(t)|^2\) is
\begin{align}
    \mathbb{E}[|\tilde{a}_{\ket{T,V}}(t)|^2] = e^{-n^2t^2}t^{2m}m!,
\end{align}
and the average of the cross term \(\mathrm{Re}(\tilde{a}_{\ket{T,V}}(t)^*\delta \tilde{f}_{\ket{T,V}}(t))\) vanishes because of the factor \(e^{-n^2t^2/2}\). Thus, the average of the output probability is
\begin{align}
    \label{eqn:balanced_prob_main}
    \mathbb{E}[p_{\ket{T,V}}(t)] = \left(1 + g_m(t)\right)\mathbb{E}[|\tilde{a}_{\ket{T,V}}(t)|^2],
\end{align}
where \(g_m(t) :=\mathbb{E}[|\delta \tilde{f}_{\ket{T,V}}(t)|^2]/\mathbb{E}[|\tilde{a}_{\ket{T,V}}(t)|^2]\) depends on \((T,V)\) only through \(m\). Therefore \(\mathbb{E}[|\tilde{a}_{\ket{T,V}}(t)|^2]\) sets the scale of \(p_{\ket{T,V}}(t)\), and \(g_m(t)\) controls the additive error. Note that if we use the lowest-order term itself instead of its rescaled version, the average of the cross term is \((e^{-n^2t^2/2}-1)t^{2m}m!\), which is not small compared to \(\mathbb{E}[t^{2m}\Per(B_{T,V})^2] = t^{2m}m!\) unless \(t = o(1/n)\). The derivations are given in Appendix~\ref{subapp:balanced_avg}.

For \(2 \leq m \leq n\), \(g_m(t)\) is bounded above at a polynomially short time \(t = O((mn)^{-1/2})\):
\begin{lemma}[The upper bound on \(g_m(t)\)]
    \label{lemm:balanced_gt}
    Let \(2 \leq m \leq n\). For \(mnt^2 \leq \kappa < 1\), \(g_m(t)\) is bounded above by
    \begin{align}
        g_m(t) \leq \frac{\kappa^2}{1-\kappa^2}.
    \end{align}
\end{lemma}
By this lemma, we can determine the time scale at which the rescaled output probability estimates the squared permanent within additive error in the average case.

\begin{theorem}[The output probability as an additive estimator of the squared permanent]
\label{thm:balanced_prob}
Let \(2 \leq m \leq n\), let \(B \sim \mathcal{N}(0,1)^{n \times n}\), and let \(0 < \delta,\epsilon <1\) be given. For \(t \leq \sqrt{\kappa /(mn)}\) with \(\kappa \leq \sqrt{\delta^2\epsilon^2/(\delta^2\epsilon^2 + 20)}\) and a state \(\ket{T,V}\) with \(|T|=|V|=m\), the rescaled output probability \(p_{\ket{T,V}}(t)/(e^{-n^2t^2}t^{2m})\) estimates \(\Per(B_{T,V})^2\) within additive error \(\epsilon m!\) with probability at least \(1-\delta\) over \(B\). 
\end{theorem}
Therefore, for a spin state \(\ket{T,V}\) with \(|T|=|V|=m\geq 2\), the rescaled output probability estimates the squared permanent within additive error in the average case at time \(t = O((mn)^{-1/2})\). Lemma~\ref{lemm:balanced_gt} and Theorem~\ref{thm:balanced_prob} are proved in Appendix~\ref{subapp:balanced_prob}.

\subsection{Approximate sampling of balanced bipartite Ising spin dynamics}
\label{subsec:balanced_samp}
For the balanced bipartite Ising spin model with a real matrix \(B \in \mathbb{R}^{n\times n}\), the output distribution at time \(t\) is written as \(\mathcal{D}_B(t) = \{p_{\ket{T,V}}(t)\}_{T,V \subseteq [n]}\). We consider a classical algorithm \(\mathcal{S}\) that, given \(B\), the propagation time \(t\), and \(\beta>0\), samples \(\ket{T,V}\) from a distribution \(\tilde{\mathcal{D}}_B(t) = \{q_{\ket{T,V}}(t)\}_{T,V \subseteq [n]}\) whose total variation distance from \(\mathcal{D}_B(t)\) is at most \(\beta\):
\begin{align}
    \|\tilde{\mathcal{D}}_B(t) - \mathcal{D}_B(t)\| := \frac{1}{2}\sum_{T,V \subseteq [n]}|q_{\ket{T,V}}(t) - p_{\ket{T,V}}(t)| \leq \beta.
\end{align}
We refer to \(\mathcal{S}\) as a \(\beta\)-approximate sampler.

The hiding property is satisfied among the spin states \(\ket{T,V}\) with the same \(|T|=|V|=m\), because the output probability of one state is obtained from that of another by permuting the rows and columns of the coupling matrix, which leaves the distribution of \(B\) unchanged. Let \(P_m(t)\) be the probability of obtaining a state \(\ket{T,V}\) with \(|T|=|V|=m\):
\begin{align}
    P_m(t) := \sum_{|T|=|V|=m}p_{\ket{T,V}}(t).
\end{align}
Then the average of \(P_m(t)\) is
\begin{align}
    \mathbb{E}[P_m(t)] &= \sum_{|T|=|V|=m}\mathbb{E}[p_{\ket{T,V}}(t)] \nonumber \\
    &= \left(1 + g_m(t)\right)\sum_{|T|=|V|=m}\mathbb{E}[|\tilde{a}_{\ket{T,V}}(t)|^2] \nonumber\\
    &= [1+g_m(t)]M(m,t),
\end{align}
where \(M(m,t) := \sum_{|T|=|V|=m}\mathbb{E}[|\tilde{a}_{\ket{T,V}}(t)|^2]\). Therefore, \(M(m,t)\) sets the scale of \(P_m(t)\) and \(g_m(t)\) gives the relative correction of \(P_m(t)\). \(M(m,t)\) is written as
\begin{multline}
    M(m,t) = \sum_{|T|=|V|=m}\mathbb{E}[|\tilde{a}_{\ket{T,V}}(t)|^2] = \binom{n}{m}^2e^{-n^2t^2}t^{2m}m! \\
    = e^{-\lambda}\frac{\lambda^m}{m!}\prod_{j=0}^{m-1}\left(1- \frac{j}{n}\right)^2,
\end{multline}
where \(\lambda = n^2t^2\). By Theorem~\ref{thm:balanced_prob}, the rescaled output probability of \(\ket{T,V}\) with \(|T|=|V|=m\) estimates the squared permanent of an \(m \times m\) Gaussian matrix for the propagation time \(t\) satisfying \(mnt^2 \leq \kappa\) with \(\kappa \leq \sqrt{\delta^2\epsilon^2/(\delta^2\epsilon^2+20)}\). Since \(M(m,t)\) contains the Poisson probability of \(m\) with mean \(\lambda\), it is maximized near \(m = \lambda\) and the scale is of order \(1/\sqrt{\lambda}\). At \(m = \lambda\), the condition \(mnt^2 \leq \kappa\) reads \(m^2/n \leq \kappa\), so \(m\) can be as large as \(\sqrt{\kappa n}\), where the scale of \(P_m(t)\) is of order \((\kappa n)^{-1/4}\), which decreases as the system size increases. If a Gaussian matrix is hidden only among the states with this \(m\), the tolerable total variation distance is reduced by a factor of the same order.

Since the Poisson distribution has standard deviation \(\sqrt{\lambda}\), the sum of \(M(m,t)\) over \(m\) in the window \(|m - \lambda| \leq \sqrt{\lambda}\) is of constant order. To use this window, the hiding property must hold across different \(m\). However, since different \(m\) give different structures of the output probability, the hiding property based on the permutation symmetry does not extend across different \(m\).

We therefore extend the hiding property across different \(m\) by hiding a Gaussian matrix whose size is chosen uniformly in the window. We set the propagation time \(t\) such that the rescaled output probability of any fixed spin state \(\ket{T,V}\) with \(|T|=|V|=m\) and \(|m -\lambda|\leq \sqrt{\lambda}\) estimates the squared permanent of an \(m \times m\) Gaussian matrix within additive error. We then choose \(m\) uniformly in the window, and hide an \(m \times m\) Gaussian matrix in the state \(\ket{T,V}\) with \((T,V)\) chosen uniformly among pairs with \(|T|=|V|=m\). Since the sampler receives only \(B\), which is an \(n \times n\) Gaussian matrix regardless of the choice of \((m,T,V)\), it cannot concentrate its error on the chosen state. We introduce the window version of the \(|\mathrm{GPE}|_{\pm}^2\) problem, that is, the additive estimation of the squared permanent of a Gaussian matrix whose size is chosen uniformly in the window:

\begin{problem}[Window version of \(|\mathrm{GPE}|_\pm^2\)]
    \label{prob:ch3_window_GPE_pm}
Let \(I \subseteq [n]\) be nonempty with \(\min I \geq cn^d\) for some constants \(c,d >0\). Given \(m\) drawn uniformly from \(I\), \(X \sim \mathcal{N}(0,1)^{m \times m}\), together with \(\delta, \epsilon >0\), estimate \(\Per(X)^2\) to within additive error \(\pm \epsilon m!\), with probability at least \(1-\delta\) over \(m\) and \(X\), in \(\poly(n,1/\epsilon,1/\delta)\) time. 
\end{problem}

Now, we set parameters. Let \(0 < \kappa <1\) be given, where \(\kappa\) may depend on \(n\) as long as \(\sqrt{\kappa n} \geq cn^{d}\) for some constants \(c,d>0\), and let \(\lambda>0\) be the solution of \(\lambda(\lambda+\sqrt{\lambda})/n = \kappa\):
\begin{align}
    \lambda = \sqrt{\kappa n}\left[1 - \frac{1}{2(\kappa n)^{1/4}} + O((\kappa n)^{-1/2})\right] \leq \sqrt{\kappa n},
\end{align}
and let \(t = \sqrt{\lambda}/n\), i.e., \(\lambda = n^2t^2\) so that \(mnt^2\leq \kappa\) for all \(m \leq \lambda + \sqrt{\lambda}\). We define \(I :=\{m \in \mathbb{Z} \mid |m - \lambda| \leq \sqrt{\lambda}, m \geq 2 \}\). Then, for \(\lambda \geq 4\), the size of \(I\) satisfies
\begin{align}
    2\sqrt{\lambda}-1 \leq |I| \leq 2\sqrt{\lambda}+1,
\end{align}
so that \(|I| = 2\sqrt{\lambda} + O(1)\). For \(\kappa n\) large enough that \(\lambda \geq \frac{1}{2}\sqrt{\kappa n}\) and \(\lambda \geq 4\), we have \(\min I \geq \sqrt{\kappa n}/4 \geq (c/4)n^{d}\), so the assumption of Problem~\ref{prob:ch3_window_GPE_pm} holds. The sum of \(M(m,t)\) over \(m \in I\) is bounded below by
\begin{multline}
    \sum_{m \in I}M(m,t) \geq |I|\min_{m \in I}M(m,t) \nonumber\\
    \label{eqn:balanced_sum_Mmt}
    \geq \sqrt{\frac{2}{\pi}}e^{-1/2}\left(1-\frac{\kappa}{2}\right)^2[1 + O((\kappa n)^{-1/4})].
\end{multline}

Based on this, we show that an approximate sampler for the balanced bipartite Ising spin dynamics at a polynomially short time solves the window version of \(|\mathrm{GPE}|_\pm^2\) for the window \(I\) in \(\mathrm{BPP}^{\mathrm{NP}}\):

\begin{theorem}[Approximate sampling of balanced bipartite Ising spin dynamics]
\label{thm:balanced_samp}
Let \(0<\delta,\epsilon <1\). Take \(\kappa \leq \delta\epsilon/\sqrt{321}\), which may depend on \(n\) as long as \(\sqrt{\kappa n} \geq cn^{d}\) for some constants \(c,d>0\), define \(\lambda >0\) by \(\lambda(\lambda+\sqrt{\lambda})/n=\kappa\) and \(t= \sqrt{\lambda}/n\), and let \(I = \{m \in \mathbb{Z}\mid|m-\lambda|\leq \sqrt{\lambda},m\geq2\}\), where \(\kappa n\) is large enough that \(\lambda \geq \sqrt{\kappa n}/2\) and \(\lambda \geq 4\). Suppose there exists an algorithm \(\mathcal{S}\) that, given any \(B \in \mathbb{R}^{n \times n}\), samples from a distribution \(\tilde{\mathcal{D}}_B(t)\) such that \(\|\tilde{\mathcal{D}}_B(t) - \mathcal{D}_B(t)\| \leq \beta\) with \(\beta = 5\delta\epsilon|I|\min_{m \in I}M(m,t)/84\) in \(\poly(n,1/\beta)\) time. Then Problem~\ref{prob:ch3_window_GPE_pm} with \((I,\delta,\epsilon)\) is solvable in \(\mathrm{BPP}^{\mathrm{NP}}\).
\end{theorem}
Note that, by Eq.~\eqref{eqn:balanced_sum_Mmt}, 
\begin{align}
    \beta \geq \frac{5}{84}\delta\epsilon\sqrt{\frac{2}{\pi}}e^{-1/2}\left(1-\frac{\kappa}{2}\right)^2[1+O((\kappa n)^{-1/4})],
\end{align}
where the right-hand side is at least \(0.027\delta\epsilon[1 + O((\kappa n)^{-1/4})]\) for \(\kappa \leq 1/\sqrt{321} \leq 1/17\). Therefore, the tolerable total variation distance depends only on \(\delta\epsilon\).

Furthermore, we show that the probability of obtaining a state in the window is bounded below by a constant independent of the system size for a large fraction of Gaussian coupling strengths. Let \(P_I(t)\) be the probability of obtaining a state \(\ket{T,V}\) with \(|T|=|V|=m\) and \(m \in I\):
\begin{align}
    P_I(t) = \sum_{m \in I}\sum_{|T|=|V|=m} p_{\ket{T,V}}(t)=:\sum_{m \in I}P_m(t).
\end{align}

\begin{theorem}[Lower bound of \(P_I(t)\)]
    \label{thm:balanced_lower_prob}
    Let \(B \sim \mathcal{N}(0,1)^{n \times n}\), and let \(\kappa, \lambda, t\) and \(I\) be as in Theorem~\ref{thm:balanced_samp}. Then
    \begin{align}
        P_I(t) \geq 0.117[1+O((\kappa n)^{-1/4})]
    \end{align}
    with probability at least \(0.9 - 68|I|/(25n)\) over \(B\).
\end{theorem}
Theorems~\ref{thm:balanced_samp} and \ref{thm:balanced_lower_prob} are proved in Appendix~\ref{subapp:balanced_approx_samp}.

\subsection{Approximate sampling hardness of balanced bipartite Ising spin dynamics}
\label{subsec:approx_hard}

In boson sampling~\cite{aaronson2011}, the approximate sampling hardness has been established by introducing two conjectures on the permanents of Gaussian matrices, the \emph{Permanent-of-Gaussians conjecture} (PGC) and the \emph{Permanent-Anti-Concentration conjecture} (PACC), and showing that the \(|\mathrm{GPE}|_\pm^2\) problem is \#P-hard under these conjectures, so that an efficient approximate classical sampler would collapse the polynomial hierarchy to the third level.

\Citet{aaronson2011} introduced the \(\mathrm{GPE}_\times\) problem, which is the estimation of \(\Per(X)\) within multiplicative error, and PGC is the conjecture that the \(\mathrm{GPE}_\times\) problem is \#P-hard. Under PACC, the \(\mathrm{GPE}_\times\) problem reduces to the \(|\mathrm{GPE}|_\pm^2\) problem in polynomial time, and thus by PGC, the \(|\mathrm{GPE}|_\pm^2\) problem is \#P-hard.

We first introduce the window version of \(\mathrm{GPE}_\times\). The standard PGC~\cite{aaronson2011} is for the permanent of a complex Gaussian matrix of a given size, with \(\delta\) and \(\epsilon\) given as inputs. Here we consider the multiplicative error estimation of the squared permanent of a real Gaussian matrix, where \(m\) is chosen uniformly from \(I\) and \(\delta\) and \(\epsilon\) are constants.
\begin{problem}[Window version of \(|\mathrm{GPE}|_\times^2\)]
    \label{prob:ch3_window_GPE_times}
Let \(I \subseteq [n]\) be nonempty with \(\min I \geq cn^d\) for some constants \(c,d >0\). Given \(m\) drawn uniformly from \(I\), \(X \sim \mathcal{N}(0,1)^{m \times m}\), together with \(\delta, \epsilon >0\), estimate \(\Per(X)^2\) to within \(\pm \epsilon \Per(X)^2\), with probability at least \(1-\delta\) over \(m\) and \(X\), in \(\poly(n,1/\epsilon,1/\delta)\) time.
\end{problem}

The conjecture corresponding to PGC is the \emph{window version of the Squared-Permanent-of-Gaussians conjecture} (SPGC):
\begin{conjecture}[Window version of SPGC]
    \label{conj:SPGC}
    There exist constants \(0<\delta,\epsilon<1\) such that the window version of \(|\mathrm{GPE}|_\times^2\) (Problem~\ref{prob:ch3_window_GPE_times}) with \((I,\delta,\epsilon)\) is \#P-hard for every window of the form \(I = \{m \in \mathbb{Z} \mid |m-\lambda| \leq \sqrt{\lambda},\, m \geq 2\} \subseteq [n]\) with \(\lambda \geq cn^{d}\) for some constants \(c,d>0\).
\end{conjecture}

We use the real Gaussian analogue of Aaronson and Arkhipov's PACC~\cite{aaronson2011}:
\begin{conjecture}[PACC]
    \label{conj:real_PACC}
    There exists a polynomial \(p\) such that for all \(n\) and \(\delta >0\),
    \begin{align}
        \underset{X \sim \mathcal{N}(0,1)^{n \times n}}{\mathrm{Pr}}\left[|\Per(X)| < \frac{\sqrt{n!}}{p(n,1/\delta)}\right] < \delta.
    \end{align}
\end{conjecture}

As evidence for Conjecture~\ref{conj:SPGC}, we show in Appendix~\ref{subapp:balanced_evidence} that, for \(m\) drawn uniformly from \(I\) and \(X \sim \mathcal{N}(0,1)^{m \times m}\), computing \(\Per(X)^2\) exactly with probability at least \(3/4 + 1/\poly(n)\) is \#P-hard. This supports the conjecture only for exact computation, and the hardness of the estimation within multiplicative error remains a conjecture, as in boson sampling~\cite{aaronson2011}. For PACC, a proof of the anticoncentration conjecture for the permanent has recently been reported~\cite{koehler2026anti}.

We then show that Problem~\ref{prob:ch3_window_GPE_times} reduces to Problem~\ref{prob:ch3_window_GPE_pm} with smaller error bounds, under Conjecture~\ref{conj:real_PACC}.

\begin{lemma}
    \label{lemm:balanced_add}
    Let \(I \subseteq [n]\) be nonempty with \(\min I \geq cn^d\) for some constants \(c,d >0\), and let \(0 < \delta,\epsilon <1\). Under Conjecture~\ref{conj:real_PACC}, Problem~\ref{prob:ch3_window_GPE_times} with \((I,\delta,\epsilon)\) reduces to Problem~\ref{prob:ch3_window_GPE_pm} with \((I,\delta/2,\epsilon/\eta)\), where \(\eta = \max_{m \in I}p(m,2/\delta)^2\) and \(p\) is the polynomial in Conjecture~\ref{conj:real_PACC}. Moreover, if Conjecture~\ref{conj:SPGC} also holds, \(\delta\) and \(\epsilon\) are the constants in it, and \(I\) is a window of the form in it, Problem~\ref{prob:ch3_window_GPE_times} with \((I,\delta,\epsilon)\) is \#P-hard, and therefore so is Problem~\ref{prob:ch3_window_GPE_pm} with \((I,\delta/2,\epsilon/\eta)\).
\end{lemma}

We first consider the case where a Gaussian matrix is hidden only among the states with a single \(m\).
\begin{proposition}
\label{prop:balanced}
    Let \(I = \{m\}\) with \(m \geq cn^d\) for some constants \(c,d>0\). Suppose that Problem~\ref{prob:ch3_window_GPE_times} with \((I,\delta,\epsilon)\) is \#P-hard for some constants \(0<\delta,\epsilon<1\), and that Conjecture~\ref{conj:real_PACC} holds. Let \(\eta = p(m,2/\delta)^2\), where \(p\) is the polynomial in Conjecture~\ref{conj:real_PACC}, and let \(t = \sqrt{m}/n\). For \(m^2/n \leq \delta\epsilon/(2\sqrt{321}\eta)\), if there is a polynomial-time classical algorithm \(\mathcal{S}\) that, given any \(B \in \mathbb{R}^{n \times n}\), samples from a distribution \(\tilde{\mathcal{D}}_B(t)\) with \(\|\tilde{\mathcal{D}}_B(t) - \mathcal{D}_B(t)\| \leq \beta\) for \(\beta = 5\delta\epsilon M(m,t)/(168\eta)\), the polynomial hierarchy collapses to the third level.
\end{proposition}
Since \(\lambda = n^2t^2 = m\), \(M(m,t)\) is of order \(m^{-1/2}\). Therefore, the scale of \(P_m(t)\), the probability of obtaining a state with this \(m\), is of order \(m^{-1/2}\), which decreases as the system size increases, and \(\beta\) is reduced by a factor of the same order. In contrast, with the window, the probability of obtaining a state in the window is bounded below by a constant (Theorem~\ref{thm:balanced_lower_prob}), and \(M(m,t)\) in \(\beta\) is replaced by \(|I|\min_{m \in I}M(m,t)\), which is of constant order.

Lemma~\ref{lemm:balanced_add} implies that, for given \(\epsilon >0\), the approximate sampling hardness of the balanced bipartite Ising spin dynamics is obtained for the additive error bound \(\epsilon/\eta\), which is polynomially small in the system size. Replacing \((\delta,\epsilon)\) in Theorem~\ref{thm:balanced_samp} by \((\delta/2,\epsilon/\eta)\) makes \(\kappa\), the propagation time, and the tolerable total variation distance polynomially small. Nevertheless, \(\kappa n\) still grows polynomially in the system size, so the approximate sampling hardness of the balanced bipartite Ising spin dynamics holds at polynomially short times.

\begin{theorem}[Approximate sampling hardness of balanced bipartite Ising spin dynamics]
    \label{thm:balanced_hardness}
    Suppose that Conjectures~\ref{conj:SPGC} and \ref{conj:real_PACC} hold. Then there exist a polynomially short propagation time \(t\) and an inverse-polynomial \(\beta\) such that, if there is a polynomial-time classical algorithm \(\mathcal{S}\) that, given any \(B \in \mathbb{R}^{n \times n}\), samples from a distribution \(\tilde{\mathcal{D}}_B(t)\) with \(\|\tilde{\mathcal{D}}_B(t) - \mathcal{D}_B(t)\| \leq \beta\), the polynomial hierarchy collapses to the third level.
\end{theorem}

Note that Theorem~\ref{thm:balanced_lower_prob} still holds in this regime, so \(P_I(t)\) remains of constant order. Lemma~\ref{lemm:balanced_add}, Proposition~\ref{prop:balanced}, and Theorem~\ref{thm:balanced_hardness} are proved in Appendix~\ref{subapp:balanced_add}.

\subsection{General Ising spin dynamics: hafnian}
\label{subsec:general}

\begin{figure*}
\includegraphics[width=\textwidth]{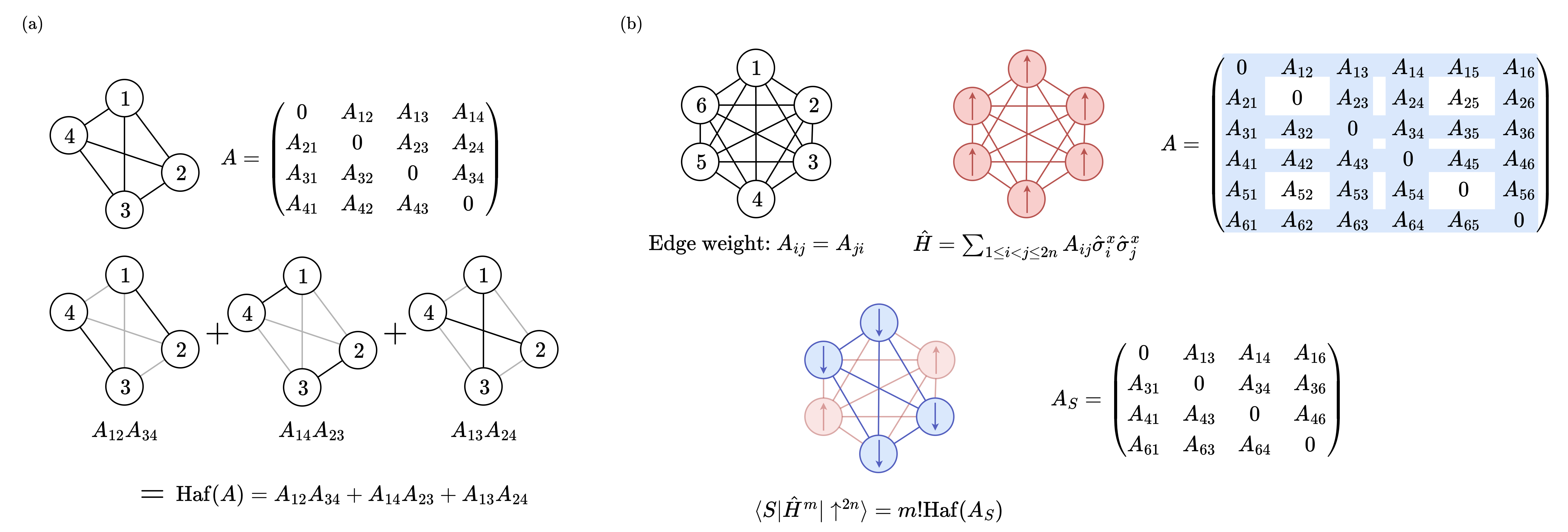}
\caption{(a) The hafnian as the weighted sum over all perfect matchings of the graph, for \(2n = 4\). (b) General Ising spin model for \(2n = 6\). Top: the graph with edge weights \(A_{ij}\), the corresponding spins in the all-up state, and the coupling matrix \(A\). Bottom: for \(S = \{1,3,4,6\}\), the spin state \(\ket{S}\) and the submatrix \(A_S\).}
\label{fig:haf}
\end{figure*}

The Hamiltonian of the general Ising spin model on \(2n\) spins is
\begin{align}
    \label{eqn:general_ham}
    \hat{H} = \sum_{1 \leq i < j \leq 2n}A_{ij}\hat{\sigma}_i^x\hat{\sigma}_j^x = \frac{1}{2}\sum_{\substack{i,j=1 \\ i \neq j}}^{2n}A_{ij}\hat{\sigma}_i^x\hat{\sigma}_j^x,
\end{align}
where the coupling matrix \(A\) is a real symmetric matrix with zero diagonal, the adjacency matrix of the corresponding graph. For \(S \subseteq [2n]\) with \(|S|=2m\), we write \(\ket{S}\) for the state in which the spins in \(S\) are down and all other spins are up. Let \(\mu_k := \braket{S|\hat{H}^k|\uparrow^{2n}}\). Then \(\mu_k = 0\) for \(k<m\) and
\begin{align}
    \label{eqn:mu_haf}
    \mu_m = m!\Haf(A_S),
\end{align}
where \(A_S\) is the \(2m \times 2m\) submatrix of \(A\) with rows and columns in \(S\) (see Appendix~\ref{subapp:general_setup}). Note that the balanced bipartite case is recovered by
\begin{align}
    A = \begin{pmatrix} O_n & B \\ B^\top & O_n\end{pmatrix},
\end{align}
where \(O_n\) is the \(n \times n\) zero matrix, for which \(\Haf(A) = \Per(B)\). Figure~\ref{fig:haf} shows the hafnian, the general Ising spin model, and the spin state \(\ket{S}\).

In the average case, the coupling matrix is a real symmetric Gaussian matrix with zero diagonal \(A \sim \mathcal{N}_{\mathrm{sym}}(0,1)^{2n \times 2n}\): \(A_{ij}=A_{ji} \sim \mathcal{N}(0,1)\) for \(i \neq j\) and \(A_{ii} = 0\). As in the balanced bipartite case, we consider \(\tilde{a}_{\ket{S}}(t) := e^{-(2n^2-n)t^2/2}(-it)^m \Haf(A_S)\). The transition amplitude \(f_{\ket{S}}(t) := \braket{S|e^{-i\hat{H}t}|\uparrow^{2n}}\) is then written as
\begin{align}
    f_{\ket{S}}(t) = \tilde{a}_{\ket{S}}(t) + \delta \tilde{f}_{\ket{S}}(t),
\end{align}
where \(\delta \tilde{f}_{\ket{S}}(t) := f_{\ket{S}}(t) - \tilde{a}_{\ket{S}}(t)\), and its output probability is \(p_{\ket{S}}(t) := |f_{\ket{S}}(t)|^2\). The average of the output probability is written as
\begin{align}
    \label{eqn:general_prob_main}
    \mathbb{E}[p_{\ket{S}}(t)] = (1+g_m(t))\mathbb{E}[|\tilde{a}_{\ket{S}}(t)|^2],
\end{align}
where \(g_m(t) := \mathbb{E}[|\delta \tilde{f}_{\ket{S}}(t)|^2]/\mathbb{E}[|\tilde{a}_{\ket{S}}(t)|^2]\) depends on \(S\) only through \(m\) (see Appendix~\ref{subapp:general_avg}). We have the hafnian analogue of Theorem~\ref{thm:balanced_prob}:

\begin{theorem}[The output probability as an additive estimator of the squared hafnian]
\label{thm:general_prob}
Let \(2 \leq m \leq n\), let \(A \sim \mathcal{N}_{\mathrm{sym}}(0,1)^{2n \times 2n}\), and let \(0 < \delta,\epsilon <1\) be given. For \(t \leq \sqrt{\kappa/[(2m+1)n]}\) with \(\kappa \leq \delta^2\epsilon^2/(\delta^2\epsilon^2 + 20)\) and a state \(\ket{S}\) with \(|S|=2m\), the rescaled output probability \(p_{\ket{S}}(t)/(e^{-(2n^2-n)t^2}t^{2m})\) estimates \(\Haf(A_S)^2\) within additive error \(\epsilon (2m-1)!!\) with probability at least \(1-\delta\) over \(A\).
\end{theorem}
This theorem is proved in Appendix~\ref{subapp:proof_thm_general}. This implies that the rescaled output probability for the state \(\ket{S}\) with \(|S| = 2m\) at time \(t = O((mn)^{-1/2})\) estimates the squared hafnian \(\Haf(A_S)^2\) within additive error in the average case.

For the general Ising spin model with a real symmetric matrix with zero diagonal \(A \in \mathbb{R}^{2n \times 2n}\), the output distribution at time \(t\) is written as \(\mathcal{D}_A(t) = \{p_{\ket{S}}(t)\}_{S \subseteq [2n]}\). We consider a classical algorithm (\(\beta\)-approximate sampler) \(\mathcal{S}\) that, given \(A\), the propagation time \(t\), and \(\beta >0\), samples \(\ket{S}\) from a distribution \(\tilde{\mathcal{D}}_A(t) = \{q_{\ket{S}}(t)\}_{S \subseteq [2n]}\) whose total variation distance from \(\mathcal{D}_A(t)\) is at most \(\beta\):
\begin{align}
    \|\tilde{\mathcal{D}}_A(t) - \mathcal{D}_A(t)\| = \frac{1}{2}\sum_{S \subseteq [2n]}|q_{\ket{S}}(t) - p_{\ket{S}}(t)| \leq \beta.
\end{align}

The hiding property is satisfied among the spin states \(\ket{S}\) with the same \(|S|= 2m\), because the output probability of one state is obtained from that of another by simultaneously permuting the rows and columns of the coupling matrix, which leaves the distribution of \(A\) unchanged. Let \(P_m(t)\) be the probability of obtaining a state \(\ket{S}\) with \(|S| = 2m\):
\begin{align}
    P_{m}(t) := \sum_{|S| = 2m}p_{\ket{S}}(t).
\end{align}
The average of \(P_m(t)\) is
\begin{align}
    \mathbb{E}[P_m(t)] = (1 + g_m(t))M(m,t),
\end{align}
where \(M(m,t) := \sum_{|S| = 2m}\mathbb{E}[|\tilde{a}_{\ket{S}}(t)|^2]\). Since
\begin{align}
    M(m,t) = e^{-\lambda}\frac{\lambda^m}{m!}\cdot e^{\frac{\lambda}{2n}}\prod_{j=0}^{2m-1}\left(1 - \frac{j}{2n}\right),
\end{align}
where \(\lambda = 2n^2t^2\), \(M(m,t)\) also contains the Poisson probability of \(m\) with mean \(\lambda\), as in the balanced bipartite case. Thus the sum of \(M(m,t)\) over \(m\) in the window \(|m-\lambda|\leq \sqrt{\lambda}\) is of constant order, but the hiding property based on the permutation symmetry does not extend across different \(m\). As in the balanced bipartite case, we choose \(m\) uniformly in the window, and hide a \(2m \times 2m\) real symmetric Gaussian matrix with zero diagonal in the state \(\ket{S}\) with \(S\) chosen uniformly among subsets with \(|S| = 2m\). We introduce the hafnian analogue of Problem~\ref{prob:ch3_window_GPE_pm}:

\begin{problem}[Hafnian analogue of Problem~\ref{prob:ch3_window_GPE_pm}]
    \label{prob:general_window_pm}
Let \(I \subseteq [n]\) be nonempty with \(\min I \geq cn^d\) for some constants \(c,d >0\). Given \(m\) drawn uniformly from \(I\), \(X \sim \mathcal{N}_{\mathrm{sym}}(0,1)^{2m \times 2m}\), together with \(\delta, \epsilon >0\), estimate \(\Haf(X)^2\) to within additive error \(\pm \epsilon (2m-1)!!\), with probability at least \(1-\delta\) over \(m\) and \(X\), in \(\poly(n,1/\epsilon,1/\delta)\) time.
\end{problem}

In the general case, let \(0 < \kappa <1\) be given, where \(\kappa\) may depend on \(n\) as long as \(\sqrt{\kappa n} \geq cn^{d}\) for some constants \(c,d>0\), and let \(\lambda >0\) be the solution of \(\lambda(\lambda + \sqrt{\lambda}+ 1/2)/n = \kappa\):
\begin{align}
    \lambda = \sqrt{\kappa n}\left[1 - \frac{1}{2(\kappa n)^{1/4}} + O((\kappa n)^{-1/2})\right] \leq \sqrt{\kappa n},
\end{align}
and let \(t = \sqrt{\lambda}/(\sqrt{2}n)\), i.e., \(\lambda = 2n^2t^2\) so that \((2m+1)nt^2 \leq \kappa\) for all \(m \leq \lambda +\sqrt{\lambda}\). We define \(I :=\{m \in \mathbb{Z}\mid |m - \lambda| \leq \sqrt{\lambda}, m \geq 2 \}\). Then, for \(\lambda \geq 4\), the size of \(I\) satisfies
\begin{align}
    2\sqrt{\lambda}-1 \leq |I| \leq 2\sqrt{\lambda}+1,
\end{align}
so that \(|I| = 2\sqrt{\lambda} + O(1)\). For \(\kappa n\) large enough that \(\lambda \geq \frac{1}{2}\sqrt{\kappa n}\) and \(\lambda \geq 4\), we have \(\min I \geq \sqrt{\kappa n}/4 \geq (c/4)n^{d}\), so the assumption of Problem~\ref{prob:general_window_pm} holds. The sum of \(M(m,t)\) over \(m \in I\) is bounded below by
\begin{gather}
    \sum_{m \in I}M(m,t) \geq |I|\min_{m \in I}M(m,t) \nonumber \\
    \label{eqn:general_sum_Mmt}
    \geq \sqrt{\frac{2}{\pi}}e^{-1/2}\left(1-\kappa\right)[1 + O((\kappa n)^{-1/4})].
\end{gather}

Based on this, we show that an approximate sampler for the general Ising spin dynamics at a polynomially short time solves Problem~\ref{prob:general_window_pm} for the window \(I\) in \(\mathrm{BPP}^{\mathrm{NP}}\):
\begin{theorem}[Approximate sampling of general Ising spin dynamics]
\label{thm:general_samp}
Let \(0<\delta,\epsilon<1\).
Take \(\kappa\leq \delta^2\epsilon^2/321\), which may depend on \(n\) as long as \(\sqrt{\kappa n} \geq cn^{d}\) for some constants \(c,d>0\), define \(\lambda>0\) by \(\lambda(\lambda+\sqrt{\lambda}+1/2)/n=\kappa\) and \(t= \sqrt{\lambda}/(\sqrt{2}n)\), and let \(I = \{m \in \mathbb{Z}\mid|m-\lambda|\leq \sqrt{\lambda},m\geq2\}\), where \(\kappa n\) is large enough that \(\lambda \geq \sqrt{\kappa n}/2\) and \(\lambda \geq 4\). Suppose there exists an algorithm \(\mathcal{S}\) that, given any real symmetric matrix \(A \in \mathbb{R}^{2n \times 2n}\) with zero diagonal, samples from a distribution \(\tilde{\mathcal{D}}_A(t)\) such that \(\|\tilde{\mathcal{D}}_A(t) - \mathcal{D}_A(t)\| \leq \beta\) with \(\beta = 5\delta\epsilon|I|\min_{m\in I}M(m,t)/84\) in \(\poly(n,1/\beta)\) time. Then Problem~\ref{prob:general_window_pm} with \((I,\delta,\epsilon)\) is solvable in \(\mathrm{BPP}^{\mathrm{NP}}\).
\end{theorem}
Note that, by Eq.~\eqref{eqn:general_sum_Mmt},
\begin{align}
    \beta \geq \frac{5}{84}\delta\epsilon\sqrt{\frac{2}{\pi}}e^{-1/2}\left(1-\kappa\right)[1+O((\kappa n)^{-1/4})],
\end{align}
where the right-hand side is at least \( 0.028\delta\epsilon[1+O((\kappa n)^{-1/4})]\) for \(\kappa \leq 1/321\). Therefore, the tolerable total variation distance depends only on \(\delta\epsilon\).

Furthermore, we show that the probability of obtaining a state in the window is bounded below by a constant independent of the system size for a large fraction of Gaussian coupling strengths. Let \(P_I(t)\) be the probability of obtaining a state \(\ket{S}\) with \(|S|=2m\) and \(m \in I\):
\begin{align}
    P_I(t) = \sum_{m \in I}\sum_{|S|=2m} p_{\ket{S}}(t)=:\sum_{m \in I}P_m(t).
\end{align}

\begin{theorem}[Lower bound of \(P_I(t)\)]
    \label{thm:general_lower_prob}
    Let \(A \sim \mathcal{N}_{\mathrm{sym}}(0,1)^{2n \times 2n}\), and let \(\kappa, \lambda, t\) and \(I\) be as in Theorem~\ref{thm:general_samp}. Then
    \begin{align}
        P_I(t) \geq 0.124[1+O((\kappa n)^{-1/4})]
    \end{align}
    with probability at least \(0.9 - 36|I|/[317(2n-1)]\) over \(A\).
\end{theorem}
Theorems~\ref{thm:general_samp} and \ref{thm:general_lower_prob} are proved in Appendix~\ref{subapp:general_approx_samp}.

For the approximate sampling hardness, we introduce the hafnian analogues of Problem~\ref{prob:ch3_window_GPE_times} and Conjectures~\ref{conj:SPGC} and \ref{conj:real_PACC}: the window version of the \emph{Squared-Hafnian-of-Gaussians conjecture} (SHGC) and the \emph{Hafnian-Anti-Concentration conjecture} (HACC). As in the balanced bipartite case, we consider the squared hafnian of a real symmetric Gaussian matrix, where \(m\) is chosen uniformly from \(I\) and \(\delta\) and \(\epsilon\) are constants.
\begin{problem}[Hafnian analogue of Problem~\ref{prob:ch3_window_GPE_times}]
    \label{prob:general_window_times}
Let \(I \subseteq [n]\) be nonempty with \(\min I \geq cn^d\) for some constants \(c,d >0\). Given \(m\) drawn uniformly from \(I\), \(X \sim \mathcal{N}_{\mathrm{sym}}(0,1)^{2m \times 2m}\), together with \(\delta, \epsilon >0\), estimate \(\Haf(X)^2\) to within \(\pm \epsilon \Haf(X)^2\), with probability at least \(1-\delta\) over \(m\) and \(X\), in \(\poly(n,1/\epsilon,1/\delta)\) time.
\end{problem}

\begin{conjecture}[Window version of SHGC]
\label{conj:SHGC}
There exist constants \(0<\delta,\epsilon<1\) such that Problem~\ref{prob:general_window_times} with \((I,\delta,\epsilon)\) is \#P-hard for every window of the form \(I = \{m \in \mathbb{Z} \mid |m-\lambda| \leq \sqrt{\lambda},\, m \geq 2\} \subseteq [n]\) with \(\lambda \geq cn^{d}\) for some constants \(c,d>0\).
\end{conjecture}

\begin{conjecture}[HACC]
\label{conj:real_HACC}
There exists a polynomial \(p\) such that for all \(n\) and \(\delta >0\),
\begin{align}
    \underset{X \sim \mathcal{N}_{\mathrm{sym}}(0,1)^{2n \times 2n}}{\mathrm{Pr}}\left[|\Haf(X)| < \frac{\sqrt{(2n-1)!!}}{p(n,1/\delta)}\right] < \delta.
\end{align}
\end{conjecture}

As evidence for Conjecture~\ref{conj:SHGC}, we show in Appendix~\ref{subapp:general_evidence} that, for \(m\) drawn uniformly from \(I\) and \(X \sim \mathcal{N}_{\mathrm{sym}}(0,1)^{2m \times 2m}\), computing \(\Haf(X)^2\) exactly with probability at least \(3/4 + 1/\poly(n)\) is \#P-hard. For HACC, a proof of the anticoncentration conjecture for the hafnian has recently been reported~\cite{zhao2026shifted}.

As in the balanced bipartite case, Problem~\ref{prob:general_window_times} reduces to Problem~\ref{prob:general_window_pm} with smaller error bounds, under Conjecture~\ref{conj:real_HACC}.
\begin{lemma}
    \label{lemm:general_add}
    Let \(I \subseteq [n]\) be nonempty with \(\min I \geq cn^d\) for some constants \(c,d>0\), and let \(0 < \delta,\epsilon <1\). Under Conjecture~\ref{conj:real_HACC}, Problem~\ref{prob:general_window_times} with \((I,\delta,\epsilon)\) reduces to Problem~\ref{prob:general_window_pm} with \((I,\delta/2,\epsilon/\eta)\), where \(\eta = \max_{m \in I}p(m,2/\delta)^2\) and \(p\) is the polynomial in Conjecture~\ref{conj:real_HACC}. Moreover, if Conjecture~\ref{conj:SHGC} also holds, \(\delta\) and \(\epsilon\) are the constants in it, and \(I\) is a window of the form in it, Problem~\ref{prob:general_window_times} with \((I,\delta,\epsilon)\) is \#P-hard, and therefore so is Problem~\ref{prob:general_window_pm} with \((I,\delta/2,\epsilon/\eta)\).
\end{lemma}

As in Proposition~\ref{prop:balanced}, the approximate sampling hardness also holds when a symmetric Gaussian matrix is hidden only among the states with a single \(m\). For \(I = \{m\}\) with \(m \geq cn^d\) for some constants \(c,d>0\), if Problem~\ref{prob:general_window_times} with \((I,\delta,\epsilon)\) is \#P-hard for some constants \(0<\delta,\epsilon<1\) and Conjecture~\ref{conj:real_HACC} holds, the proof of Theorem~\ref{thm:general_samp} and Lemma~\ref{lemm:general_add} give the tolerable total variation distance \(\beta = 5\delta\epsilon M(m,t)/(168\eta)\) for \(t = \sqrt{m}/(\sqrt{2}n)\) and \(m(m+1/2)/n \leq \delta^2\epsilon^2/(1284\eta^2)\), where \(\eta = p(m,2/\delta)^2\) and \(p\) is the polynomial in Conjecture~\ref{conj:real_HACC}. As in the balanced bipartite case, \(M(m,t)\) is of order \(m^{-1/2}\), while with the window the probability of obtaining a state in the window is bounded below by a constant (Theorem~\ref{thm:general_lower_prob}), and \(M(m,t)\) in \(\beta\) is replaced by \(|I|\min_{m \in I}M(m,t)\), which is of constant order.

As in the balanced bipartite case, replacing \((\delta,\epsilon)\) in Theorem~\ref{thm:general_samp} by \((\delta/2,\epsilon/\eta)\) makes \(\kappa\), the propagation time, and the tolerable total variation distance polynomially small. Nevertheless, \(\kappa n\) still grows polynomially in the system size, so the approximate sampling hardness of the general Ising spin dynamics holds at polynomially short times.

\begin{theorem}[Approximate sampling hardness of general Ising spin dynamics]
    \label{thm:general_hardness}
    Suppose that Conjectures~\ref{conj:SHGC} and \ref{conj:real_HACC} hold. Then there exist a polynomially short propagation time \(t\) and an inverse-polynomial \(\beta\) such that, if there is a polynomial-time classical algorithm \(\mathcal{S}\) that, given any real symmetric matrix \(A \in \mathbb{R}^{2n \times 2n}\) with zero diagonal, samples from a distribution \(\tilde{\mathcal{D}}_A(t)\) with \(\|\tilde{\mathcal{D}}_A(t) - \mathcal{D}_A(t)\| \leq \beta\), the polynomial hierarchy collapses to the third level.
\end{theorem}

Note that Theorem~\ref{thm:general_lower_prob} still holds in this regime, so \(P_I(t)\) remains of constant order. Lemma~\ref{lemm:general_add} and Theorem~\ref{thm:general_hardness} are proved in Appendix~\ref{subapp:general_add}.

\begin{table*}
\caption{Comparison with previous results. The propagation times are written in our setting, \(m\) is the number of down-spins in each group (\(2m\) down-spins in total for the general case), and \(0 < \nu < 1/4\) is a constant determined by the anticoncentration conjecture.}
\label{tab:comparison}
\begin{ruledtabular}
\begin{tabular}{lcccc}
 & \citet{fefferman2017exact} & \citet{park2023} & \citet{bremner2016average} & This work \\
\hline
Case & Worst case & Average case & Average case & Average case \\
Propagation time & \(t = o(e^{-2n\ln n})\) & \(t = \Theta(\log n/n)\) & \(t = \Theta(1)\) & \(t = \Theta(n^{-1+\nu})\) \\
Spin states & \(m = n\) (all-down state) & \(m = n/2\) & All spin states & \(m\) in a window \\
Total variation distance & 0 (exact sampling) & Inverse-polynomial & Constant & Inverse-polynomial \\[4pt]
Hardness conjecture & --- & Output probabilities & Ising partition function & \parbox[c]{3.2cm}{\centering Permanents (hafnians)\\ of Gaussian matrices} \\
\end{tabular}
\end{ruledtabular}
\end{table*}

\section{Comparison with previous results}

Table~\ref{tab:comparison} summarizes the comparison with previous results. For the balanced bipartite Ising spin dynamics, the propagation time in the average case is much longer than that in the worst case~\cite{fefferman2017exact}, because of the different scale of the additive error of estimating the squared permanent. In the worst case, since the squared permanent of an integer matrix is an integer, the correction to the rescaled output probability must be \(o(1)\), which is guaranteed for \(t = o(e^{-2n\ln n})\). In contrast, in the average case, the additive error for estimating the squared permanent of an \(m\times m\) Gaussian matrix is of order \(m!\), so the estimation is guaranteed for \(t =O((mn)^{-1/2})\), which gives a polynomially short propagation time, as in Sec.~\ref{subsec:balanced_prob}. This difference in the time scale determines whether approximate sampling can be considered. In the worst case, the propagation time is exponentially short, and the probability of obtaining a state other than the all-up state is exponentially small, so the hardness cannot be extended to approximate sampling. In the average case, the propagation time is polynomially short, and we can take a window of \(m\) so that the probability of obtaining a state with \(m\) in the window is of constant order, so approximate sampling can be considered.

As mentioned in the Introduction, \citet{park2023} considered a single number of down-spins in each group, \(m =n/2\), and introduced conjectures on the output probabilities. The propagation time they chose corresponds to \(t = \Theta(\log n/n)\) in our setting. For \(m = n/2\), this gives \(mnt^2 = \Theta(\log^2 n)\), which is outside the condition in Sec.~\ref{subsec:balanced_prob}, so the rescaled output probability is not guaranteed to estimate the squared permanent of an \(m \times m\) Gaussian matrix within additive error. Their hardness conjecture on the output probabilities is thus supported by the robust polynomial regression, which extracts the squared permanent from the time dependence of the output probability. In contrast, we consider a propagation time at which the rescaled output probability itself estimates the squared permanent of a Gaussian matrix within additive error, and extend the hiding property across different \(m\), so that the hardness conjecture remains on the permanents of Gaussian matrices. In return, \(m\) in the window is of order \(\sqrt{\kappa n}\) with an inverse-polynomial \(\kappa\), which is smaller than \(n/2\). In this case, the propagation time \(t = \Theta(n^{-1+\nu})\) is longer than \(\Theta(\log n/n)\), where \(0 < \nu < 1/4\) is a constant determined by the polynomial in the anticoncentration conjecture (Appendices~\ref{subapp:balanced_add} and \ref{subapp:general_add}).

Finally, our model can be viewed as an IQP circuit~\cite{bremner2011classical,bremner2016average} consisting of ZZ gates whose angles are the Gaussian coupling strengths multiplied by \(t\). \Citet{bremner2016average} showed the approximate sampling hardness of IQP circuits of Z and ZZ gates in the average case over angles \(k\pi/8\) with \(k \in \{0,1,\ldots,7\}\) chosen uniformly at random, for which the anticoncentration is proved and only the hardness conjecture remains. These constant angles correspond to a propagation time \(t = \Theta(1)\). In contrast, the hardness in our model is based on the matrix functions, and the angles are distributed as \(\mathcal{N}(0,t^2)\) with a polynomially short \(t\). At polynomially short times, the probability of a state with \(2m\) down-spins carries the factor \(t^{2m}\), so the output distribution is concentrated on the states with \(O(\sqrt{n})\) down-spins and does not anticoncentrate over all spin states. The argument based on the Ising partition function therefore does not directly apply, and the argument of boson sampling gives the hardness at shorter times, within an inverse-polynomial total variation distance instead of a constant one.

\section{Conclusion and Discussion}

In this paper, we have shown the conditional approximate sampling hardness of Ising spin dynamics at polynomially short times, based on the permanent for the balanced bipartite case and the hafnian for the general case. In the average case over i.i.d.\ real Gaussian coupling strengths, we showed that the suitably rescaled output probability of a state with \(m\) down-spins in each group for the balanced bipartite case, or of a state with \(2m\) down-spins for the general case, estimates the squared permanent of an \(m\times m\) Gaussian matrix or the squared hafnian of a \(2m \times 2m\) symmetric Gaussian matrix, respectively, within additive error at time \(t = O((mn)^{-1/2})\). We then showed that there are a window of \(m\) and a corresponding propagation time at which this estimation holds for every \(m\) in the window, which extends the hiding property across different \(m\), and at which the probability of obtaining such a state with \(m\) in the window is bounded below by a constant with probability at least \(0.9-o(1)\) over the coupling strengths. Based on this, under the window version of SPGC or SHGC and the anticoncentration conjecture, we showed that an efficient approximate classical sampler within an inverse-polynomial total variation distance at a polynomially short propagation time would collapse the polynomial hierarchy to the third level.

Proofs of the anticoncentration conjectures for the permanent~\cite{koehler2026anti} and for the hafnian~\cite{zhao2026shifted} have recently been reported. If they are confirmed, only the hardness conjectures remain, as in IQP circuits. The argument based on the Ising partition function and the argument of boson sampling cover different time regimes of Ising spin dynamics, and whether they can be interpolated is an open question.

\begin{acknowledgments}
This work was supported by the National Research Foundation of Korea (NRF) funded by the Ministry of Science and ICT (RS-2023-NR068116, RS-2025-03532992), by the Korea Health Industry Development Institute (KHIDI) funded by the Ministry of Health and Welfare through the Korean ARPA-H Project (RS-2025-25456722), by the Institute for Information \& Communications Technology Promotion (IITP) funded by the Korean government (MSIP) (No. 2019-0-00003), and by the Yonsei University Research Fund (2025-22-0140).

AI tools from Anthropic (Claude Fable 5.2) and Google (Gemini 4 Neon) assisted with construction details from our intuitions, theoretical analysis, and manuscript editing. The authors reviewed the outputs and take responsibility for the final manuscript.
\end{acknowledgments}

\onecolumngrid
\appendix

\section{Wick's theorem and mixed moments of bivariate Gaussians}
\label{app:Wick}

In this section, we introduce Isserlis's theorem, also known as Wick's theorem~\cite{Isserlis1918,wick1950}, and we derive a formula for the mixed moments of bivariate Gaussians. Both are used throughout this paper.

Let \((X_1,X_2,\dots,X_n) \sim \mathcal{N}(0,\Sigma)\), so that \(\mathbb{E}[X_i]=0\) and \(\mathbb{E}[X_iX_j] = \Sigma_{ij}\) for all \(i,j = 1,\dots,n\). Then Wick's theorem states
\begin{align}
    \label{eqn:wick}
    \mathbb{E}[X_1X_2\cdots X_n] = \sum_{p \in \mathrm{PMP}_{n}}\prod_{\{i,j\} \in p}\mathbb{E}[X_iX_j] = \sum_{p \in \mathrm{PMP}_n}\prod_{\{i,j\} \in p}\Sigma_{ij},
\end{align}
where \(\mathrm{PMP}_n\) is the set of perfect matchings of \([n]\), i.e., partitions of \([n]\) into disjoint pairs. In particular, \(\mathbb{E}[X_1\cdots X_n] = 0\) for odd \(n\).

Next, consider \(\mathbb{E}[X_1^{m_1}X_{2}^{m_2}]\) with \((X_1,X_2) \sim \mathcal{N}(0,\Sigma)\). From Wick's theorem,
\begin{align}
    \label{eqn:wick_mixed_moments}
    \mathbb{E}[X_1^{m_1}X_2^{m_2}] = \sum_{\substack{k=0 \\ m_1 \equiv k (\text{mod } 2) \\
    m_2 \equiv k (\text{mod } 2)}}^{\min\{m_1,m_2\}}\binom{m_1}{k}\binom{m_2}{k} k!\Sigma_{12}^k\Sigma_{11}^{(m_1 -k)/2}\Sigma_{22}^{(m_2-k)/2}(m_1-k-1)!! (m_2-k-1)!!.
\end{align}
Here \(k\) is the number of factors \(\mathbb{E}[X_1X_2] = \Sigma_{12}\) in a term of the sum. They are formed by choosing \(k\) of the \(m_1\) factors of \(X_1\) and \(k\) of the \(m_2\) factors of \(X_2\), in \(\binom{m_1}{k}\binom{m_2}{k}\) ways, and pairing them in \(k!\) ways. The remaining \(m_i-k\) factors of \(X_i\) are paired among themselves, which requires \(m_i -k\) to be even and can be done in \((m_i -k -1)!!\) ways, the number of perfect matchings of \([m_i-k]\), each pair contributing \(\Sigma_{ii}\). We refer to Eq.~\eqref{eqn:wick_mixed_moments} as the bivariate Gaussian mixed-moment formula.

\section{Balanced bipartite Ising spin model}
\label{app:balanced}
\subsection{Setup}
\label{subapp:balanced_setup}

In this section, we provide derivations of the results in Sec.~\ref{subsec:setup}. Recall the Hamiltonian of the balanced bipartite Ising spin model on \(2n\) spins:
\begin{align}
    \tag{\ref{eqn:balanced_ham}}
    \hat{H} = \sum_{i,j=1}^{n}B_{ij}\hat{\sigma}_i^x\hat{\sigma}_{n+j}^x.
\end{align}

Consider the spin state \(\ket{T,V}\) for \(T,V \subseteq [n]\) with \(|T|=|V|=m\). The transition amplitude \(f_{\ket{T,V}}(t) = \braket{T,V|e^{-i\hat{H}t}|\uparrow^{2n}}\) is
\begin{align}
    \label{eqn:balanced_ft_original}
    f_{\ket{T,V}}(t) = \sum_{k=0}^\infty \frac{(-it)^k}{k!}\braket{T,V|\hat{H}^k|\uparrow^{2n}} = \sum_{k=0}^{\infty}\frac{(-it)^k}{k!}\mu_k,
\end{align}
where \(\mu_k := \braket{T,V|\hat{H}^k|\uparrow^{2n}}\).

For computing \(\mu_k\), we expand \(\ket{\uparrow^{2n}}\) and \(\ket{T,V}\) in the eigenbasis of \(\hat{\sigma}^x\). Let \(\ket{\pm1} :=(\ket{\uparrow}\pm\ket{\downarrow})/\sqrt{2}\), so that \(\hat{\sigma}^x\ket{\pm1} = \pm\ket{\pm1}\), and write \(\ket{\vec{t}} = \bigotimes_{i=1}^n\ket{t_i}\) for \(\vec{t} \in \{\pm1\}^{n}\). Then
\begin{align}
    &\ket{\uparrow^{2n}} = \frac{1}{\sqrt{2^{2n}}}\sum_{\vec{t},\vec{v}\in\{\pm1\}^n}\ket{\vec{t}}\ket{\vec{v}},\\
    &\ket{T,V} = \frac{1}{\sqrt{2^{2n}}}\sum_{\vec{t},\vec{v} \in \{\pm1\}^n}\chi_T(\vec{t})\chi_V(\vec{v})\ket{\vec{t}}\ket{\vec{v}},
\end{align}
where \(\chi_T(\vec{t}) := \prod_{i \in T}t_i\). Since each \(\ket{\vec{t}}\ket{\vec{v}}\) is an eigenstate of all \(\hat{\sigma}_i^x\hat{\sigma}_{n+j}^x\) such that \(\hat{\sigma}_i^x\hat{\sigma}_{n+j}^x\ket{\vec{t}}\ket{\vec{v}} = t_iv_j\ket{\vec{t}}\ket{\vec{v}}\), 
\begin{align}
    \hat{H}\ket{\vec{t}}\ket{\vec{v}} = \sum_{i,j=1}^{n}B_{ij}\hat{\sigma}^x_i\hat{\sigma}^x_{n+j}\ket{\vec{t}}\ket{\vec{v}} = \sum_{i=1}^{n}t_i\sum_{j=1}^nB_{ij}v_j\ket{\vec{t}}\ket{\vec{v}} = \sum_{i=1}^nt_i\left(B\vec{v}\right)_i\ket{\vec{t}}\ket{\vec{v}} = \left( \vec{t}^\top B\vec{v}\right)\ket{\vec{t}}\ket{\vec{v}},
\end{align}
so \(\hat{H}^k\ket{\vec{t}}\ket{\vec{v}} = \left(\vec{t}^\top B\vec{v}\right)^k\ket{\vec{t}}\ket{\vec{v}}\). Thus, we have
\begin{align}
    \label{eqn:balanced_mu_k}
    \mu_k = \frac{1}{2^{2n}}\sum_{\vec{t},\vec{v} \in \{\pm1\}^n}\chi_T(\vec{t})\chi_V(\vec{v})\left(\vec{t}^\top B \vec{v}\right)^k.
\end{align}
Expanding
\begin{align}
    (\vec{t}^\top B\vec{v})^k
    =\sum_{\vec{r},\vec{c} \in [n]^k}\prod_{l=1}^{k}t_{r_l}B_{r_lc_l}v_{c_l}
    =\sum_{\vec{r},\vec{c} \in [n]^k}\prod_{i=1}^{n}t_i^{n_i(\vec{r})}\prod_{j=1}^{n}v_j^{n_j(\vec{c})}\prod_{l=1}^k B_{r_lc_l},
\end{align}
where \(n_i(\vec{x})\) is the number of entries of \(\vec{x}\) equal to \(i\), we obtain
\begin{align}
    \mu_k &= \frac{1}{2^{2n}}\sum_{\vec{t},\vec{v}\in\{\pm1\}^n }\chi_T(\vec{t})\chi_V(\vec{v})\sum_{\vec{r},\vec{c}\in[n]^k}\prod_{i=1}^{n}t_i^{n_i(\vec{r})}\prod_{j=1}^{n}v_j^{n_j(\vec{c})}\prod_{l=1}^kB_{r_lc_l} \nonumber
\\&= \frac{1}{2^{2n}}\sum_{\vec{t},\vec{v}\in\{\pm1\}^n}\sum_{\vec{r},\vec{c}\in[n]^k}\prod_{i=1}^{n}t_i^{n_i(\vec{r})+\Delta_T(i)}\prod_{j=1}^{n}v_j^{n_j(\vec{c})+\Delta_V(j)}\prod_{l=1}^kB_{r_lc_l} \nonumber
\\&=\frac{1}{2^{2n}}\sum_{\vec{r},\vec{c} \in [n]^k}\prod_{i=1}^{n}\left(\sum_{t_i \in \{\pm1\}}t_i^{n_i(\vec{r})+\Delta_T(i)}\right)\prod_{j=1}^{n}\left(\sum_{v_j \in \{\pm1\}}v_j^{n_j(\vec{c})+\Delta_V(j)}\right)\prod_{l=1}^kB_{r_lc_l},
\end{align}
where \(\Delta_T(i)=1\) if \(i \in T\) and \(0\) otherwise. Each inner sum equals \(2\) if the exponent is even and \(0\) otherwise. Thus only the pairs \((\vec{r},\vec{c})\) in which \(n_i(\vec{r})\) is odd for \(i \in T\) and even for \(i \notin T\), and \(n_j(\vec{c})\) is odd for \(j \in V\) and even for \(j \notin V\), survive, each contributing \(2^{2n}\), and
\begin{align}
    \mu_k = \sum_{\substack{\vec{r},\vec{c}\in [n]^k \\ n_i(\vec{r}) \text{ odd iff } i \in T \\ n_j(\vec{c}) \text{ odd iff } j \in V}} \prod_{l=1}^{k}B_{r_lc_l}.
\end{align} 
If \(k < m\), for every \(\vec{r}\), some \(i \in T\) has \(n_i(\vec{r}) = 0\), so \(\mu_k = 0\). Since \(\sum_{i} n_i(\vec{r}) = k\) and the parity condition forces \(k \equiv m \pmod 2\), \(\mu_k = 0\) also for \(k-m\) odd. Note that for \(k=m\), the valid \(\vec{r}\) and \(\vec{c}\) are bijections from \([m]\) to \(T\) and \(V\), respectively, so each pair \((\vec{r},\vec{c})\) determines a bijection from \(T\) to \(V\), and each such bijection arises from \(m!\) pairs. Hence
\begin{align}
    \mu_m = m!\sum_{\sigma \in S_m}\prod_{i=1}^{m}(B_{T,V})_{i\sigma(i)} = m!\mathrm{Per}(B_{T,V}),
\end{align}
where \(\Per(B_{T,V})\) is the permanent of the matrix \(B_{T,V}\), which is the submatrix of \(B\) containing rows in \(T\) and columns in \(V\). For a \(k \times k\) matrix \(M\), the permanent of \(M\) is defined by
\begin{align}
    \Per(M) = \sum_{\sigma \in S_k}\prod_{i=1}^{k}M_{i\sigma(i)},
\end{align}
where \(S_k\) is the symmetric group on \([k]\). The permanent is the weighted sum over all perfect matchings of the balanced bipartite graph with biadjacency matrix \(M\), and it is analogous to the determinant but without the sign factors. Therefore, \(\mu_m\) is proportional to the permanent of the biadjacency matrix of the subgraph induced by \(T\) on the first group and \(V\) on the second group.

Therefore, the transition amplitude Eq.~\eqref{eqn:balanced_ft_original} becomes
\begin{align}
    f_{\ket{T,V}}(t) = \frac{(-it)^m}{m!}\mu_m +  \sum_{\alpha=1}^{\infty}\frac{(-it)^{m+2\alpha}}{(m+2\alpha)!}\mu_{m+2\alpha} =: a_{\ket{T,V}}(t) + \delta f_{\ket{T,V}}(t),
\end{align}
where \(a_{\ket{T,V}}(t) = (-it)^{m}\mu_m/m! = (-it)^m\Per(B_{T,V})\) is the signal term and \(\delta f_{\ket{T,V}}(t) = f_{\ket{T,V}}(t) - a_{\ket{T,V}}(t)\) is the remainder term. Moreover, the output probability \(p_{\ket{T,V}}(t)\) is
\begin{align}
    \label{eqn:balanced_prob_1}
    p_{\ket{T,V}}(t) = |f_{\ket{T,V}}(t)|^2 =  |a_{\ket{T,V}}(t)|^2 + 2\mathrm{Re}(a_{\ket{T,V}}(t)^*\delta f_{\ket{T,V}}(t)) + |\delta f_{\ket{T,V}}(t)|^2.
\end{align}

\subsection{Averages of the output probability and its components}
\label{subapp:balanced_avg}

In this section, we provide the derivations of results in Sec.~\ref{subsec:balanced_prob}. We consider the real Gaussian coupling matrix \(B \sim \mathcal{N}(0,1)^{n \times n}\). We derive the averages of the output probability \(p_{\ket{T,V}}(t)\) and of its components over \(B\).

\subsubsection{Calculation of \(\mathbb{E}[|a_{\ket{T,V}}(t)|^2]\)}
\label{subsubapp:avg_am}
Since \(a_{\ket{T,V}}(t) = (-it)^{m}\Per(B_{T,V})\), we have \(|a_{\ket{T,V}}(t)|^2 = t^{2m}\Per(B_{T,V})^2\). The average is
\begin{align}
    \label{eqn:bipartite_avg_a_m_1}
    \mathbb{E}[|a_{\ket{T,V}}(t)|^2] = t^{2m}\mathbb{E}[\Per(B_{T,V})^2] = t^{2m}m!,
\end{align}
where we used \(\mathbb{E}[\Per(B_{T,V})^2] = m!\), which follows from Appendix~\ref{app:avg_per_2} since \(B_{T,V}\) is itself an \(m \times m\) real Gaussian matrix.

\subsubsection{Calculation of \(\mathbb{E}[p_{\ket{T,V}}(t)]\)}
\label{subsubapp:balanced_pt_avg}
From Eq.~\eqref{eqn:balanced_mu_k}, the transition amplitude Eq.~\eqref{eqn:balanced_ft_original} is rewritten as
\begin{align}
    \label{eqn:balanced_f_2}
    f_{\ket{T,V}}(t) = \braket{T,V|e^{-i\hat{H}t}|\uparrow^{2n}}
    = \frac{1}{2^{2n}}\sum_{\vec{t},\vec{v}\in\{\pm1\}^{n}}\chi_T(\vec{t})\chi_V(\vec{v})\exp\left[-it\left(\vec{t}^{\top}B\vec{v}\right)\right].
\end{align}
Therefore, \(p_{\ket{T,V}}(t)\) becomes
\begin{align}
\label{eqn:balanced_prob_2}
    p_{\ket{T,V}}(t) = |f_{\ket{T,V}}(t)|^2
    =\frac{1}{2^{4n}}\sum_{\substack{\vec{t}_1,\vec{t}_2\in\{\pm1\}^{n}\\
    \vec{v}_1,\vec{v}_2\in\{\pm1\}^{n}}}\chi_T(\vec{t}_1)\chi_T(\vec{t}_2)\chi_V(\vec{v}_1)\chi_V(\vec{v}_2)e^{-it(X_1-X_2)},
\end{align}
where \(X_i = \vec{t}_i^\top B\vec{v}_i\). Since \(X_i\) is normally distributed as a linear combination of Gaussian variables, \(Y := X_1 - X_2\) is also normally distributed with
\begin{align}
    \mathbb{E}[Y] = 0, \quad \mathbb{E}[Y^2] = 2(n^2-C),
\end{align}
where \(C = \braket{\vec{t}_1,\vec{t}_2}\braket{\vec{v}_1,\vec{v}_2}\) is the product of two inner products, \(\braket{\vec{u}_1,\vec{u}_2} = \vec{u}_1^\top\vec{u}_2\). Therefore, the average of \(p_{\ket{T,V}}(t)\) becomes
\begin{align}
    \mathbb{E}[p_{\ket{T,V}}(t)]
    =\frac{1}{2^{4n}}\sum_{\substack{\vec{t}_1,\vec{t}_2\in\{\pm1\}^{n}\\
    \vec{v}_1,\vec{v}_2\in\{\pm1\}^{n}}}\chi_T(\vec{t}_1)\chi_T(\vec{t}_2)\chi_V(\vec{v}_1)\chi_V(\vec{v}_2)\mathbb{E}[e^{-itY}].
\end{align}
Note that \(\mathbb{E}[e^{-itY}] = e^{-t^2(n^2-C)}\). This gives
\begin{align}
    \mathbb{E}[p_{\ket{T,V}}(t)]= e^{-t^2 n^2}\sum_{k=0}^{\infty}\mathcal{E}_k(t),
\end{align}
where
\begin{align}
    \label{eqn:E_k(t)_1}
    \mathcal{E}_k(t) = \frac{1}{2^{4n}}\sum_{\substack{\vec{t}_1,\vec{t}_2\in\{\pm1\}^{n}\\
    \vec{v}_1,\vec{v}_2\in\{\pm1\}^{n}}}\chi_T(\vec{t}_1)\chi_T(\vec{t}_2)\chi_V(\vec{v}_1)\chi_V(\vec{v}_2)\frac{t^{2k}C^{k}}{k!}.
\end{align}
 
Since \(C = \braket{\vec{t}_1,\vec{t}_2}\braket{\vec{v}_1,\vec{v}_2} = \sum_{i=1}^{n}t_{1,i}t_{2,i}\sum_{j=1}^{n}v_{1,j}v_{2,j}\), \(C^k\) can be written as
\begin{align}
    C^k = \sum_{\vec{r},\vec{c}\in [n]^{k}}\prod_{l=1}^{k}t_{1,r_l}t_{2,r_l}v_{1,c_l}v_{2,c_l}
    = \left(\sum_{\vec{r}\in[n]^k}\prod_{l=1}^{k}t_{1,r_l}t_{2,r_l}\right)\left(\sum_{\vec{c}\in[n]^k}\prod_{l=1}^{k}v_{1,c_l}v_{2,c_l}\right).
\end{align}
Therefore
\begin{align}
    &\frac{1}{2^{4n}}\sum_{\vec{t}_1,\vec{t}_2,\vec{v}_1,\vec{v}_2}\chi_T(\vec{t}_1)\chi_T(\vec{t}_2)\chi_V(\vec{v}_1)\chi_V(\vec{v}_2)\left(\sum_{\vec{r}\in[n]^k}\prod_{l=1}^{k}t_{1,r_l}t_{2,r_l}\right)\left(\sum_{\vec{c}\in[n]^k}\prod_{l=1}^{k}v_{1,c_l}v_{2,c_l}\right) \nonumber
    \\&= \frac{1}{2^{4n}}\left[\sum_{\vec{r}\in[n]^k}\left(\prod_{i=1}^{n}\sum_{t_{1,i},t_{2,i} \in \{\pm1\}} t_{1,i}^{n_{i}(\vec{r})+\Delta_T(i)}t_{2,i}^{n_{i}(\vec{r})+\Delta_T(i)} \right)\right]\left[\sum_{\vec{c}\in[n]^k}\left(\prod_{j=1}^{n}\sum_{v_{1,j},v_{2,j} \in \{\pm1\}} v_{1,j}^{n_{j}(\vec{c})+\Delta_V(j)}v_{2,j}^{n_{j}(\vec{c})+\Delta_V(j)} \right)\right].
\end{align}
Since \(|T| = |V| = m\), the two factors take the same value. Consider the first factor; only the vectors \(\vec{r}\) for which \(n_i(\vec{r})\) is odd for \(i \in T\) and even for \(i \notin T\) contribute, each giving \(2^{2n}\). Therefore
\begin{align}
    \sum_{\vec{r} \in [n]^k}\left(\prod_{i=1}^n \sum_{t_{1,i},t_{2,i}\in\{\pm1\}}t_{1,i}^{n_i(\vec{r})+\Delta_T(i)}t_{2,i}^{n_i(\vec{r})+\Delta_T(i)}\right) = 2^{2n}D^{(m)}(n,k),
\end{align}
where \(D^{(m)}(n,k)\) is the number of vectors \(\vec{r} \in [n]^k\) such that \(n_{i}(\vec{r})\) is odd for \(i \in T\) and even for \(i \notin T\). Equivalently, \(D^{(m)}(n,k)\) is the number of ways of distributing \(k\) labelled balls into \(n\) labelled boxes such that \(m\) designated boxes contain an odd number of balls and the remaining \(n-m\) boxes contain an even number:
\begin{align}
    D^{(m)}(n,k) = k!\,[x^k](\sinh x)^m(\cosh x)^{n-m},
\end{align}
where \([x^k]h(x)\) is the coefficient of \(x^k\) in the function \(h(x)\). Finally,
\begin{align}
    \frac{1}{2^{{4n}}}\sum_{\vec{t}_1,\vec{t}_2,\vec{v}_1,\vec{v}_2}\chi_T(\vec{t}_1)\chi_T(\vec{t}_2)\chi_V(\vec{v}_1)\chi_V(\vec{v}_2)C^k = \frac{1}{2^{4n}}\left[2^{2n}D^{(m)}(n,k)\right]^2 = D^{(m)}(n,k)^2.
\end{align}
 
Since \(\sinh x = \sum_{k=0}^{\infty}x^{2k+1}/(2k+1)!\) and \(\cosh x = \sum_{k=0}^{\infty}x^{2k}/(2k)!\), we have \(D^{(m)}(n,k) = 0\) for all \(k < m\) and \(D^{(m)}(n,m+2\alpha+1) = 0\) for all \(\alpha = 0,1,2,\dots\); the lowest nonzero value is \(D^{(m)}(n,m) = m!\), since each of the \(m\) designated boxes must then contain exactly one ball. Therefore, \(\mathcal{E}_k(t) = t^{2k}D^{(m)}(n,k)^2/k!\), and substituting \(k = m+2\alpha\),
\begin{align}
    \mathbb{E}[p_{\ket{T,V}}(t)] = e^{-t^2n^2}\sum_{\alpha=0}^{\infty}\frac{t^{2m+4\alpha}D^{(m)}(n,m+2\alpha)^2}{(m+2\alpha)!}.
\end{align}

\subsubsection{Calculation of \(\mathbb{E}[\mathrm{Re}\left(a_{\ket{T,V}}(t)^*\delta f_{\ket{T,V}}(t)\right)]\) and \(\mathbb{E}[|\delta f_{\ket{T,V}}(t)|^2]\)}
We first expand \(a_{\ket{T,V}}(t)^*\delta f_{\ket{T,V}}(t)\):
\begin{align}
    a_{\ket{T,V}}(t)^*\delta f_{\ket{T,V}}(t) = \frac{(+it)^m\mu_m}{m!}\sum_{\alpha=1}^{\infty}\frac{(-it)^{m+2\alpha}\mu_{m+2\alpha}}{(m+2\alpha)!}
    = \sum_{\alpha=1}^{\infty}\frac{t^{2m}(-t^2)^{\alpha}\mu_m\mu_{m+2\alpha}}{m!(m+2\alpha)!}.
\end{align}
Since the \(\mu_k\) are real, \(\mathrm{Re}\left(a_{\ket{T,V}}(t)^*\delta f_{\ket{T,V}}(t)\right) = a_{\ket{T,V}}(t)^{*}\delta f_{\ket{T,V}}(t)\). The average of this term is
\begin{align}
    \mathbb{E}[\mathrm{Re}(a_{\ket{T,V}}(t)^*\delta f_{\ket{T,V}}(t))] = \mathbb{E}[a_{\ket{T,V}}(t)^*\delta f_{\ket{T,V}}(t)] = \sum_{\alpha=1}^{\infty}\frac{t^{2m}(-t^2)^\alpha}{m!(m+2\alpha)!}\mathbb{E}[\mu_m\mu_{m+2\alpha}].
\end{align}
By Eq.~\eqref{eqn:balanced_mu_k}, \(\mathbb{E}[\mu_m\mu_{m+2\alpha}]\) can be written as
\begin{align}
    \mathbb{E}[\mu_m\mu_{m+2\alpha}] = \frac{1}{2^{4n}}\sum_{\substack{\vec{t}_1,\vec{t}_2\in\{\pm1\}^{n}\\
    \vec{v}_1,\vec{v}_2\in\{\pm1\}^{n}}}
    \chi_T(\vec{t}_1)\chi_V(\vec{v}_1)\chi_T(\vec{t}_2)\chi_V(\vec{v}_2)\mathbb{E}[X_{1}^{m}X_{2}^{m+2\alpha}].
\end{align}
Note that \((X_1,X_2)\sim\mathcal{N}(0,\Sigma)\) with
\begin{align}
    \Sigma = \begin{pmatrix}
        n^2 & C \\ C & n^2
    \end{pmatrix}.
\end{align}
Then by the bivariate Gaussian mixed-moment formula Eq.~\eqref{eqn:wick_mixed_moments}, \(\mathbb{E}[X_1^{m}X_2^{m+2\alpha}]\) becomes
\begin{align}
    \mathbb{E}[X_1^{m}X_2^{m+2\alpha}] = \sum_{\substack{k=0 \\ m \equiv k (\text{mod } 2)}}^{m}\binom{m}{k}\binom{m+2\alpha}{k} k!\,C^k n^{(2m+2\alpha -2k)}(m-k-1)!! (m+2\alpha-k-1)!!.
\end{align}
As in Eq.~\eqref{eqn:E_k(t)_1}, only the \(C^{m}\) term contributes to \(\mathbb{E}[\mu_m\mu_{m+2\alpha}]\), since the \(\chi\)-weighted sum of \(C^k\) yields \(D^{(m)}(n,k)^2\), which vanishes for \(k < m\). Thus
\begin{align}
    \mathbb{E}[\mu_m\mu_{m+2\alpha}] = \binom{m+2\alpha}{m}m!\,D^{(m)}(n,m)^2\,n^{2\alpha}(2\alpha-1)!!=\frac{(m+2\alpha)!}{2^{\alpha}\alpha!}(m!)^2n^{2\alpha},
\end{align}
and therefore,
\begin{align}
\label{eqn:bipartite_avg_cross_term_1}
    \mathbb{E}[\mathrm{Re}(a_{\ket{T,V}}(t)^*\delta f_{\ket{T,V}}(t))] = t^{2m}m!\sum_{\alpha=1}^{\infty}\frac{(-t^2)^\alpha n^{2\alpha}}{2^\alpha\alpha!} = t^{2m}m!\left(e^{-t^2n^2/2}-1\right).
\end{align}
Moreover,
\begin{align}
    \mathbb{E}[|\delta f_{\ket{T,V}}(t)|^2] &= \mathbb{E}[p_{\ket{T,V}}(t)]-\mathbb{E}[|a_{\ket{T,V}}(t)|^2] -2\mathbb{E}[\mathrm{Re}(a_{\ket{T,V}}(t)^*\delta f_{\ket{T,V}}(t))] \nonumber
    \\&=t^{2m}m!\left[(1-e^{-t^2n^2/2})^2 + e^{-t^2n^2}\sum_{\alpha=1}^{\infty}\frac{t^{4\alpha}D^{(m)}(n,m+2\alpha)^2}{m!\,(m+2\alpha)!}\right].
\label{eqn:bipartite_df_avg}
\end{align}

\subsubsection{Calculation of \(\mathbb{E}[|\tilde{a}_{\ket{T,V}}(t)|^2]\) and \(\mathbb{E}[|\delta \tilde{f}_{\ket{T,V}}(t)|^2]\)}

Instead of \(a_{\ket{T,V}}(t)\), if we use the rescaled version \(\tilde{a}_{\ket{T,V}}(t) :=e^{-n^2t^2/2}a_{\ket{T,V}}(t)\) and \(\delta \tilde{f}_{\ket{T,V}}(t) := f_{\ket{T,V}}(t) - \tilde{a}_{\ket{T,V}}(t)\), then the average of the cross term \(\mathbb{E}[\mathrm{Re}(\tilde{a}_{\ket{T,V}}(t)^*\delta \tilde{f}_{\ket{T,V}}(t))]\) becomes zero. First, \(\mathbb{E}[|\tilde{a}_{\ket{T,V}}(t)|^2]\) is
\begin{align}
    \label{eqn:bipartite_avg_a_m_2}
    \mathbb{E}[|\tilde{a}_{\ket{T,V}}(t)|^2] = e^{-n^2t^2}\mathbb{E}[|a_{\ket{T,V}}(t)|^2] = e^{-n^2t^2}t^{2m}m!.
\end{align}
Second, we show \(\mathbb{E}[\mathrm{Re}(\tilde{a}_{\ket{T,V}}(t)^*\delta \tilde{f}_{\ket{T,V}}(t))] = 0\). From Eqs.~\eqref{eqn:bipartite_avg_a_m_1} and \eqref{eqn:bipartite_avg_cross_term_1},
\begin{multline}
    \mathbb{E}[\mathrm{Re}(\tilde{a}_{\ket{T,V}}(t)^* f_{\ket{T,V}}(t))] = e^{-n^2t^2/2}\mathbb{E}[\mathrm{Re}(a_{\ket{T,V}}(t)^*f_{\ket{T,V}}(t))] \\=e^{-n^2t^2/2}\left(\mathbb{E}[\mathrm{Re}(a_{\ket{T,V}}(t)^*\delta f_{\ket{T,V}}(t))] +\mathbb{E}[|a_{\ket{T,V}}(t)|^2]\right) = e^{-n^2t^2}t^{2m}m!,
\end{multline}
and thus \(\mathbb{E}[\mathrm{Re}(\tilde{a}_{\ket{T,V}}(t)^*\delta\tilde{f}_{\ket{T,V}}(t))] = \mathbb{E}[\mathrm{Re}(\tilde{a}_{\ket{T,V}}(t)^*f_{\ket{T,V}}(t))]-\mathbb{E}[|\tilde{a}_{\ket{T,V}}(t)|^2] = 0\). \(\mathbb{E}[|\delta \tilde{f}_{\ket{T,V}}(t)|^2]\) is therefore
\begin{align}
    \mathbb{E}[|\delta\tilde{f}_{\ket{T,V}}(t)|^2] = \mathbb{E}[p_{\ket{T,V}}(t)]-\mathbb{E}[|\tilde{a}_{\ket{T,V}}(t)|^2] = e^{-n^2t^2}\sum_{\alpha=1}^{\infty}\frac{t^{2m+4\alpha}D^{(m)}(n,m+2\alpha)^2}{(m+2\alpha)!},
\end{align}
and the ratio \(g_m(t) = \mathbb{E}[|\delta \tilde{f}_{\ket{T,V}}(t)|^2]/\mathbb{E}[|\tilde{a}_{\ket{T,V}}(t)|^2]\) becomes
\begin{align}
    \label{eqn:bipartite_gt}
    g_m(t) = \sum_{\alpha=1}^{\infty}\frac{t^{4\alpha}D^{(m)}(n,m+2\alpha)^2}{m!(m+2\alpha)!}.
\end{align}
Note that \(g_m(t)\) depends on \((T,V)\) only through \(m\). Therefore, the average of the output probability is written as
\begin{align}
    \mathbb{E}[p_{\ket{T,V}}(t)] = (1+g_m(t))\mathbb{E}[|\tilde{a}_{\ket{T,V}}(t)|^2].
\end{align}

\subsection{The proof of Lemma~\ref{lemm:balanced_gt} and Theorem~\ref{thm:balanced_prob}}
\label{subapp:balanced_prob}

\begin{proof}[The proof of Lemma~\ref{lemm:balanced_gt}]
    Suppose \(2 \leq m \leq n\) and \(mnt^2 \leq \kappa <1\). First, consider an upper bound of \(D^{(m)}(n,m+2\alpha) = (m+2\alpha)![x^{m+2\alpha}](\sinh x)^m(\cosh x)^{n-m}\). Since \(6^k k! \leq (2k+1)!\) and \(2^k k! \leq (2k)!\) for \(k = 0,1,2,\dots\), we have \([x^k](\sinh x/x) \leq [x^k]\exp(x^2/6)\) and \([x^k](\cosh x) \leq [x^k]\exp(x^2/2)\), which implies
        \begin{multline}
            D^{(m)}(n,m+2\alpha) =(m+2\alpha)![x^{m+2\alpha}](\sinh x)^m(\cosh x)^{n-m} \\
            \leq (m+2\alpha)![x^{2\alpha}]\exp \left[\frac{(3n-2m)x^2}{6}\right] = \frac{(m+2\alpha)!(3n-2m)^\alpha}{6^\alpha \alpha!}.
        \end{multline}
        Therefore,
        \begin{align}
            g_m(t) \leq \sum_{\alpha=1}^{\infty}\frac{(m+2\alpha)!}{m!(\alpha!)^2}\left[\frac{(3n-2m)t^2}{6}\right]^{2\alpha}.
        \end{align}
        Moreover, since \((m+2\alpha)!/[m!(\alpha!)^2] = \prod_{j=1}^{\alpha}(m+2j)(m+2j-1)/j^2 \leq \prod_{j=1}^{\alpha}(m+2j)^2/j^2\leq (m+2)^{2\alpha}\), \(3n-2m \leq 3n\) and \(m+2 \leq 2m\) for \(2 \leq m\),
        \begin{align}
            g_m(t) \leq \sum_{\alpha=1}^{\infty}\left[\frac{(3n-2m)(m+2)t^2}{6}\right]^{2\alpha} \leq \sum_{\alpha=1}^{\infty} (mnt^2)^{2\alpha} \leq \sum_{\alpha=1}^{\infty}\kappa^{2\alpha} =\frac{\kappa^2}{1-\kappa^2}.
        \end{align}
\end{proof}

\begin{proof}[The proof of Theorem~\ref{thm:balanced_prob}]
    Suppose \(2 \leq m \leq n\) and \(0 < \delta,\epsilon<1\). Take \(\kappa \leq \sqrt{\delta^2\epsilon^2/(\delta^2\epsilon^2 + 20)}\) and \(t \leq \sqrt{\kappa/(mn)}\), and consider a state \(\ket{T,V}\) with \(|T|=|V|=m\). By Markov's inequality,
    \begin{gather}
        \mathrm{Pr}\left[|\tilde{a}_{\ket{T,V}}(t)|^2 \geq \frac{2e^{-n^2t^2}t^{2m}m!}{\delta}\right] \leq \frac{\delta}{2}, \\
        \mathrm{Pr}\left[|\delta\tilde{f}_{\ket{T,V}}(t)|^2 \geq \frac{e^{-n^2t^2}t^{2m}m!\delta\epsilon^2}{10}\right] \leq \frac{10g_m(t)}{\delta\epsilon^2}.
    \end{gather}
    Since \(mnt^2 \leq \kappa <1\), by Lemma~\ref{lemm:balanced_gt},
    \begin{align}
        g_m(t) \leq \frac{\kappa^2}{1-\kappa^2} \leq \frac{\delta^2\epsilon^2}{20}.
    \end{align}
    Thus
\begin{align}
    \frac{10}{\delta\epsilon^2}g_m(t) \leq \frac{10}{\delta \epsilon^2}\cdot\frac{\delta^2\epsilon^2}{20} = \frac{\delta}{2}.
\end{align}
Therefore, \(|\tilde{a}_{\ket{T,V}}(t)|^2 \leq 2e^{-n^2t^2}t^{2m}m!/\delta\) and \(|\delta \tilde{f}_{\ket{T,V}}(t)|^2 \leq e^{-n^2t^2}t^{2m}m!\delta\epsilon^2/10\) hold with probability at least \(1-\delta/2 -10g_m(t)/(\delta\epsilon^2) \geq 1-\delta\) over \(B\). On the good event, by the Cauchy--Schwarz inequality,
\begin{align}
    |2\mathrm{Re}(\tilde{a}_{\ket{T,V}}(t)^*\delta\tilde{f}_{\ket{T,V}}(t))| \leq 2\sqrt{|\tilde{a}_{\ket{T,V}}(t)|^2\cdot|\delta \tilde{f}_{\ket{T,V}}(t)|^2} \leq e^{-n^2t^2}t^{2m}m!\sqrt{\frac{4}{5}}\epsilon.
\end{align}
This implies that \(p_{\ket{T,V}}(t)\) estimates \(e^{-n^2t^2}t^{2m}\Per(B_{T,V})^2 = |\tilde{a}_{\ket{T,V}}(t)|^2\) within additive error \(\left(\frac{\delta\epsilon}{10} + \sqrt{\frac{4}{5}}\right)\epsilon e^{-n^2t^2}t^{2m}m! \leq \epsilon e^{-n^2t^2}t^{2m}m!\) with probability at least \(1-\delta\) over \(B\). Consequently, the rescaled output probability \(p_{\ket{T,V}}(t)/(e^{-n^2t^2}t^{2m})\) estimates \(\Per(B_{T,V})^2\) within additive error \(\epsilon m!\) with probability at least \(1-\delta\) over \(B\).
\end{proof}

\subsection{Approximate sampling of balanced bipartite Ising spin dynamics}
\label{subapp:balanced_approx_samp}

Let \(P_m(t)\) be the probability of obtaining a state \(\ket{T,V}\) with \(|T|=|V|=m\). Its average is
\begin{align}
    \mathbb{E}[P_m(t)] = \sum_{|T|=|V|=m}\mathbb{E}[p_{\ket{T,V}}(t)] = \sum_{|T|=|V|=m}(1+g_m(t))\mathbb{E}[|\tilde{a}_{\ket{T,V}}(t)|^2] = (1+g_m(t))M(m,t),
\end{align}
where \(M(m,t) := \sum_{|T|=|V|=m}\mathbb{E}[|\tilde{a}_{\ket{T,V}}(t)|^2]\). As for \(\mathbb{E}[p_{\ket{T,V}}(t)]\), \(M(m,t)\) sets the scale of \(\mathbb{E}[P_m(t)]\) and \(g_m(t)\) gives the relative correction. Explicitly,
\begin{align}
    M(m,t) = \sum_{|T|=|V|=m}e^{-n^2t^2}t^{2m}m! = \binom{n}{m}^2e^{-n^2t^2}t^{2m}m! = e^{-\lambda}\frac{\lambda^m}{m!}\prod_{j=0}^{m-1}\left(1-\frac{j}{n}\right)^2,
\end{align}
where \(\lambda = n^2t^2\). It contains the Poisson probability \(e^{-\lambda}\lambda^m/m!\) of \(m\) with mean \(\lambda\), which is maximized near \(m = \lambda\). Precisely, from Stirling's formula,
\begin{align}
    e^{-\lambda}\frac{\lambda^{m}}{m!} = \frac{1}{\sqrt{2\pi m}}\exp\left[-\lambda + m -m\ln\left(\frac{m}{\lambda}\right)\right]\cdot\left[1 + O\left(\frac{1}{m}\right)\right],
\end{align}
so that, at \(m = \lambda\),
\begin{align}
    e^{-\lambda}\frac{\lambda^m}{m!} = \frac{1}{\sqrt{2\pi\lambda}}[1 + O(\lambda^{-1})].
\end{align}
The Poisson probability at \(m = \lambda\) is thus of order \(1/\sqrt{\lambda}\). Since the standard deviation of the Poisson distribution is \(\sqrt{\lambda}\), the sum of \(M(m,t)\) over \(|m-\lambda| \leq \sqrt{\lambda}\) is of constant order. As mentioned in Sec.~\ref{subsec:balanced_samp}, we set the propagation time \(t\) such that the rescaled output probability of any fixed spin state \(\ket{T,V}\) with \(|T|=|V|=m\) and \(|m-\lambda|\leq \sqrt{\lambda}\) estimates the squared permanent of an \(m \times m\) Gaussian matrix within additive error. We then choose \(m\) uniformly in the window, and hide an \(m\times m\) Gaussian matrix in the state \(\ket{T,V}\) with \((T,V)\) chosen uniformly among pairs with \(|T|=|V|=m\).

Let \(0 < \kappa <1\) be given, where \(\kappa\) may depend on \(n\) as long as \(\sqrt{\kappa n} \geq cn^{d}\) for some constants \(c,d>0\), and let \(\lambda >0\) be the solution of \(\lambda(\lambda+\sqrt{\lambda})/n = \kappa\):
\begin{align}
    \lambda = \sqrt{\kappa n}\left[1 - \frac{1}{2(\kappa n)^{1/4}} + O((\kappa n)^{-1/2})\right] \leq \sqrt{\kappa n},
\end{align}
and let \(t = \sqrt{\lambda}/n\), i.e., \(\lambda = n^2t^2\). We define \(I := \{m \in \mathbb{Z}\mid |m - \lambda| \leq \sqrt{\lambda}, m \geq 2\}\). Then, for \(\lambda \geq 4\), the size of \(I\) satisfies
\begin{align}
    2\sqrt{\lambda}- 1 \leq |I| \leq 2\sqrt{\lambda} +1,
\end{align}
so that \(|I| = 2\sqrt{\lambda} + O(1)\).

Every \(m \in I\) can be written as \(m = \lambda +x\sqrt{\lambda}\) with \(|x| \leq 1\). By Stirling's formula, the Poisson probability factor in \(M(m,t)\) becomes
\begin{align}
    e^{-\lambda}\frac{\lambda^m}{m!} = \frac{e^{-x^2/2}}{\sqrt{2\pi\lambda}}[1 + O(\lambda^{-1/2})].
\end{align}
By Weierstrass's inequality, the product term is bounded below by
\begin{multline}
    \prod_{j=0}^{m-1}\left(1-\frac{j}{n}\right)^2 \geq \left(1 - \frac{m(m-1)}{2n}\right)^2 \geq\left(1-\frac{m^2}{2n}\right)^2 \geq \left(1 -\frac{(\lambda+\sqrt{\lambda})^2}{2n} \right)^2 \\\geq \left[1 - \frac{\kappa}{2}\left(1 + \frac{1}{\sqrt{\lambda}}\right)\right]^2 = \left(1-\frac{\kappa}{2}\right)^2[1+O(\lambda^{-1/2})].
\end{multline}
Therefore,
\begin{align}
    M(m,t) \geq \frac{e^{-x^2/2}}{\sqrt{2\pi\lambda}}\left(1-\frac{\kappa}{2}\right)^2[1 + O(\lambda^{-1/2})]
\end{align}
and
\begin{multline}
    \label{eqn:balanced_Mmt}
    \sum_{m \in I}M(m,t) \geq |I|\min_{m \in I}M(m,t) \geq (2\sqrt{\lambda}+O(1))\cdot \frac{e^{-1/2}}{\sqrt{2\pi\lambda}}\left(1-\frac{\kappa}{2}\right)^2[1 + O(\lambda^{-1/2})] \\= \sqrt{\frac{2}{\pi}}e^{-1/2}\left(1 - \frac{\kappa}{2}\right)^2[1 + O((\kappa n)^{-1/4})].
\end{multline}

For \(\kappa n\) large enough that \(\lambda \geq \frac{1}{2}\sqrt{\kappa n}\) and \(\lambda \geq 4\), we have \(\min I \geq \sqrt{\kappa n}/4 \geq (c/4)n^{d}\), so the assumption of Problem~\ref{prob:ch3_window_GPE_pm} holds. Let \(Z\) denote the random variable \((m,T,V)\) obtained by choosing \(m\) uniformly in \(I\) and then \((T,V)\) uniformly among pairs with \(|T|=|V|=m\), so that
\begin{align}
    \mathrm{Pr}\left[Z = (m,T,V)\right] = \frac{1}{|I| \binom{n}{m}^2}.
\end{align}

The following lemma shows that when the ideal output distribution of the balanced bipartite Ising spin dynamics \(\mathcal{D}_B(t) = \{p_{\ket{T,V}}(t)\}_{T,V \subseteq [n]}\) and its approximate distribution \(\tilde{\mathcal{D}}_B(t) = \{q_{\ket{T,V}}(t)\}_{T,V \subseteq [n]}\) with \(\|\tilde{\mathcal{D}}_B(t) - \mathcal{D}_B(t) \| \leq \beta\) are given for some \(\beta >0\), the difference between the two output probabilities of the state \(\ket{T,V}\) with \(|T|=|V|=m\) where \((m,T,V)\) is chosen from \(Z\) is of order \(\beta\cdot\mathrm{Pr}[Z = (m,T,V)]\).
\begin{lemma}
    \label{lemm:balanced_hiding}
    Let \(\mathcal{D}_B(t) = \{p_{\ket{T,V}}(t)\}_{T,V\subseteq [n]}\) and \(\tilde{\mathcal{D}}_B(t) = \{q_{\ket{T,V}}(t)\}_{T,V \subseteq [n]}\) with \(\|\tilde{\mathcal{D}}_B(t) -\mathcal{D}_B(t) \| \leq \beta\), and let \(0 < \delta <1\) be given. Let \((m,T,V)\) be drawn from \(Z\). Then
    \begin{align}
        |q_{\ket{T,V}}(t) - p_{\ket{T,V}}(t)| \leq \frac{2\beta}{\delta |I| \binom{n}{m}^2}
    \end{align}
    with probability at least \(1 - \delta\) over \(Z\), for every \(B\).
\end{lemma}
\begin{proof}
    Under \(Z\), \(|I|\binom{n}{m}^2|q_{\ket{T,V}}(t)-p_{\ket{T,V}}(t)|\) is a nonnegative random variable. The average is
    \begin{multline}
        \underset{(m,T,V) \sim Z}{\mathbb{E}}\left[|I|\binom{n}{m}^2|q_{\ket{T,V}}(t) - p_{\ket{T,V}}(t)|\right] = \sum_{m \in I}\sum_{|T|=|V|=m}\frac{1}{|I|\binom{n}{m}^2}|I|\binom{n}{m}^2|q_{\ket{T,V}}(t) - p_{\ket{T,V}}(t)| \\= \sum_{m \in I}\sum_{|T|=|V|=m}|q_{\ket{T,V}}(t) - p_{\ket{T,V}}(t)| \leq \sum_{T,V \subseteq [n]}|q_{\ket{T,V}}(t) - p_{\ket{T,V}}(t)| \leq 2\beta.
    \end{multline}
    Therefore, by Markov's inequality,
    \begin{align}
        \underset{(m,T,V)\sim Z}{\mathrm{Pr}}\left[|I|\binom{n}{m}^2|q_{\ket{T,V}}(t) - p_{\ket{T,V}}(t)| \geq \frac{2\beta}{\delta}\right] \leq \delta.
    \end{align}
    This implies that
    \begin{align}
        |q_{\ket{T,V}}(t) - p_{\ket{T,V}}(t)| \leq \frac{2\beta}{\delta|I|\binom{n}{m}^2}
    \end{align}
    with probability at least \(1-\delta\) over \(Z\).
\end{proof}

Now we prove Theorems~\ref{thm:balanced_samp} and \ref{thm:balanced_lower_prob}.
\begin{proof}[The proof of Theorem~\ref{thm:balanced_samp}]
    Let \((m,X)\) be an input of Problem~\ref{prob:ch3_window_GPE_pm} for the window \(I\), that is, \(m \sim \unif(I)\) and \(X \sim \mathcal{N}(0,1)^{m \times m}\). Choose \((T,V)\) uniformly among pairs with \(|T|=|V|=m\), and let \(B\) be the \(n \times n\) matrix with \(B_{T,V} = X\) whose other entries are independent standard Gaussians. Then \(B \sim \mathcal{N}(0,1)^{n \times n}\), and \((m,T,V)\) is distributed as \(Z\) and is independent of \(B\). Since \(mnt^2 \leq \lambda(\lambda+\sqrt{\lambda})/n = \kappa<1\) and \(\kappa \leq \delta\epsilon/\sqrt{321} \leq \sqrt{\delta^2\epsilon^2/(\delta^2\epsilon^2+320)}\), by Lemma~\ref{lemm:balanced_gt}, \(g_m(t) \leq \kappa^2/(1-\kappa^2) \leq \delta^2\epsilon^2/320\). 
    
    As in the proof of Theorem~\ref{thm:balanced_prob}, by Markov's inequality, for every fixed \((m,T,V)\), \(|\tilde{a}_{\ket{T,V}}(t)|^2 \leq 4e^{-n^2t^2}t^{2m}m!/\delta\) and \(|\delta \tilde{f}_{\ket{T,V}}(t)|^2 \leq e^{-n^2t^2}t^{2m}m!\delta\epsilon^2/72\) hold with probability at least \(1-\delta/4 -72g_m(t)/(\delta\epsilon^2) \geq 1-19\delta/40\) over \(B\). On the good event, by the Cauchy--Schwarz inequality, \(|2\mathrm{Re}(\tilde{a}_{\ket{T,V}}(t)^*\delta\tilde{f}_{\ket{T,V}}(t))| \leq e^{-n^2t^2}t^{2m}m!\sqrt{2/9}\,\epsilon\). Since \(\delta\epsilon/72 + \sqrt{2/9} \leq 1/2\), for every fixed \((m,T,V)\) the following hold with probability at least \(1 - 19\delta/40\) over \(B\):
    \begin{gather}
        |p_{\ket{T,V}}(t) - |\tilde{a}_{\ket{T,V}}(t)|^2| \leq \frac{\epsilon}{2}e^{-n^2t^2}t^{2m}m!,\\
        |\tilde{a}_{\ket{T,V}}(t)|^2 \leq \frac{4}{\delta}e^{-n^2t^2}t^{2m}m!.
    \end{gather}
    In particular, 
    \begin{align}
        p_{\ket{T,V}}(t) \leq \left(\frac{4}{\delta} + \frac{\epsilon}{2}\right)e^{-n^2t^2}t^{2m}m! \leq \frac{5}{\delta}e^{-n^2t^2}t^{2m}m!,
    \end{align}
    using \(\epsilon\delta \leq 2\).

    Suppose there exists an algorithm \(\mathcal{S}\) that samples from \(\tilde{\mathcal{D}}_B(t)\) with \(\|\tilde{\mathcal{D}}_B(t) - \mathcal{D}_B(t)\| \leq \beta\) in \(\poly(n,1/\beta)\) time, and we set \(\beta = 5\delta \epsilon |I| \min_{m \in I}M(m,t)/84\). By Lemma~\ref{lemm:balanced_hiding},
    \begin{multline}
        |q_{\ket{T,V}}(t) - p_{\ket{T,V}}(t)| \leq \frac{4\beta}{\delta|I|\binom{n}{m}^2} = \frac{5}{21}\epsilon\binom{n}{m}^{-2}\min_{m' \in I}M(m',t) \\ \leq \frac{5}{21}\epsilon\binom{n}{m}^{-2}M(m,t) = \frac{5}{21} \epsilon e^{-n^2t^2}t^{2m}m!
    \end{multline}
    with probability at least \(1 - \delta /2\) over \(Z\). Moreover, by Stockmeyer's approximate counting~\cite{Stockmeyer1983}, given the code of \(\mathcal{S}\), there is a \(\mathrm{BPP}^{\mathrm{NP}}\) algorithm that, for any polynomial \(\phi\), outputs \(\hat{q}\) with
    \begin{align}
        |\hat{q}-q_{\ket{T,V}}(t)| \leq \frac{q_{\ket{T,V}}(t)}{\phi(n)}
    \end{align}
    with probability at least \(1 - 2^{-n}\) over its internal randomness. If we run this algorithm \(K = O(\log(1/\delta))\) times, then we obtain \(\hat{q}\) satisfying the same bound with probability at least \(1-\delta/40\) by taking the median. Therefore,
    \begin{align}
        |\hat{q} - |\tilde{a}_{\ket{T,V}}(t)|^2| &\leq |\hat{q}- q_{\ket{T,V}}(t)| + |q_{\ket{T,V}}(t) - p_{\ket{T,V}}(t)| + |p_{\ket{T,V}}(t) - |\tilde{a}_{\ket{T,V}}(t)|^2| \nonumber
        \\ &\leq \frac{q_{\ket{T,V}}(t)}{\phi(n)} + \frac{5}{21}\epsilon e^{-n^2t^2}t^{2m}m! + \frac{\epsilon}{2}e^{-n^2t^2}t^{2m}m! \nonumber
        \\&\leq \left[\frac{5}{\phi(n)\delta} + \left(\frac{1}{\phi(n)}+1\right)\frac{5\epsilon}{21} + \frac{\epsilon}{2}\right]e^{-n^2t^2}t^{2m}m!.
    \end{align}
    Take \(\phi(n) = 20/(\delta\epsilon)\). Then
    \begin{align}
        \left[\frac{5}{\phi(n)\delta} + \left(\frac{1}{\phi(n)}+1\right)\frac{5\epsilon}{21} + \frac{\epsilon}{2}\right] = \left[\frac{\epsilon}{4} + \left(\frac{\delta\epsilon}{20}+1\right)\frac{5\epsilon}{21} + \frac{\epsilon}{2}\right] \leq \epsilon.
    \end{align}

    Therefore, \(|\hat{q}-|\tilde{a}_{\ket{T,V}}(t)|^2| \leq \epsilon e^{-n^2t^2}t^{2m}m!\) with probability at least \(1 - 19\delta/40 - \delta/2 - \delta/40 = 1-\delta\) over \(B\), \(Z\), and the internal randomness, so that \(\hat{q}/(e^{-n^2t^2}t^{2m})\) estimates \(\Per(B_{T,V})^2 = \Per(X)^2\) within additive error \(\epsilon m!\). In conclusion, Problem~\ref{prob:ch3_window_GPE_pm} with \((I,\delta,\epsilon)\) is solvable in \(\mathrm{BPP}^{\mathrm{NP}}\).
\end{proof}

\begin{proof}[The proof of Theorem~\ref{thm:balanced_lower_prob}]
    Let \(\kappa\), \(\lambda\), \(t\), and \(I\) be as in Theorem~\ref{thm:balanced_samp}. In particular, \(\kappa \leq \sqrt{1/321} \leq 1/17\).
    \(P_I(t)\) is decomposed into three parts:
    \begin{gather}
        P_I(t) = A_I(t) + 2X_I(t) + F_I(t),
        \\ A_I(t) := \sum_{m \in I}A_m(t) := \sum_{m \in I}\sum_{|T|=|V|=m}|\tilde{a}_{\ket{T,V}}(t)|^2,
        \\ X_I(t) := \sum_{m \in I}X_m(t) := \sum_{m \in I}\sum_{|T|=|V|=m}\mathrm{Re}(\tilde{a}_{\ket{T,V}}(t)^*\delta \tilde{f}_{\ket{T,V}}(t)),
        \\ F_I(t) := \sum_{m \in I}F_m(t) := \sum_{m \in I}\sum_{|T|=|V|=m}|\delta \tilde{f}_{\ket{T,V}}(t)|^2.
    \end{gather}
    Since \(F_I(t) \geq 0\), \(A_I(t) - 2|X_I(t)| \leq P_I(t)\).
    
    First, since \(mnt^2 \leq \kappa\) for all \(m \in I\), by Lemma~\ref{lemm:balanced_gt}
    \begin{align}
        g_m(t) \leq \frac{\kappa^2}{1-\kappa^2} \leq 1/320
    \end{align}
    for all \(m \in I\). The average of \(F_I(t)\) is
    \begin{multline}
        \mathbb{E}[F_I(t)] = \sum_{m\in I}\sum_{|T|=|V|=m}\mathbb{E}[|\delta \tilde{f}_{\ket{T,V}}(t)|^2] = \sum_{m \in I} \sum_{|T|=|V|=m}g_m(t)\mathbb{E}[|\tilde{a}_{\ket{T,V}}(t)|^2]
        \\ = \sum_{m \in I}g_m(t)\mathbb{E}[A_m(t)] \leq \frac{\kappa^2}{1 - \kappa^2}\sum_{m \in I}\mathbb{E}[A_m(t)] = \frac{\kappa^2}{1-\kappa^2}\mathbb{E}[A_I(t)] \leq \frac{1}{320}\mathbb{E}[A_I(t)].
    \end{multline}
    Therefore, by Markov's inequality, for \(0 <\eta <1\),
    \begin{align}
        \mathrm{Pr}\left[F_I(t) \geq \frac{1}{320\eta}\mathbb{E}[A_I(t)]\right] \leq \eta,
    \end{align}
    which implies that \(F_I(t) \leq \mathbb{E}[A_I(t)]/(320\eta)\) with probability at least \(1 - \eta\) over \(B\).

    Second, the average of \(A_I(t)\) is
    \begin{multline}
        \mathbb{E}[A_I(t)] = \sum_{m \in I}\sum_{|T|=|V| = m}\mathbb{E}[|\tilde{a}_{\ket{T,V}}(t)|^2] = \sum_{m \in I}\sum_{|T|=|V|=m}e^{-n^2t^2}t^{2m}m! \\= \sum_{m \in I}\binom{n}{m}^2e^{-n^2t^2}t^{2m}m! = \sum_{m \in I}M(m,t) \geq |I|\min_{m \in I}M(m,t).
    \end{multline}
    In particular, \(\mathbb{E}[A_m(t)] = M(m,t)\). Now consider \(A_m(t)\). It can be written as
    \begin{align}
        A_m(t) = \sum_{|T|=|V|=m}|\tilde{a}_{\ket{T,V}}(t)|^2 =e^{-n^2t^2}t^{2m}\sum_{|T|=|V|=m}\Per(B_{T,V})^2 =: e^{-n^2t^2}t^{2m}S_m,
    \end{align}
    where \(S_m = \sum_{|T|=|V|=m}\Per(B_{T,V})^2\) is the sum of squared permanents of submatrices of the same size \(m \times m\). Since the relative variance of \(A_m(t)\) is
    \begin{align}
        \frac{\mathrm{Var}(A_m(t))}{\mathbb{E}[A_m(t)]^2} = \frac{\mathrm{Var}(S_m)}{\mathbb{E}[S_m]^2},
    \end{align}
    it is enough to compute the relative variance of \(S_m\). From Appendix~\ref{subapp:sum_perm},
    \begin{align}
        \frac{\mathrm{Var}(S_m)}{\mathbb{E}[S_m]^2} = \sum_{s=1}^{m}(s+1)\prod_{l=0}^{s-1}\left(\frac{m-l}{n-l}\right)^2 \leq \sum_{s=1}^{\infty}(s+1)\left(\frac{m}{n}\right)^{2s} = \frac{(m^2/n^2)(2-m^2/n^2)}{(1-m^2/n^2)^2}.
    \end{align}
    Since
    \begin{align}
        \frac{m^2}{n^2} \leq \frac{(\lambda+\sqrt{\lambda})^2}{n^2} = \frac{\kappa}{n}\left(1 + \frac{1}{\sqrt{\lambda}}\right) \leq \frac{2\kappa}{n} \leq \frac{2}{17n}
    \end{align}
    for all \(m \in I\), by Chebyshev's inequality,
    \begin{multline}
        \mathrm{Pr}\left[|A_m(t) - \mathbb{E}[A_m(t)]| \geq \frac{1}{a}\mathbb{E}[A_m(t)]\right] \leq a^2\frac{\mathrm{Var}(S_m)}{\mathbb{E}[S_m]^2} \leq a^2\frac{(m^2/n^2)(2-m^2/n^2)}{(1-m^2/n^2)^2} \\ \leq \frac{2a^2}{17n}\frac{2}{(1-2/17)^2} = \frac{68a^2}{225n}.
    \end{multline}
    This implies that for each \(m \in I\), \(A_m(t)\) lies within \((1\pm 1/a)\mathbb{E}[A_m(t)]\) with probability at least \(1 - 68a^2/(225n)\) over \(B\). Therefore, \(A_I(t)\) lies within \((1 \pm 1/a)\mathbb{E}[A_I(t)]\) with probability at least \(1 - 68a^2|I|/(225n)\) over \(B\).

    By the Cauchy--Schwarz inequality,
    \begin{align}
        |X_I(t)| \leq \sum_{m \in I}|X_m(t)| \leq \sum_{m \in I}\sqrt{A_m(t)F_m(t)} \leq \sqrt{A_I(t)F_I(t)}.
    \end{align}
    Therefore, on the good event,
    \begin{gather}
        P_I(t) \geq A_I(t) - 2|X_I(t)| \geq A_I(t) - 2\sqrt{A_I(t)F_I(t)} \geq \left[\left(1-\frac{1}{a}\right) - 2\sqrt{\frac{1}{320\eta}\left(1+\frac{1}{a}\right)}\right]\mathbb{E}[A_I(t)].
    \end{gather}
    If we set \(\eta = 1/10\) and \(a = 3\), \(P_I(t) \geq 0.258\mathbb{E}[A_I(t)] \) with probability at least \(1 - \eta - 68a^2|I|/(225n) = 0.9 - 68|I|/(25n)\).
    Moreover, from Eq.~\eqref{eqn:balanced_Mmt},
    \begin{align}
        \mathbb{E}[A_I(t)] \geq |I|\min_{m \in I}M(m,t) \geq \sqrt{\frac{2}{\pi}}e^{-1/2}\left(1-\frac{\kappa}{2}\right)^2[1 + O(\lambda^{-1/2})],
    \end{align}
    so
    \begin{align}
        P_I(t) \geq 0.258\sqrt{\frac{2}{\pi}}e^{-1/2}\left(1-\frac{\kappa}{2}\right)^2[1+O(\lambda^{-1/2})] \geq 0.117\left[1+O(\lambda^{-1/2})\right] = 0.117\left[1+ O((\kappa n)^{-1/4})\right]
    \end{align}
    with probability at least \(0.9 - 68|I|/(25n)\) over \(B\).
\end{proof}

\subsection{The proof of Lemma~\ref{lemm:balanced_add}, Proposition~\ref{prop:balanced}, and Theorem~\ref{thm:balanced_hardness}}
\label{subapp:balanced_add}
\begin{proof}[The proof of Lemma~\ref{lemm:balanced_add}]
    Let \(I \subseteq [n]\) be nonempty with \(\min I \geq cn^d\) for some constants \(c,d >0\), and let \(0 < \delta,\epsilon <1\). By Conjecture~\ref{conj:real_PACC}, for all \(m \in I\),
    \begin{align}
        \underset{X \sim \mathcal{N}(0,1)^{m \times m}}{\mathrm{Pr}}\left[\Per(X)^2 \geq\frac{m!}{p(m,2/\delta)^2}\right] \geq 1- \frac{\delta}{2},
    \end{align}
    where \(p\) is the polynomial in Conjecture~\ref{conj:real_PACC}. Set \(\eta = \max_{m \in I}p(m,2/\delta)^2\), and set \(\epsilon' = \epsilon/\eta\). Suppose \(\mathcal{O}_{\pm}\) is an algorithm that solves Problem~\ref{prob:ch3_window_GPE_pm} with \((I,\delta/2,\epsilon')\):
    \begin{align}
        \underset{\substack{m \sim \unif(I) \\ X \sim \mathcal{N}(0,1)^{m \times m}}}{\mathrm{Pr}}\left[ |\mathcal{O}_{\pm}(X) - \Per(X)^2| \leq \epsilon'm!\right] \geq 1- \frac{\delta}{2}
    \end{align}
    in \(\poly(n,1/\epsilon' , 2/\delta)\) time.
    Therefore,
    \begin{align}
        |\mathcal{O}_{\pm}(X) - \Per(X)^2 | \leq \epsilon'm! \leq \frac{\epsilon p(m,2/\delta)^2\Per(X)^2}{\eta} \leq \epsilon\Per(X)^2
    \end{align}
    with probability at least \(1 - \delta\) over \(m\) and \(X\). Since \(\eta = \poly(n,1/\delta)\), \(\mathcal{O}_{\pm}\) solves Problem~\ref{prob:ch3_window_GPE_times} with \((I,\delta,\epsilon)\), in time \(\poly(n,1/\epsilon',2/\delta) = \poly(n,1/\epsilon,1/\delta)\). Moreover, if Conjecture~\ref{conj:SPGC} also holds, \(\delta\) and \(\epsilon\) are the constants in it, and \(I\) is a window of the form in it, Problem~\ref{prob:ch3_window_GPE_times} with \((I,\delta,\epsilon)\) is \#P-hard, and therefore so is Problem~\ref{prob:ch3_window_GPE_pm} with \((I,\delta/2,\epsilon/\eta)\).
\end{proof}

\begin{proof}[The proof of Proposition~\ref{prop:balanced}]
    Since \(mnt^2 = m^2/n \leq (\delta/2)(\epsilon/\eta)/\sqrt{321}\), the proof of Theorem~\ref{thm:balanced_samp} holds with \(I = \{m\}\), \(\lambda = m\), and the error bounds \((\delta/2,\epsilon/\eta)\), where a Gaussian matrix is hidden only among the states with this \(m\). Thus Problem~\ref{prob:ch3_window_GPE_pm} with \((I,\delta/2,\epsilon/\eta)\) is solvable in \(\mathrm{BPP}^{\mathrm{NP}}\), and by Lemma~\ref{lemm:balanced_add}, Problem~\ref{prob:ch3_window_GPE_times} with \((I,\delta,\epsilon)\) is solvable in \(\mathrm{BPP}^{\mathrm{NP}}\). Since it is \#P-hard, \(\mathrm{P}^{\#\mathrm{P}} \subseteq \mathrm{BPP}^{\mathrm{NP}}\), and by Toda's theorem~\cite{toda1991}, the polynomial hierarchy collapses to the third level.
\end{proof}

\begin{proof}[The proof of Theorem~\ref{thm:balanced_hardness}]
    Suppose that Conjectures~\ref{conj:SPGC} and \ref{conj:real_PACC} hold, and let \(\delta\) and \(\epsilon\) be the constants in Conjecture~\ref{conj:SPGC}. By Conjecture~\ref{conj:real_PACC}, there exists a polynomial \(p\) such that for all \(n'\) and \(\delta'>0\),
\begin{align}
    \underset{X \sim \mathcal{N}(0,1)^{n' \times n'}}{\mathrm{Pr}}\left[|\Per(X)| < \frac{\sqrt{n'!}}{p(n',1/\delta')}\right]<\delta'.
\end{align}
Then there are constants \(C >1\) and \(a,b > 0\) such that
\begin{align}
    \label{eqn:upper_bound_of_p_balanced}
    p(n',1/\delta') \leq Cn'^{a}\delta'^{-b}
\end{align}
for all \(n' \geq 1\) and \(0 < \delta' < 1\). Set
\begin{align}
    \kappa = \left(\frac{\delta^{1+2b}\epsilon}{2\sqrt{321}C'n^a}\right)^{1/(1+a)},
\end{align}
where \(C' = C^22^{2a+2b}\). Let \(\lambda > 0\) be the solution of \(\lambda(\lambda+\sqrt{\lambda})/n=\kappa\), and let \(I =\{m \in \mathbb{Z}\mid |m-\lambda| \leq \sqrt{\lambda},m\geq 2\}\). Then \(\lambda \leq \sqrt{\kappa n}\), and since \(\kappa n \propto n^{1/(1+a)}\), we have \(\lambda \geq \sqrt{\kappa n}/2\) and \(\lambda \geq 4\) for sufficiently large \(n\). In this case, \(\min I \geq \lambda - \sqrt{\lambda} \geq \sqrt{\kappa n}/4 \geq cn^{1/(2+2a)}\) for some \(c >0\), so \(I\) satisfies the assumption of Problem~\ref{prob:ch3_window_GPE_times} and is a window of the form in Conjecture~\ref{conj:SPGC}. Note that the propagation time \(t = \sqrt{\lambda}/n\) is \(\Theta(n^{-1+\nu})\) with \(\nu = 1/(4+4a)\).

Set \(\eta = \max_{m \in I} p(m,2/\delta)^2\). Since \(\max I \leq \lambda + \sqrt{\lambda} \leq 2\sqrt{\kappa n}\), by Eq.~\eqref{eqn:upper_bound_of_p_balanced},
\begin{align}
    \label{eqn:upper_bound_eta}
    \eta \leq C^2(\max I)^{2a}(\delta/2)^{-2b} \leq C^2 2^{2b}(2\sqrt{\kappa n})^{2a}\delta^{-2b} = C'(\kappa n)^{a}\delta^{-2b}.
\end{align}
Thus
\begin{align}
    \kappa \eta \leq C'\kappa^{1+a}n^a\delta^{-2b} = C'n^a\delta^{-2b}\frac{\delta^{1+2b}\epsilon}{2\sqrt{321}C'n^a} = \frac{\delta\epsilon}{2\sqrt{321}},
\end{align}
so that \(\kappa \leq \delta\epsilon/(2\sqrt{321}\eta)\). Therefore, with the propagation time \(t = \sqrt{\lambda}/n\), the condition of Theorem~\ref{thm:balanced_samp} is satisfied for the error bounds \((\delta/2,\epsilon/\eta)\). Suppose there is an algorithm \(\mathcal{S}\) that, given any \(B \in \mathbb{R}^{n \times n}\), samples from a distribution \(\tilde{\mathcal{D}}_{B}(t)\) such that \(\|\tilde{\mathcal{D}}_B(t) - \mathcal{D}_B(t)\| \leq \beta\) with \(\beta = 5\delta\epsilon|I|\min_{m \in I}M(m,t)/(168\eta)\) in \(\poly(n,1/\beta) = \poly(n,1/\epsilon,1/\delta)\) time. Then, by Theorem~\ref{thm:balanced_samp}, Problem~\ref{prob:ch3_window_GPE_pm} with \((I,\delta/2,\epsilon/\eta)\) is solvable in \(\mathrm{BPP}^{\mathrm{NP}}\), and by Lemma~\ref{lemm:balanced_add}, Problem~\ref{prob:ch3_window_GPE_times} with \((I,\delta,\epsilon)\) is solvable in \(\mathrm{BPP}^{\mathrm{NP}}\). By Conjecture~\ref{conj:SPGC}, \(\mathrm{P}^{\#\mathrm{P}} \subseteq \mathrm{BPP}^{\mathrm{NP}}\). By Toda's theorem~\cite{toda1991}, \(\mathrm{PH}\subseteq \mathrm{P}^{\#\mathrm{P}}\), and thus
\begin{align}
    \mathrm{PH} \subseteq \mathrm{P}^{\#\mathrm{P}} \subseteq \mathrm{BPP}^{\mathrm{NP}} \subseteq \Sigma_3^{\mathrm{P}},
\end{align}
so the polynomial hierarchy collapses to the third level.
\end{proof}

\section{General Ising spin model}
\label{app:general}

\subsection{Setup}
\label{subapp:general_setup}
Recall the Hamiltonian of the general Ising spin model on \(2n\) spins:
\begin{align}
    \tag{\ref{eqn:general_ham}}
    \hat{H} = \sum_{1 \leq i<j \leq 2n}A_{ij}\hat{\sigma}_i^{x}\hat{\sigma}_{j}^{x} = \frac{1}{2}\sum_{\substack{i,j=1 \\ i \neq j}}^{2n}A_{ij}\hat{\sigma}_i^{x}\hat{\sigma}_{j}^{x}.
\end{align}
Consider the spin state \(\ket{S}\) for \(S \subseteq [2n]\) with \(|S| = 2m\). The transition amplitude \(f_{\ket{S}}(t) = \braket{S|e^{-i\hat{H}t}|\uparrow^{2n}}\) is
\begin{align}
    \label{eqn:general_ft_original}
    f_{\ket{S}}(t) = \sum_{k=0}^{\infty}\frac{(-it)^k}{k!}\braket{S|\hat{H}^k|\uparrow^{2n}} =  \sum_{k=0}^{\infty}\frac{(-it)^k}{k!}\mu_k,
\end{align}
where \(\mu_k := \braket{S|\hat{H}^{k}|\uparrow^{2n}}\).

As in Appendix~\ref{subapp:balanced_setup}, for computing \(\mu_k\), we expand \(\ket{\uparrow^{2n}}\) and \(\ket{S}\) in the basis \(\{\ket{\pm1}\}\). We write \(\ket{\vec{s}} = \bigotimes_{i=1}^{2n}\ket{s_i}\) for \(\vec{s} \in \{\pm1\}^{2n}\). Then
\begin{align}
    \ket{\uparrow^{2n}}&=\frac{1}{\sqrt{2^{2n}}}\sum_{\vec{s} \in \{\pm1\}^{2n}}\ket{\vec{s}},\\
    \ket{S}&=\frac{1}{\sqrt{2^{2n}}}\sum_{\vec{s} \in \{\pm1\}^{2n}}\chi_S(\vec{s})\ket{\vec{s}},
\end{align}
where \(\chi_S(\vec{s}) := \prod_{i \in S}s_i\). Since \(\hat{H}^k\ket{\vec{s}} = \left(\frac{1}{2}\vec{s}^{\top}A\vec{s}\right)^k\ket{\vec{s}}\), we have
\begin{align}
\label{eqn:general_mu_k}
    \mu_k = \frac{1}{2^{2n}}\sum_{\vec{s} \in \{\pm1\}^{2n}}\chi_S(\vec{s})\left(\frac{1}{2}\vec{s}^{\top}A\vec{s}\right)^k.
\end{align}
Expanding
\begin{align}
    \left(\frac{1}{2}\vec{s}^{\top}A\vec{s}\right)^k = \left(\sum_{i<j}A_{ij}s_is_j\right)^k
    = \sum_{\substack{\vec{r},\vec{c} \in [2n]^{k}\\\forall q\in[k]:\, r_q < c_q}}\prod_{l=1}^{k}A_{r_lc_l}s_{r_l}s_{c_l}
    = \sum_{\substack{\vec{r},\vec{c} \in [2n]^{k}\\\forall q\in[k]:\, r_q < c_q}}\prod_{i=1}^{2n}s_i^{n_i(\vec{r})+n_{i}(\vec{c})}\prod_{l=1}^{k}A_{r_lc_l},
\end{align}
where \(n_i(\vec{x})\) is the number of entries of \(\vec{x}\) equal to \(i\), we obtain
\begin{align}
    \mu_k &= \frac{1}{2^{2n}}\sum_{\vec{s} \in \{\pm1\}^{2n}}\chi_S(\vec{s})\sum_{\substack{\vec{r},\vec{c} \in [2n]^{k}\\\forall q\in[k]:\, r_q < c_q}}\prod_{i=1}^{2n}s_i^{n_i(\vec{r})+n_{i}(\vec{c})}\prod_{l=1}^{k}A_{r_lc_l} \nonumber
    \\&= \frac{1}{2^{2n}}\sum_{\substack{\vec{r},\vec{c} \in [2n]^{k}\\\forall q\in[k]:\, r_q < c_q}}\prod_{i=1}^{2n}\left(\sum_{s_i \in \{\pm1\}}s_i^{n_i(\vec{r})+n_i(\vec{c})+\Delta_S(i)}\right)\prod_{l=1}^{k}A_{r_lc_l},
\end{align}
where \(\Delta_S(i)=1\) if \(i \in S\) and \(0\) otherwise. Each inner sum equals \(2\) if the exponent is even and \(0\) otherwise. Thus only the pairs \((\vec{r},\vec{c})\) in which \(n_i(\vec{r})+n_{i}(\vec{c})\) is odd for \(i \in S\) and even for \(i \notin S\) survive, each contributing \(2^{2n}\), and
\begin{align}
    \mu_k = \sum_{\substack{\vec{r},\vec{c}\in [2n]^k, \\ \forall q \in [k]:\, r_q <c_q \\
    n_i(\vec{r})+n_i(\vec{c}) \text{ odd iff } i \in S
    }} \prod_{l=1}^{k}A_{r_lc_l}.
\end{align}
If \(k < m\), for every \((\vec{r},\vec{c})\), some \(i \in S\) has \(n_i(\vec{r}) + n_i(\vec{c}) =0\), so \(\mu_k = 0\). In contrast to the balanced bipartite case, there is no parity condition on \(k\), since \(\sum_i \left[n_i(\vec{r})+n_i(\vec{c})\right] = 2k\) is always even. Thus, every \(\mu_k\) for \(k \geq m\) can be nonzero. Note that for \(k=m\), the pairs \(\{r_l,c_l\}\) of each valid pair \((\vec{r},\vec{c})\) form a perfect matching of \(S\), and each perfect matching arises from \(m!\) such \((\vec{r},\vec{c})\). Hence
\begin{align}
    \mu_m = m!\sum_{p \in \mathrm{PMP}_{2m}}\prod_{\{i,j\} \in p}(A_S)_{ij} = m!\Haf(A_S),
\end{align}
where \(\Haf(A_S)\) is the hafnian of the matrix \(A_S\), which is the submatrix of \(A\) containing rows and columns in \(S\). For a \(2k \times 2k\) symmetric matrix \(M\), the hafnian is defined by
\begin{align}
    \Haf(M) = \sum_{p \in \mathrm{PMP}_{2k}}\prod_{\{i,j\} \in p}M_{ij},
\end{align}
where \(\mathrm{PMP}_{2k}\) is the set of perfect matchings of \([2k]\).
The hafnian is the weighted sum over all perfect matchings of the graph with adjacency matrix \(M\). It is a generalization of the permanent, which is the weighted sum over all perfect matchings of a bipartite graph.

Therefore, the transition amplitude Eq.~\eqref{eqn:general_ft_original} becomes
\begin{align}
    f_{\ket{S}}(t) = \frac{(-it)^m}{m!}\mu_m +  \sum_{\alpha=1}^{\infty}\frac{(-it)^{m+\alpha}}{(m+\alpha)!}\mu_{m+\alpha} =: a_{\ket{S}}(t) + \delta f_{\ket{S}}(t),
\end{align}
where \(a_{\ket{S}}(t) = (-it)^{m}\mu_m/m! = (-it)^m\Haf(A_S)\) is the signal term and \(\delta f_{\ket{S}}(t) = f_{\ket{S}}(t) - a_{\ket{S}}(t)\) is the remainder term. Moreover, the output probability \(p_{\ket{S}}(t)\) is
\begin{align}
    \label{eqn:general_prob_1}
    p_{\ket{S}}(t) = |f_{\ket{S}}(t)|^2 = |a_{\ket{S}}(t)|^2 +2\mathrm{Re}(a_{\ket{S}}(t)^*\delta f_{\ket{S}}(t)) + |\delta f_{\ket{S}}(t)|^2.
\end{align}

\subsection{Averages of the output probability and its components}
\label{subapp:general_avg}
We consider the real symmetric Gaussian coupling matrix \(A \sim \mathcal{N}_{\mathrm{sym}}(0,1)^{2n \times 2n}\) with zero diagonal. We derive the averages of the output probability \(p_{\ket{S}}(t)\) and of its components over \(A\). 

\subsubsection{Calculation of \(\mathbb{E}[|a_{\ket{S}}(t)|^2]\)}

Since \(a_{\ket{S}}(t) = (-it)^{m}\Haf(A_S)\), we have \(|a_{\ket{S}}(t)|^2 = t^{2m}\Haf(A_S)^2\). The average is
\begin{align}
\label{eqn:general_a_m_avg}
    \mathbb{E}[|a_{\ket{S}}(t)|^2] = t^{2m}\mathbb{E}[\Haf(A_S)^2] = t^{2m}(2m-1)!!,
\end{align}
where we used \(\mathbb{E}[\Haf(A_S)^2] = (2m-1)!!\), which follows from Appendix~\ref{app:avg_haf_2} since \(A_S\) is itself a \(2m 
\times 2m\) real symmetric Gaussian matrix with zero diagonal.

\subsubsection{Calculation of \(\mathbb{E}[p_{\ket{S}}(t)]\)}
\label{subsubapp:general_pt_avg}
From Eq.~\eqref{eqn:general_mu_k}, the transition amplitude Eq.~\eqref{eqn:general_ft_original} is rewritten as
\begin{align}
    f_{\ket{S}}(t) = \braket{S|e^{-i\hat{H}t}|\uparrow^{2n}} = \frac{1}{2^{2n}}\sum_{\vec{s} \in \{\pm1\}^{2n}}\chi_S(\vec{s})\exp\left[-it\left(\frac{1}{2}\vec{s}^{\top}A\vec{s}\right)\right].
\end{align}
Therefore, \(p_{\ket{S}}(t)\) becomes
\begin{align}
    p_{\ket{S}}(t) = |f_{\ket{S}}(t)|^2
    =\frac{1}{2^{4n}}\sum_{\vec{s}_1,\vec{s}_2\in\{\pm1\}^{2n}}\chi_S(\vec{s}_1)\chi_S(\vec{s}_2)e^{-it(X_1-X_2)},
\end{align}
where \(X_i = \frac{1}{2}\vec{s}_i^\top A\vec{s}_i\). Since \(X_i\) is normally distributed as a linear combination of Gaussian variables, \(Y := X_1 - X_2\) is also normally distributed with
\begin{align}
    \mathbb{E}[Y] = 0, \quad \mathbb{E}[Y^2] = 4n^2 - \tilde{C}^2,
\end{align}
where \(\tilde{C} = \braket{\vec{s}_1,\vec{s}_2} = \vec{s}_1^\top \vec{s}_{2}\). Therefore, the average of \(p_{\ket{S}}(t)\) becomes
\begin{align}
    \mathbb{E}[p_{\ket{S}}(t)]
    =\frac{1}{2^{4n}}\sum_{\vec{s}_1,\vec{s}_2\in\{\pm1\}^{2n}}\chi_S(\vec{s}_1)\chi_S(\vec{s}_2)\mathbb{E}[e^{-itY}].
\end{align}
Note that \(\mathbb{E}[e^{-itY}] = e^{-t^2(4n^2-\tilde{C}^2)/2}\). This gives
\begin{align}
    \mathbb{E}[p_{\ket{S}}(t)]= e^{-2t^2 n^2}\sum_{k=0}^{\infty}\mathcal{F}_k(t),
\end{align}
where
\begin{align}
    \label{eqn:F_k(t)_1}
    \mathcal{F}_k(t) = \frac{1}{2^{4n}}\sum_{\vec{s}_1,\vec{s}_2\in\{\pm1\}^{2n}}\chi_S(\vec{s}_1)\chi_S(\vec{s}_2)\frac{t^{2k}\tilde{C}^{2k}}{2^k k!}.
\end{align}
Since \(\tilde{C} = \braket{\vec{s}_1,\vec{s}_2} = \sum_{i=1}^{2n}s_{1,i}s_{2,i}\), \(\tilde{C}^{2k}\) can be written as
\begin{align}
    \tilde{C}^{2k} = \sum_{\vec{r}\in [2n]^{2k}}\prod_{l=1}^{2k}s_{1,r_l}s_{2,r_l}
    = \sum_{\vec{r}\in[2n]^{2k}}\left(\prod_{i=1}^{2n}s_{1,i}^{n_i(\vec{r})}s_{2,i}^{n_i(\vec{r})}\right).
\end{align}
Therefore
\begin{align}
    &\frac{1}{2^{4n}}\sum_{\vec{s}_1,\vec{s}_2 \in \{\pm1\}^{2n}}\chi_S(\vec{s}_1)\chi_S(\vec{s}_2)
    \left(\sum_{\vec{r}\in[2n]^{2k}}\prod_{i=1}^{2n}s_{1,i}^{n_i(\vec{r})}s_{2,i}^{n_i(\vec{r})}\right) \nonumber
    \\&= \frac{1}{2^{4n}}\sum_{\vec{r}\in[2n]^{2k}}\prod_{i=1}^{2n}
    \left(\sum_{s_{1,i},s_{2,i} \in \{\pm1\}}s_{1,i}^{n_i(\vec{r})+\Delta_S(i)}s_{2,i}^{n_i(\vec{r})+\Delta_S(i)}\right) = D^{(2m)}(2n,2k),
\end{align}
where \(D^{(2m)}(2n,2k) = (2k)![x^{2k}](\sinh x)^{2m}(\cosh x)^{2(n-m)}\) is the number of vectors \(\vec{r} \in [2n]^{2k}\) such that \(n_i(\vec{r})\) is odd for \(i \in S\) and even for \(i \notin S\).
As in Appendix~\ref{subsubapp:balanced_pt_avg}, we have \(D^{(2m)}(2n,2k) = 0\) for all \(k <m\), and the lowest nonzero value is \(D^{(2m)}(2n,2m) = (2m)!\). Therefore, \(\mathcal{F}_k(t) = t^{2k}D^{(2m)}(2n,2k)/(2^k k!)\), and substituting \(k = m+\alpha\),
\begin{align}
    \mathbb{E}[p_{\ket{S}}(t)] = e^{-2t^2n^2}\sum_{\alpha=0}^{\infty}\frac{t^{2m+2\alpha}D^{(2m)}(2n,2m+2\alpha)}{2^{m+\alpha}(m+\alpha)!}.
\end{align}

\subsubsection{Calculation of \(\mathbb{E}[\mathrm{Re}\left(a_{\ket{S}}(t)^*\delta f_{\ket{S}}(t)\right)]\) and \(\mathbb{E}[|\delta f_{\ket{S}}(t)|^2]\)}
We first expand \(a_{\ket{S}}(t)^*\delta f_{\ket{S}}(t)\):
\begin{align}
    a_{\ket{S}}(t)^*\delta f_{\ket{S}}(t) = \frac{(+it)^m\mu_m}{m!}\sum_{\alpha=1}^{\infty}\frac{(-it)^{m+\alpha}\mu_{m+\alpha}}{(m+\alpha)!}
    = \sum_{\alpha=1}^{\infty}\frac{t^{2m}(-it)^{\alpha}\mu_m\mu_{m+\alpha}}{m!\,(m+\alpha)!}.
\end{align}
Since the \(\mu_k\) are real, the terms with odd \(\alpha\) are purely imaginary and drop out of the real part:
\begin{align}
    \mathrm{Re}\left(a_{\ket{S}}(t)^*\delta f_{\ket{S}}(t)\right) = \sum_{\alpha=1}^{\infty}\frac{t^{2m}(-t^2)^{\alpha}\mu_m\mu_{m+2\alpha}}{m!\,(m+2\alpha)!},
\end{align}
and its average is
\begin{align}
    \mathbb{E}[\mathrm{Re}\left(a_{\ket{S}}(t)^*\delta f_{\ket{S}}(t)\right)] = \sum_{\alpha=1}^{\infty}\frac{t^{2m}(-t^2)^\alpha}{m!\,(m+2\alpha)!}\mathbb{E}[\mu_m\mu_{m+2\alpha}].
\end{align}

By Eq.~\eqref{eqn:general_mu_k}, \(\mathbb{E}[\mu_m\mu_{m+2\alpha}]\) can be written as
\begin{align}
    \mathbb{E}[\mu_m\mu_{m+2\alpha}] = \frac{1}{2^{4n}}\sum_{\vec{s}_1,\vec{s}_2\in\{\pm1\}^{2n}}
    \chi_S(\vec{s}_1)\chi_S(\vec{s}_2)\mathbb{E}[X_{1}^{m}X_{2}^{m+2\alpha}].
\end{align}
Note that \((X_1,X_2)\sim\mathcal{N}(0,\Sigma)\) with
\begin{align}
    \Sigma = \begin{pmatrix}
        2n^2-n & \frac{1}{2}(\tilde{C}^2 - 2n) \\ \frac{1}{2}(\tilde{C}^2-2n) & 2n^2-n
    \end{pmatrix}.
\end{align}
Then by the bivariate Gaussian mixed-moment formula Eq.~\eqref{eqn:wick_mixed_moments}, \(\mathbb{E}[X_1^{m}X_2^{m+2\alpha}]\) becomes
\begin{align}
    \mathbb{E}[X_1^{m}X_2^{m+2\alpha}] = \sum_{\substack{k=0 \\ m \equiv k (\text{mod } 2)}}^{m}\binom{m}{k}\binom{m+2\alpha}{k} k!\left(\frac{\tilde{C}^2-2n}{2}\right)^{k}\left(2n^2-n\right)^{(m+\alpha -k)}(m-k-1)!! (m+2\alpha-k-1)!!.
\end{align}
As in Eq.~\eqref{eqn:F_k(t)_1}, only the \(\tilde{C}^{2m}\) term contributes to \(\mathbb{E}[\mu_m\mu_{m+2\alpha}]\), since the \(\chi\)-weighted sum of \(\tilde{C}^{2k}\) yields \(D^{(2m)}(2n,2k)\), which vanishes for \(k < m\). Thus
\begin{align}
    \mathbb{E}[\mu_m\mu_{m+2\alpha}] = \binom{m+2\alpha}{m}m!\,\frac{D^{(2m)}(2n,2m)}{2^{m}}\left(2n^2-n\right)^{\alpha}(2\alpha-1)!!=\frac{(m+2\alpha)!}{2^m(2\alpha)!}(2m)!\,(2n^2-n)^{\alpha}(2\alpha-1)!!,
\end{align}
and therefore,
\begin{align}
    \label{eqn:general_cross}
    \mathbb{E}[\mathrm{Re}(a_{\ket{S}}(t)^*\delta f_{\ket{S}}(t))] = t^{2m}(2m-1)!!\sum_{\alpha=1}^{\infty}\frac{(-t^2)^{\alpha}}{2^{\alpha}\alpha!}(2n^2-n)^{\alpha}=t^{2m}(2m-1)!!\left(e^{-t^2(2n^2-n)/2}-1\right).
\end{align}
Moreover,
\begin{align}
    \mathbb{E}[|\delta f_{\ket{S}}(t)|^2] &= \mathbb{E}[p_{\ket{S}}(t)]-\mathbb{E}[|a_{\ket{S}}(t)|^2] -2\mathbb{E}[\mathrm{Re}(a_{\ket{S}}(t)^*\delta f_{\ket{S}}(t))] \nonumber
    \\&=t^{2m}(2m-1)!! \left[e^{-2t^2n^2} - 2e^{-t^2(2n^2-n)/2} +1+e^{-2t^2n^2}\sum_{\alpha=1}^{\infty}\frac{t^{2\alpha}D^{(2m)}(2n,2m+2\alpha)}{2^{m+\alpha}(2m-1)!!\,(m+\alpha)!}\right].
    \label{eqn:general_df_avg}
\end{align}

\subsubsection{Calculation of \(\mathbb{E}[|\tilde{a}_{\ket{S}}(t)|^2]\) and \(\mathbb{E}[|\delta \tilde{f}_{\ket{S}}(t)|^2]\)}

Instead of \(a_{\ket{S}}(t)\), if we use the rescaled version \(\tilde{a}_{\ket{S}}(t) := e^{-(2n^2-n)t^2/2}a_{\ket{S}}(t)\) and \(\delta \tilde{f}_{\ket{S}}(t) := f_{\ket{S}}(t) - \tilde{a}_{\ket{S}}(t)\), then the average of the cross term \(\mathbb{E}[\mathrm{Re}(\tilde{a}_{\ket{S}}(t)^*\delta \tilde{f}_{\ket{S}}(t))]\) becomes zero. First, \(\mathbb{E}[|\tilde{a}_{\ket{S}}(t)|^2]\) is
\begin{align}
    \mathbb{E}[|\tilde{a}_{\ket{S}}(t)|^2] = e^{-(2n^2-n)t^2}\mathbb{E}[|a_{\ket{S}}(t)|^2] = e^{-(2n^2-n)t^2}t^{2m}(2m-1)!!.
\end{align}
Second, we show \(\mathbb{E}[\mathrm{Re}(\tilde{a}_{\ket{S}}(t)^*\delta\tilde{f}_{\ket{S}}(t))] = 0\). From Eqs.~\eqref{eqn:general_a_m_avg} and \eqref{eqn:general_cross},
\begin{align}
    \mathbb{E}[\mathrm{Re}(\tilde{a}_{\ket{S}}(t)^* f_{\ket{S}}(t))] = e^{-(2n^2-n)t^2/2}\left(\mathbb{E}[\mathrm{Re}(a_{\ket{S}}(t)^*\delta f_{\ket{S}}(t))] + \mathbb{E}[|a_{\ket{S}}(t)|^2]\right) = e^{-(2n^2-n)t^2}t^{2m}(2m-1)!!,
\end{align}
and thus \(\mathbb{E}[\mathrm{Re}(\tilde{a}_{\ket{S}}(t)^*\delta \tilde{f}_{\ket{S}}(t))] = \mathbb{E}[\mathrm{Re}(\tilde{a}_{\ket{S}}(t)^*f_{\ket{S}}(t))] - \mathbb{E}[|\tilde{a}_{\ket{S}}(t)|^2] = 0\). \(\mathbb{E}[|\delta \tilde{f}_{\ket{S}}(t)|^2]\) is therefore
\begin{align}
    \mathbb{E}[|\delta \tilde{f}_{\ket{S}}(t)|^2] = \mathbb{E}[p_{\ket{S}}(t)] - \mathbb{E}[|\tilde{a}_{\ket{S}}(t)|^2] = e^{-2n^2t^2}\sum_{\alpha=1}^{\infty}\frac{t^{2m+2\alpha}D^{(2m)}(2n,2m+2\alpha)}{2^{m+\alpha}(m+\alpha)!} + e^{-2n^2t^2}(1-e^{nt^2})t^{2m}(2m-1)!!,
\end{align}
and the ratio \(g_m(t) = \mathbb{E}[|\delta \tilde{f}_{\ket{S}}(t)|^2] /\mathbb{E}[|\tilde{a}_{\ket{S}}(t)|^2]\) becomes
\begin{align}
    g_m(t) = e^{-nt^2}\sum_{\alpha=1}^{\infty}\frac{t^{2\alpha}D^{(2m)}(2n,2m+2\alpha)}{2^{m+\alpha}(2m-1)!!(m+\alpha)!} - (1-e^{-nt^2}).
\end{align}

Note that \(g_m(t)\) depends on \(S\) only through \(m\). Therefore, the average of the output probability is written as 
\begin{align}
    \mathbb{E}[p_{\ket{S}}(t)] = (1+g_m(t))\mathbb{E}[|\tilde{a}_{\ket{S}}(t)|^2].
\end{align}

\subsection{The proof of Theorem~\ref{thm:general_prob}}
\label{subapp:proof_thm_general}
Now we prove Theorem~\ref{thm:general_prob}. First, we show the analogue of Lemma~\ref{lemm:balanced_gt}.

\begin{lemma}
    \label{lemm:general_gt}
    Let \(2 \leq m \leq n\). For \((2m+1)nt^2 \leq \kappa <1\), \(g_m(t)\) is bounded above by
    \begin{align}
        g_m(t) \leq \frac{\kappa}{1-\kappa}.
    \end{align} 
\end{lemma}
\begin{proof}
Since \(e^{-nt^2} \leq 1\) and \(1-e^{-nt^2} \geq 0\) for all \(0 \leq t\),
    \begin{align}
        g_m(t) \leq \sum_{\alpha=1}^{\infty}\frac{t^{2\alpha}D^{(2m)}(2n,2m+2\alpha)}{2^{m+\alpha}(2m-1)!!(m+\alpha)!}.
    \end{align}
    From the proof of Lemma~\ref{lemm:balanced_gt},
    \begin{multline}
        D^{(2m)}(2n,2m+2\alpha) = (2m+2\alpha)![x^{2m+2\alpha}](\sinh x)^{2m}(\cosh x)^{2n-2m} 
            \\ \leq (2m+2\alpha)![x^{2\alpha}]\exp\left[\frac{(3n-2m)x^2}{3}\right]=\frac{(2m+2\alpha)!(3n-2m)^\alpha}{3^{\alpha}\alpha!}.
    \end{multline}
    Therefore, 
    \begin{align}
        g_m(t) \leq \sum_{\alpha=1}^{\infty}\frac{(2m+2\alpha)!}{2^{m+\alpha}(2m-1)!!(m+\alpha)!\alpha!}\left[\frac{(3n-2m)t^2}{3}\right]^{\alpha}.
    \end{align}
    Since
    \begin{align}
        \frac{(2m+2\alpha)!}{2^{m+\alpha}(2m-1)!!(m+\alpha)!\alpha!} = \prod_{j=1}^{\alpha}\frac{(2m+2j-1)}{j} \leq (2m+1)^\alpha,
        \end{align}
    we obtain
    \begin{align}
        g_m(t) \leq \sum_{\alpha=1}^{\infty}\left[\frac{(3n-2m)(2m+1)}{3}t^2\right]^{\alpha} \leq \sum_{\alpha=1}^{\infty}\left[(2m+1)nt^2\right]^\alpha \leq \sum_{\alpha=1}^{\infty}\kappa^\alpha = \frac{\kappa}{1-\kappa}.
    \end{align}
\end{proof}

\begin{proof}[The proof of Theorem~\ref{thm:general_prob}]
    Suppose \(2 \leq m \leq n\) and \(0<\delta,\epsilon<1\). Take \(\kappa \leq \delta^2\epsilon^2/(\delta^2\epsilon^2+20)\) and \(t \leq \sqrt{\kappa/[(2m+1)n]}\), and consider a state \(\ket{S}\) with \(|S| = 2m\). By Markov's inequality,
    \begin{gather}
    \mathrm{Pr}\left[|\tilde{a}_{\ket{S}}(t)|^2 \geq \frac{2e^{-(2n^2-n)t^2}t^{2m}(2m-1)!!}{\delta}\right] \leq \frac{\delta}{2},\\
        \mathrm{Pr}\left[|\delta \tilde{f}_{\ket{S}}(t)|^2 \geq \frac{\delta\epsilon^2e^{-(2n^2-n)t^2}t^{2m}(2m-1)!!}{10}\right] \leq \frac{10 g_m(t)}{\delta \epsilon^2}.
    \end{gather}
    Since \((2m+1)nt^2 \leq \kappa <1\), by Lemma~\ref{lemm:general_gt},
    \begin{align}
        g_m(t) \leq \frac{\kappa}{1-\kappa} \leq \frac{\delta^2\epsilon^2}{20}.
    \end{align}
    Thus
    \begin{align}
        \frac{10}{\delta\epsilon^2}g_m(t) \leq \frac{10}{\delta \epsilon^2}\cdot\frac{\delta^2\epsilon^2}{20} = \frac{\delta}{2}.
    \end{align}
    Therefore, \(|\tilde{a}_{\ket{S}}(t)|^2 \leq 2e^{-(2n^2-n)t^2}t^{2m}(2m-1)!!/\delta\) and \(|\delta \tilde{f}_{\ket{S}}(t)|^2 \leq e^{-(2n^2-n)t^2}t^{2m}(2m-1)!!\delta\epsilon^2/10\) hold with probability at least \(1 - \delta/2 - 10g_m(t)/(\delta\epsilon^2) \geq 1 - \delta\) over \(A\). On the good event, by the Cauchy--Schwarz inequality,
    \begin{align}
        |2\mathrm{Re}(\tilde{a}_{\ket{S}}(t)^*\delta \tilde{f}_{\ket{S}}(t))| \leq 2\sqrt{|\tilde{a}_{\ket{S}}(t)|^2\cdot|\delta \tilde{f}_{\ket{S}}(t)|^2} \leq e^{-(2n^2-n)t^2}t^{2m}(2m-1)!!\sqrt{\frac{4}{5}}\epsilon.
    \end{align}
    This implies that \(p_{\ket{S}}(t)\) estimates \(e^{-(2n^2-n)t^2}t^{2m}\Haf(A_S)^2 = |\tilde{a}_{\ket{S}}(t)|^2\) within additive error \(\left(\frac{\delta\epsilon}{10}+\sqrt{\frac{4}{5}}\right)\epsilon e^{-(2n^2-n)t^2}t^{2m}(2m-1)!! \leq \epsilon e^{-(2n^2-n)t^2}t^{2m}(2m-1)!! \) with probability at least \(1-\delta\) over \(A\). Consequently, the rescaled output probability \(p_{\ket{S}}(t)/(e^{-(2n^2-n)t^2}t^{2m})\) estimates \(\Haf(A_S)^2\) within additive error \(\epsilon(2m-1)!!\) with probability at least \(1 - \delta\) over \(A\).
\end{proof}

\subsection{Approximate sampling of general Ising spin dynamics}
\label{subapp:general_approx_samp}

Let \(P_m(t)\) be the probability of obtaining a state \(\ket{S}\) with \(|S|=2m\). Its average is
\begin{align}
    \mathbb{E}[P_m(t)] = \sum_{|S|=2m}\mathbb{E}[p_{\ket{S}}(t)] = \sum_{|S|=2m}(1+g_m(t))\mathbb{E}[|\tilde{a}_{\ket{S}}(t)|^2] = (1+g_m(t))M(m,t),
\end{align}
where \(M(m,t) := \sum_{|S|=2m}\mathbb{E}[|\tilde{a}_{\ket{S}}(t)|^2]\). As for \(\mathbb{E}[p_{\ket{S}}(t)]\), \(M(m,t)\) sets the scale of \(\mathbb{E}[P_m(t)]\) and \(g_m(t)\) gives the relative correction. Explicitly,
\begin{align}
    M(m,t) = \sum_{|S|=2m}e^{-(2n^2-n)t^2}t^{2m}(2m-1)!! = \binom{2n}{2m}e^{-(2n^2-n)t^2}t^{2m}(2m-1)!! = e^{-\lambda}\frac{\lambda^m}{m!}\cdot e^{\frac{\lambda}{2n}}\prod_{j=0}^{2m-1}\left(1-\frac{j}{2n}\right),
\end{align}
where \(\lambda = 2n^2t^2\). As in the balanced bipartite case, it also contains the Poisson probability \(e^{-\lambda}\lambda^m/m!\) of \(m\) with mean \(\lambda\), which is maximized near \(m = \lambda\). Precisely, from Stirling's formula,
\begin{align}
    e^{-\lambda}\frac{\lambda^{m}}{m!} = \frac{1}{\sqrt{2\pi m}}\exp\left[-\lambda + m -m\ln\left(\frac{m}{\lambda}\right)\right]\cdot\left[1 + O\left(\frac{1}{m}\right)\right],
\end{align}
so that, at \(m = \lambda\),
\begin{align}
    e^{-\lambda}\frac{\lambda^m}{m!} = \frac{1}{\sqrt{2\pi\lambda}}[1 + O(\lambda^{-1})].
\end{align}
The Poisson probability at \(m = \lambda\) is thus of order \(1/\sqrt{\lambda}\). Since the standard deviation of the Poisson distribution is \(\sqrt{\lambda}\), the sum of \(M(m,t)\) over \(|m-\lambda| \leq \sqrt{\lambda}\) is of constant order. As in the balanced bipartite case, we set the propagation time \(t\) such that the rescaled output probability of any fixed spin state \(\ket{S}\) with \(|S|=2m\) and \(|m-\lambda|\leq \sqrt{\lambda}\) estimates the squared hafnian within additive error. We then choose \(m\) uniformly in the window, and hide a \(2m \times 2m\) real symmetric Gaussian matrix with zero diagonal in the state \(\ket{S}\) with \(S\) chosen uniformly among subsets with \(|S|=2m\).

Let \(0 < \kappa <1\) be given, where \(\kappa\) may depend on \(n\) as long as \(\sqrt{\kappa n} \geq cn^{d}\) for some constants \(c,d>0\), and let \(\lambda >0\) be the solution of \(\lambda(\lambda+\sqrt{\lambda}+1/2)/n = \kappa\):
\begin{align}
    \lambda = \sqrt{\kappa n}\left[1 - \frac{1}{2(\kappa n)^{1/4}} + O((\kappa n)^{-1/2})\right] \leq \sqrt{\kappa n},
\end{align}
and let \(t = \sqrt{\lambda}/(\sqrt{2}n)\), i.e., \(\lambda = 2n^2t^2\). We define \(I := \{m \in \mathbb{Z}\mid |m - \lambda| \leq \sqrt{\lambda}, m \geq 2\}\). Then, for \(\lambda \geq 4\), the size of \(I\) satisfies
\begin{align}
    2\sqrt{\lambda}- 1 \leq |I| \leq 2\sqrt{\lambda} +1,
\end{align}
so that \(|I| = 2\sqrt{\lambda} + O(1)\).

Every \(m \in I\) can be written as \(m = \lambda +x\sqrt{\lambda}\) with \(|x| \leq 1\). By Stirling's formula, the Poisson probability factor in \(M(m,t)\) becomes
\begin{align}
    e^{-\lambda}\frac{\lambda^m}{m!} = \frac{e^{-x^2/2}}{\sqrt{2\pi\lambda}}[1 + O(\lambda^{-1/2})].
\end{align}
By Weierstrass's inequality, the product term is bounded below by
\begin{multline}
    \prod_{j=0}^{2m-1}\left(1-\frac{j}{2n}\right) \geq \left(1 - \frac{m(2m-1)}{2n}\right) \geq \left(1 -\frac{(\lambda+\sqrt{\lambda})(\lambda + \sqrt{\lambda}+1/2)}{n} \right) \\\geq \left[1 - \kappa\left(1 + \frac{1}{\sqrt{\lambda}}\right)\right] = \left(1-\kappa\right)[1+O(\lambda^{-1/2})].
\end{multline}
Therefore,
\begin{align}
    M(m,t) \geq \frac{e^{-x^2/2}}{\sqrt{2\pi\lambda}}e^{\frac{\lambda}{2n}}\left(1-\kappa\right)[1 + O(\lambda^{-1/2})]
\end{align}
and
\begin{multline}
    \label{eqn:general_Mmt}
    \sum_{m \in I}M(m,t) \geq |I|\min_{m \in I}M(m,t) \geq (2\sqrt{\lambda}+O(1))\cdot \frac{e^{-1/2}}{\sqrt{2\pi\lambda}}\left(1-\kappa\right)[1 + O(\lambda^{-1/2})] \\= \sqrt{\frac{2}{\pi}}e^{-1/2}\left(1 - \kappa\right)[1 + O((\kappa n)^{-1/4})].
\end{multline}

For \(\kappa n\) large enough that \(\lambda \geq \frac{1}{2}\sqrt{\kappa n}\) and \(\lambda \geq 4\), we have \(\min I \geq \sqrt{\kappa n}/4 \geq (c/4)n^{d}\), so the assumption of Problem~\ref{prob:general_window_pm} holds. Let \(Z\) denote the random variable \((m,S)\) obtained by choosing \(m\) uniformly in \(I\) and then \(S\) uniformly among subsets with \(|S|=2m\), so that
\begin{align}
    \mathrm{Pr}\left[Z = (m,S)\right] = \frac{1}{|I| \binom{2n}{2m}}.
\end{align}

The following lemma shows that when the ideal output distribution of the general Ising spin dynamics \(\mathcal{D}_A(t) = \{p_{\ket{S}}(t)\}_{S \subseteq [2n]}\) and its approximate distribution \(\tilde{\mathcal{D}}_A(t) = \{q_{\ket{S}}(t)\}_{S \subseteq [2n]}\) with \(\|\tilde{\mathcal{D}}_A(t) - \mathcal{D}_A(t) \| \leq \beta\) are given for some \(\beta >0\), the difference between the two output probabilities of the state \(\ket{S}\) with \(|S|=2m\) where \((m,S)\) is chosen from \(Z\) is of order \(\beta\cdot\mathrm{Pr}[Z = (m,S)]\).
\begin{lemma}
    \label{lemm:general_hiding}
    Let \(\mathcal{D}_A(t) = \{p_{\ket{S}}(t)\}_{S \subseteq [2n]}\) and \(\tilde{\mathcal{D}}_A(t) = \{q_{\ket{S}}(t)\}_{S \subseteq [2n]}\) with \(\|\tilde{\mathcal{D}}_A(t) -\mathcal{D}_A(t) \| \leq \beta\), and let \(0 < \delta <1\) be given. Let \((m,S)\) be drawn from \(Z\). Then
    \begin{align}
        |q_{\ket{S}}(t) - p_{\ket{S}}(t)| \leq \frac{2\beta}{\delta |I| \binom{2n}{2m}}
    \end{align}
    with probability at least \(1 - \delta\) over \(Z\), for every \(A\).
\end{lemma}
\begin{proof}
    Under \(Z\), \(|I|\binom{2n}{2m}|q_{\ket{S}}(t)-p_{\ket{S}}(t)|\) is a nonnegative random variable. The average is
    \begin{multline}
        \underset{(m,S) \sim Z}{\mathbb{E}}\left[|I|\binom{2n}{2m}|q_{\ket{S}}(t) - p_{\ket{S}}(t)|\right] = \sum_{m \in I}\sum_{|S|=2m}\frac{1}{|I|\binom{2n}{2m}}|I|\binom{2n}{2m}|q_{\ket{S}}(t) - p_{\ket{S}}(t)| \\= \sum_{m \in I}\sum_{|S|=2m}|q_{\ket{S}}(t) - p_{\ket{S}}(t)| \leq \sum_{S \subseteq [2n]}|q_{\ket{S}}(t) - p_{\ket{S}}(t)| \leq 2\beta.
    \end{multline}
    Therefore, by Markov's inequality,
    \begin{align}
        \underset{(m,S)\sim Z}{\mathrm{Pr}}\left[|I|\binom{2n}{2m}|q_{\ket{S}}(t) - p_{\ket{S}}(t)| \geq \frac{2\beta}{\delta}\right] \leq \delta.
    \end{align}
    This implies that
    \begin{align}
        |q_{\ket{S}}(t) - p_{\ket{S}}(t)| \leq \frac{2\beta}{\delta|I|\binom{2n}{2m}}
    \end{align}
    with probability at least \(1-\delta\) over \(Z\).
\end{proof}

Now we prove Theorems~\ref{thm:general_samp} and \ref{thm:general_lower_prob}.
\begin{proof}[The proof of Theorem~\ref{thm:general_samp}]
    Let \((m,X)\) be an input of Problem~\ref{prob:general_window_pm} for the window \(I\), that is, \(m \sim \unif(I)\) and \(X \sim \mathcal{N}_{\mathrm{sym}}(0,1)^{2m \times 2m}\). Choose \(S\) uniformly among subsets \(S \subseteq [2n]\) with \(|S|=2m\), and let \(A\) be the \(2n \times 2n\) symmetric matrix with zero diagonal and \(A_{S} = X\) whose other off-diagonal entries \(A_{ij} = A_{ji}\) are independent standard Gaussians. Then \(A \sim \mathcal{N}_{\mathrm{sym}}(0,1)^{2n \times 2n}\), and \((m,S)\) is distributed as \(Z\) and is independent of \(A\). Since \((2m+1)nt^2 \leq \lambda(\lambda+\sqrt{\lambda}+1/2)/n = \kappa<1\) and \(\kappa \leq \delta^2\epsilon^2/321 \leq \delta^2\epsilon^2/(\delta^2\epsilon^2+320)\), by Lemma~\ref{lemm:general_gt}, \(g_m(t) \leq \kappa/(1-\kappa) \leq \delta^2\epsilon^2/320\).
    
    As in the proof of Theorem~\ref{thm:general_prob}, by Markov's inequality, for every fixed \((m,S)\), \(|\tilde{a}_{\ket{S}}(t)|^2 \leq 4e^{-(2n^2-n)t^2}t^{2m}(2m-1)!!/\delta\) and \(|\delta \tilde{f}_{\ket{S}}(t)|^2 \leq e^{-(2n^2-n)t^2}t^{2m}(2m-1)!!\delta\epsilon^2/72\) hold with probability at least \(1-\delta/4 -72g_m(t)/(\delta\epsilon^2) \geq 1-19\delta/40\) over \(A\). On the good event, by the Cauchy--Schwarz inequality, \(|2\mathrm{Re}(\tilde{a}_{\ket{S}}(t)^*\delta\tilde{f}_{\ket{S}}(t))| \leq e^{-(2n^2-n)t^2}t^{2m}(2m-1)!!\sqrt{2/9}\,\epsilon\). Since \(\delta\epsilon/72 + \sqrt{2/9} \leq 1/2\), for every fixed \((m,S)\) the following hold with probability at least \(1 - 19\delta/40\) over \(A\):
    \begin{gather}
        |p_{\ket{S}}(t) - |\tilde{a}_{\ket{S}}(t)|^2| \leq \frac{\epsilon}{2}e^{-(2n^2-n)t^2}t^{2m}(2m-1)!!,\\
        |\tilde{a}_{\ket{S}}(t)|^2 \leq \frac{4}{\delta}e^{-(2n^2-n)t^2}t^{2m}(2m-1)!!.
    \end{gather}
    In particular, 
    \begin{align}
        p_{\ket{S}}(t) \leq \left(\frac{4}{\delta} + \frac{\epsilon}{2}\right)e^{-(2n^2-n)t^2}t^{2m}(2m-1)!! \leq \frac{5}{\delta}e^{-(2n^2-n)t^2}t^{2m}(2m-1)!!,
    \end{align}
    using \(\epsilon\delta \leq 2\).

    Suppose there exists an algorithm \(\mathcal{S}\) that samples from \(\tilde{\mathcal{D}}_A(t)\) with \(\|\tilde{\mathcal{D}}_A(t) - \mathcal{D}_A(t)\| \leq \beta\) in \(\poly(n,1/\beta)\) time, and we set \(\beta = 5\delta \epsilon |I| \min_{m \in I}M(m,t)/84\). By Lemma~\ref{lemm:general_hiding},
    \begin{multline}
        |q_{\ket{S}}(t) - p_{\ket{S}}(t)| \leq \frac{4\beta}{\delta|I|\binom{2n}{2m}} = \frac{5}{21}\epsilon\binom{2n}{2m}^{-1}\min_{m' \in I}M(m',t) \\ \leq \frac{5}{21}\epsilon\binom{2n}{2m}^{-1}M(m,t) = \frac{5}{21} \epsilon e^{-(2n^2-n)t^2}t^{2m}(2m-1)!!
    \end{multline}
    with probability at least \(1 - \delta /2\) over \(Z\). Moreover, by Stockmeyer's approximate counting~\cite{Stockmeyer1983}, given the code of \(\mathcal{S}\), there is a \(\mathrm{BPP}^{\mathrm{NP}}\) algorithm that, for any polynomial \(\phi\), outputs \(\hat{q}\) with
    \begin{align}
        |\hat{q}-q_{\ket{S}}(t)| \leq \frac{q_{\ket{S}}(t)}{\phi(n)}
    \end{align}
    with probability at least \(1 - 2^{-n}\) over its internal randomness. If we run this algorithm \(K = O(\log(1/\delta))\) times, then we obtain \(\hat{q}\) satisfying the same bound with probability at least \(1-\delta/40\) by taking the median. Therefore,
    \begin{align}
        |\hat{q} - |\tilde{a}_{\ket{S}}(t)|^2| &\leq |\hat{q}- q_{\ket{S}}(t)| + |q_{\ket{S}}(t) - p_{\ket{S}}(t)| + |p_{\ket{S}}(t) - |\tilde{a}_{\ket{S}}(t)|^2| \nonumber
        \\ &\leq \frac{q_{\ket{S}}(t)}{\phi(n)} + \frac{5}{21}\epsilon e^{-(2n^2-n)t^2}t^{2m}(2m-1)!! + \frac{\epsilon}{2}e^{-(2n^2-n)t^2}t^{2m}(2m-1)!! \nonumber
        \\&\leq \left[\frac{5}{\phi(n)\delta} + \left(\frac{1}{\phi(n)}+1\right)\frac{5\epsilon}{21} + \frac{\epsilon}{2}\right]e^{-(2n^2-n)t^2}t^{2m}(2m-1)!!.
    \end{align}
    Take \(\phi(n) = 20/(\delta\epsilon)\). Then
    \begin{align}
        \left[\frac{5}{\phi(n)\delta} + \left(\frac{1}{\phi(n)}+1\right)\frac{5\epsilon}{21} + \frac{\epsilon}{2}\right] = \left[\frac{\epsilon}{4} + \left(\frac{\delta\epsilon}{20}+1\right)\frac{5\epsilon}{21} + \frac{\epsilon}{2}\right] \leq \epsilon.
    \end{align}
    Therefore, \(|\hat{q}-|\tilde{a}_{\ket{S}}(t)|^2| \leq \epsilon e^{-(2n^2-n)t^2}t^{2m}(2m-1)!!\) with probability at least \(1 - 19\delta/40 - \delta/2 - \delta/40 = 1-\delta\) over \(A\), \(Z\), and the internal randomness, so that \(\hat{q}/(e^{-(2n^2-n)t^2}t^{2m})\) estimates the squared hafnian \(\Haf(A_S)^2=\Haf(X)^2\) within additive error \(\epsilon (2m-1)!!\). In conclusion, Problem~\ref{prob:general_window_pm} with \((I,\delta,\epsilon)\) is solvable in \(\mathrm{BPP}^{\mathrm{NP}}\).
\end{proof}

\begin{proof}[The proof of Theorem~\ref{thm:general_lower_prob}]
    Let \(\kappa\), \(\lambda\), \(t\), and \(I\) be as in Theorem~\ref{thm:general_samp}. In particular, \(\kappa \leq 1/321\).
    \(P_I(t)\) is decomposed into three parts:
    \begin{gather}
        P_I(t) = A_I(t) + 2X_I(t) + F_I(t),
        \\ A_I(t) := \sum_{m \in I}A_m(t) := \sum_{m \in I}\sum_{|S|=2m}|\tilde{a}_{\ket{S}}(t)|^2,
        \\ X_I(t) := \sum_{m \in I}X_m(t) := \sum_{m \in I}\sum_{|S|=2m}\mathrm{Re}(\tilde{a}_{\ket{S}}(t)^*\delta \tilde{f}_{\ket{S}}(t)),
        \\ F_I(t) := \sum_{m \in I}F_m(t) := \sum_{m \in I}\sum_{|S|=2m}|\delta \tilde{f}_{\ket{S}}(t)|^2.
    \end{gather}
    Since \(F_I(t) \geq 0\), \(A_I(t) - 2|X_I(t)| \leq P_I(t)\).
    
    First, since \((2m+1)nt^2 \leq \kappa\) for all \(m \in I\), by Lemma~\ref{lemm:general_gt}
    \begin{align}
        g_m(t) \leq \frac{\kappa}{1-\kappa} \leq 1/320
    \end{align}
    for all \(m \in I\). The average of \(F_I(t)\) is
    \begin{multline}
        \mathbb{E}[F_I(t)] = \sum_{m\in I}\sum_{|S|=2m}\mathbb{E}[|\delta \tilde{f}_{\ket{S}}(t)|^2] = \sum_{m \in I} \sum_{|S|=2m}g_m(t)\mathbb{E}[|\tilde{a}_{\ket{S}}(t)|^2]
        \\ = \sum_{m \in I}g_m(t)\mathbb{E}[A_m(t)] \leq \frac{\kappa}{1 - \kappa}\sum_{m \in I}\mathbb{E}[A_m(t)] = \frac{\kappa}{1-\kappa}\mathbb{E}[A_I(t)] \leq \frac{1}{320}\mathbb{E}[A_I(t)].
    \end{multline}
    Therefore, by Markov's inequality, for \(0 <\eta <1\),
    \begin{align}
        \mathrm{Pr}\left[F_I(t) \geq \frac{1}{320\eta}\mathbb{E}[A_I(t)]\right] \leq \eta,
    \end{align}
    which implies that \(F_I(t) \leq \mathbb{E}[A_I(t)]/(320\eta)\) with probability at least \(1 - \eta\) over \(A\).

    Second, the average of \(A_I(t)\) is
    \begin{multline}
        \mathbb{E}[A_I(t)] = \sum_{m \in I}\sum_{|S| = 2m}\mathbb{E}[|\tilde{a}_{\ket{S}}(t)|^2] = \sum_{m \in I}\sum_{|S|=2m}e^{-(2n^2-n)t^2}t^{2m}(2m-1)!! \\= \sum_{m \in I}\binom{2n}{2m}e^{-(2n^2-n)t^2}t^{2m}(2m-1)!! = \sum_{m \in I}M(m,t) \geq |I|\min_{m \in I}M(m,t).
    \end{multline}
    In particular, \(\mathbb{E}[A_m(t)] = M(m,t)\). Now consider \(A_m(t)\). It can be written as
    \begin{align}
        A_m(t) = \sum_{|S|=2m}|\tilde{a}_{\ket{S}}(t)|^2 =e^{-(2n^2-n)t^2}t^{2m}\sum_{|S|=2m}\Haf(A_{S})^2 =: e^{-(2n^2-n)t^2}t^{2m}S_m^H,
    \end{align}
    where \(S_m^H = \sum_{|S|=2m}\Haf(A_{S})^2\) is the sum of squared hafnians of submatrices of the same size \(2m \times 2m\). Since the relative variance of \(A_m(t)\) is
    \begin{align}
        \frac{\mathrm{Var}(A_m(t))}{\mathbb{E}[A_m(t)]^2} = \frac{\mathrm{Var}(S_m^H)}{\mathbb{E}[S_m^H]^2},
    \end{align}
    it is enough to compute the relative variance of \(S_m^H\). From Appendix~\ref{subapp:sum_haf},
    \begin{align}
        \frac{\mathrm{Var}(S_m^H)}{\mathbb{E}[S_m^H]^2} = \sum_{s=1}^{m}\prod_{l=0}^{s-1}\frac{(2m-2l)^2}{(2n-2l)(2n-2l-1)} \leq \sum_{s=1}^{\infty}\left[\frac{2m^2}{n(2n-1)}\right]^s = \frac{2m^2}{n(2n-1)-2m^2}.
    \end{align}
    Since
    \begin{align}
        \frac{2m^2}{n(2n-1)} \leq \frac{2(\lambda + \sqrt{\lambda})(\lambda + \sqrt{\lambda} + 1/2)}{n(2n-1)} = \frac{2\kappa}{2n-1}\left(1 + \frac{1}{\sqrt{\lambda}}\right) \leq \frac{4\kappa}{2n-1} \leq \frac{4}{321(2n-1)}
    \end{align}
    for all \(m \in I\), by Chebyshev's inequality,
    \begin{multline}
        \mathrm{Pr}\left[|A_m(t) - \mathbb{E}[A_m(t)]| \geq \frac{1}{a}\mathbb{E}[A_m(t)]\right] \leq a^2\frac{\mathrm{Var}(S_m^H)}{\mathbb{E}[S_m^H]^2} \leq a^2\frac{2m^2}{n(2n-1) - 2m^2} \\ \leq \frac{4a^2}{321(2n-1)}\frac{1}{1-4/321} = \frac{4a^2}{317(2n-1)}.
    \end{multline}
    This implies that for each \(m \in I\), \(A_m(t)\) lies within \((1\pm 1/a)\mathbb{E}[A_m(t)]\) with probability at least \(1 - 4a^2/[317(2n-1)]\) over \(A\). Therefore, \(A_I(t)\) lies within \((1 \pm 1/a)\mathbb{E}[A_I(t)]\) with probability at least \(1 - 4a^2|I|/[317(2n-1)]\) over \(A\).

    By the Cauchy--Schwarz inequality,
    \begin{align}
        |X_I(t)| \leq \sum_{m \in I}|X_m(t)| \leq \sum_{m \in I}\sqrt{A_m(t)F_m(t)} \leq \sqrt{A_I(t)F_I(t)}.
    \end{align}
    Therefore, on the good event,
    \begin{gather}
        P_I(t) \geq A_I(t) - 2|X_I(t)| \geq A_I(t) - 2\sqrt{A_I(t)F_I(t)} \geq \left[\left(1-\frac{1}{a}\right) - 2\sqrt{\frac{1}{320\eta}\left(1+\frac{1}{a}\right)}\right]\mathbb{E}[A_I(t)].
    \end{gather}
    If we set \(\eta = 1/10\) and \(a = 3\), \(P_I(t) \geq 0.258\mathbb{E}[A_I(t)] \) with probability at least \(1 - \eta - 4a^2|I|/[317(2n-1)] = 0.9 - 36|I|/[317(2n-1)]\).
    Moreover, from Eq.~\eqref{eqn:general_Mmt},
    \begin{align}
        \mathbb{E}[A_I(t)] \geq |I|\min_{m \in I}M(m,t) \geq \sqrt{\frac{2}{\pi}}e^{-1/2}\left(1-\kappa\right)[1 + O(\lambda^{-1/2})],
    \end{align}
    so
    \begin{align}
        P_I(t) \geq 0.258\sqrt{\frac{2}{\pi}}e^{-1/2}\left(1-\kappa\right)[1+O(\lambda^{-1/2})] \geq 0.124\left[1+O(\lambda^{-1/2})\right] = 0.124\left[1+O((\kappa n)^{-1/4})\right]
    \end{align}
    with probability at least \(0.9 - 36|I|/[317(2n-1)]\) over \(A\).
\end{proof}

\subsection{The proof of Lemma~\ref{lemm:general_add} and Theorem~\ref{thm:general_hardness}}
\label{subapp:general_add}

\begin{proof}[The proof of Lemma~\ref{lemm:general_add}]
    Let \(I \subseteq [n]\) be nonempty with \(\min I \geq cn^d\) for some constants \(c,d >0\), and let \(0<\delta,\epsilon<1\). By Conjecture~\ref{conj:real_HACC}, for all \(m \in I\),
    \begin{align}
        \underset{X \sim \mathcal{N}_{\mathrm{sym}}(0,1)^{2m \times 2m}}{\mathrm{Pr}}\left[\Haf(X)^2 \geq \frac{(2m-1)!!}{p(m,2/\delta)^2}\right] \geq 1 - \frac{\delta}{2},
    \end{align}
    where \(p\) is the polynomial in Conjecture~\ref{conj:real_HACC}. Set \(\eta = \max_{m \in I}p(m,2/\delta)^2\), and set \(\epsilon' = \epsilon/\eta\). Suppose \(\mathcal{O}_\pm\) is an algorithm that solves Problem~\ref{prob:general_window_pm} with \((I,\delta/2,\epsilon')\):
    \begin{align}
        \underset{\substack{m \sim \unif(I) \\ X \sim \mathcal{N}_{\mathrm{sym}}(0,1)^{2m \times 2m}}}{\mathrm{Pr}}\left[ |\mathcal{O}_{\pm}(X) - \Haf(X)^2| \leq \epsilon'(2m-1)!!\right] \geq 1- \frac{\delta}{2}
    \end{align}
    in \(\poly(n,1/\epsilon' , 2/\delta)\) time. Therefore,
    \begin{align}
        |\mathcal{O}_{\pm}(X) - \Haf(X)^2 | \leq \epsilon'(2m-1)!! \leq \frac{\epsilon p(m,2/\delta)^2\Haf(X)^2}{\eta} \leq \epsilon\Haf(X)^2
    \end{align}
    with probability at least \(1 - \delta\) over \(m\) and \(X\). Since \(\eta = \poly(n,1/\delta)\), \(\mathcal{O}_\pm\) solves Problem~\ref{prob:general_window_times} with \((I,\delta,\epsilon)\), in time \(\poly(n,1/\epsilon',2/\delta) = \poly(n,1/\epsilon,1/\delta)\). Moreover, if Conjecture~\ref{conj:SHGC} also holds, \(\delta\) and \(\epsilon\) are the constants in it, and \(I\) is a window of the form in it, Problem~\ref{prob:general_window_times} with \((I,\delta,\epsilon)\) is \#P-hard, and therefore so is Problem~\ref{prob:general_window_pm} with \((I,\delta/2,\epsilon/\eta)\).
\end{proof}

\begin{proof}[The proof of Theorem~\ref{thm:general_hardness}]
    Suppose that Conjectures~\ref{conj:SHGC} and \ref{conj:real_HACC} hold, and let \(\delta\) and \(\epsilon\) be the constants in Conjecture~\ref{conj:SHGC}. By Conjecture~\ref{conj:real_HACC}, there exists a polynomial \(p\) such that for all \(n'\) and \(\delta'>0\),
    \begin{align}
        \underset{X \sim \mathcal{N}_{\mathrm{sym}}(0,1)^{2n' \times 2n'}}{\mathrm{Pr}} \left[|\Haf(X)| < \frac{\sqrt{(2n'-1)!!}}{p(n',1/\delta')}\right] < \delta'.
    \end{align}
    Then there are constants \(C > 1\) and \(a,b >0\) such that
    \begin{align}
        \label{eqn:upper_bound_of_p_general}
        p(n',1/\delta') \leq Cn'^a\delta'^{-b}
    \end{align}
    for all \(n' \geq 1\) and \(0 < \delta' <1\). Set
    \begin{align}
        \kappa = \left(\frac{\delta^{2+4b}\epsilon^2}{1284C'^2n^{2a}}\right)^{1/(2a+1)},
    \end{align}
    where \(C' = C^22^{2a+2b}\). Let \(\lambda >0\) be the solution of \(\lambda(\lambda + \sqrt{\lambda} + 1/2)/n = \kappa\), and let \(I = \{m \in \mathbb{Z}\mid |m-\lambda| \leq \sqrt{\lambda}, m \geq 2\}\). Then \(\lambda \leq \sqrt{\kappa n}\), and since \(\kappa n \propto n^{1/(1+2a)}\), we have \(\lambda \geq \sqrt{\kappa n}/2\) and \(\lambda \geq 4\) for sufficiently large \(n\). In this case, \(\min I \geq \lambda -\sqrt{\lambda} \geq \sqrt{\kappa n}/4 \geq cn^{1/(2+4a)}\) for some \(c > 0\), so \(I\) satisfies the assumption of Problem~\ref{prob:general_window_times} and is a window of the form in Conjecture~\ref{conj:SHGC}. Note that the propagation time \(t = \sqrt{\lambda}/(\sqrt{2}n)\) is \(\Theta(n^{-1+\nu})\) with \(\nu = 1/(4+8a)\).

    Set \(\eta = \max_{m \in I}p(m,2/\delta)^2\). Since \(\max I \leq \lambda + \sqrt{\lambda} \leq 2\sqrt{\kappa n}\), by Eq.~\eqref{eqn:upper_bound_of_p_general},
    \begin{align}
        \eta \leq C^2(\max I)^{2a}(\delta/2)^{-2b} \leq C^2 2^{2b}(2\sqrt{\kappa n})^{2a}\delta^{-2b} = C'(\kappa n)^{a}\delta^{-2b}.
    \end{align}
    Thus,
    \begin{align}
        \kappa \eta^2 \leq C'^2\kappa^{1+2a}n^{2a}\delta^{-4b} = C'^2n^{2a}\delta^{-4b}\frac{\delta^{2+4b}\epsilon^{2}}{1284C'^2n^{2a}} = \frac{\delta^2\epsilon^2}{1284},
    \end{align}
    so that \(\kappa \leq \delta^2\epsilon^2/(1284\eta^2)\). Therefore, with the propagation time \(t = \sqrt{\lambda}/(\sqrt{2}n)\), the condition of Theorem~\ref{thm:general_samp} is satisfied for the error bounds \((\delta/2,\epsilon/\eta)\). Suppose there is an algorithm \(\mathcal{S}\) that, given any real symmetric matrix \(A \in \mathbb{R}^{2n \times 2n}\) with zero diagonal, samples from a distribution \(\tilde{\mathcal{D}}_A(t)\) such that \(\|\tilde{\mathcal{D}}_A(t) - \mathcal{D}_A(t)\| \leq \beta\) with \(\beta = 5\delta\epsilon |I|\min_{m \in I}M(m,t)/(168\eta)\) in \(\poly(n,1/\beta) = \poly(n,1/\epsilon,1/\delta)\) time. Then, by Theorem~\ref{thm:general_samp}, Problem~\ref{prob:general_window_pm} with \((I,\delta/2,\epsilon/\eta)\) is solvable in \(\mathrm{BPP}^{\mathrm{NP}}\), and by Lemma~\ref{lemm:general_add}, Problem~\ref{prob:general_window_times} with \((I,\delta,\epsilon)\) is solvable in \(\mathrm{BPP}^{\mathrm{NP}}\). By Conjecture~\ref{conj:SHGC}, \(\mathrm{P}^{\mathrm{\#P}} \subseteq \mathrm{BPP}^{\mathrm{NP}}\). By Toda's theorem~\cite{toda1991}, \(\mathrm{PH} \subseteq \mathrm{P}^{\mathrm{\#P}}\), and thus
    \begin{align}
        \mathrm{PH} \subseteq \mathrm{P}^{\mathrm{\#P}} \subseteq \mathrm{BPP}^{\mathrm{NP}} \subseteq \Sigma_3^{\mathrm{P}},
    \end{align} 
    so the polynomial hierarchy collapses to the third level.
\end{proof}

\section{Averages of matrix functions}
\label{app:avg_mat_func}

In this section, we derive the averages of some powers of permanents and hafnians, including those of submatrices and of their sums over all submatrices of a given size, for \(B \sim \mathcal{N}(0,1)^{n \times n}\) and \(A \sim \mathcal{N}_{\mathrm{sym}}(0,1)^{2n\times 2n}\). Note that \(\mathbb{E}[\Per(B)]\) and \(\mathbb{E}[\Haf(A)]\) are zero:
\begin{align}
    \mathbb{E}[\Per(B)] = \sum_{\sigma \in S_n}\mathbb{E}\left[\prod_{i=1}^{n}B_{i\sigma(i)}\right] = \sum_{\sigma \in S_n}\prod_{i=1}^{n}\mathbb{E}[B_{i\sigma(i)}] = 0,\\
    \mathbb{E}[\Haf(A)] = \sum_{p \in \mathrm{PMP}_{2n}}\mathbb{E}\left[\prod_{\{i,j\}\in p}A_{ij}\right] = \sum_{p \in \mathrm{PMP}_{2n}}\prod_{\{i,j\}\in p}\mathbb{E}[A_{ij}] = 0,
\end{align}
where the expectations factorize since the entries appearing in each product are distinct, hence independent.

\subsection{Calculation of \(\mathbb{E}[\Per(B)^2]\)}
\label{app:avg_per_2}
\(\Per(B)^2\) can be written as
\begin{align}
    \Per(B)^2 = \sum_{\sigma_1,\sigma_2 \in S_n} \prod_{i=1}^{n}B_{i\sigma_1(i)}B_{i\sigma_2(i)}.
\end{align}
Since the rows of \(B\) are independent, the expectation factorizes over the rows:
\begin{align}
    \mathbb{E}[\Per(B)^2] &= \sum_{\sigma_1,\sigma_2 \in S_n}\mathbb{E}\left[\prod_{i=1}^{n}B_{i\sigma_1(i)}B_{i\sigma_2(i)}\right]=\sum_{\sigma_1,\sigma_2 \in S_n}\prod_{i=1}^{n}\mathbb{E}\left[B_{i\sigma_1(i)}B_{i\sigma_2(i)}\right]=\sum_{\sigma_1,\sigma_2 \in S_n}\prod_{i=1}^{n}\delta_{\sigma_{1}(i)\sigma_2(i)} \nonumber
    \\&=\sum_{\sigma_1,\sigma_2 \in S_n}\delta_{\sigma_1\sigma_2} = \sum_{\sigma \in S_n}1 = n!.
\end{align}

\subsection{Calculation of \(\mathbb{E}[\Per(B_{T,V})^2\Per(B_{T',V'})^2]\)}
\label{subapp:avg_per_22}
Let \(B \sim \mathcal{N}(0,1)^{n\times n}\), and choose \(T,V,T',V' \subseteq [n]\) such that \(|T|=|V|=|T'|=|V'|= m\) with \(|T \cap T'| = j\) and \(|V \cap V'| = k\). We want to compute
\begin{align}
    \mathbb{E}[\Per(B_{T,V})^2\Per(B_{T',V'})^2].
\end{align}
Let \(P(T,V)\) be the set of bijections from \(T\) to \(V\). Then \(\Per(B_{T,V})\) can be written as
\begin{align}
    \Per(B_{T,V}) = \sum_{\sigma \in P(T,V)}\prod_{i \in T}B_{i \sigma(i)}.
\end{align}
Then
\begin{align}
    \mathrm{Per}(B_{T,V})^2 \Per(B_{T',V'})^2 = \sum_{\substack{\sigma_1,\sigma_2 \in P(T,V) \\ \sigma_3,\sigma_4 \in P(T',V')}} \prod_{o \in T}B_{o\sigma_1(o)}B_{o\sigma_{2}(o)}\prod_{p \in T'}B_{p\sigma_3(p)}B_{p\sigma_4(p)} \nonumber
    \\ = \sum_{\substack{\sigma_1,\sigma_2 \in P(T,V) \\ \sigma_3,\sigma_4 \in P(T',V')}}\prod_{i \in T\cap T'}B_{i\sigma_1(i)}B_{i\sigma_2(i)}B_{i\sigma_3(i)}B_{i\sigma_4(i)} \prod_{o \in T\setminus T'}B_{o\sigma_1(o)}B_{o\sigma_2(o)}\prod_{p \in T'\setminus T}B_{p\sigma_3(p)}B_{p\sigma_4(p)}.
\end{align}
Therefore, its average can be written as
\begin{multline}
    \mathbb{E}[\mathrm{Per}(B_{T,V})^2 \Per(B_{T',V'})^2] \\ 
    = \sum_{\substack{\sigma_1,\sigma_2 \in P(T,V) \\ \sigma_3,\sigma_4 \in P(T',V')}}\prod_{i \in T\cap T'}\mathbb{E}\left[B_{i\sigma_1(i)}B_{i\sigma_2(i)}B_{i\sigma_3(i)}B_{i\sigma_4(i)} \right]\prod_{o \in T\setminus T'}\mathbb{E}\left[B_{o\sigma_1(o)}B_{o\sigma_2(o)}\right]\prod_{p \in T'\setminus T}\mathbb{E}\left[B_{p\sigma_3(p)}B_{p\sigma_4(p)}\right] \\
    =  \sum_{\substack{\sigma_1,\sigma_2 \in P(T,V) \\ \sigma_3,\sigma_4 \in P(T',V')}}\prod_{i \in T\cap T'}\mathbb{E}\left[B_{i\sigma_1(i)}B_{i\sigma_2(i)}B_{i\sigma_3(i)}B_{i\sigma_4(i)} \right]\left(\prod_{o \in T\setminus T'}\delta_{\sigma_1(o)\sigma_2(o)}\right)\left(\prod_{p \in T'\setminus T}\delta_{\sigma_3(p)\sigma_4(p)}\right).
\end{multline}

Consider the product term with \(i \in T\cap T'\). For \(\mathbb{E}[B_{i\sigma_1(i)}B_{i\sigma_2(i)}B_{i\sigma_3(i)}B_{i\sigma_4(i)}]\) to be nonzero, the four values \(\sigma_j(i)\) must coincide in two pairs, or all four must coincide, since the odd moments of \(B_{ij}\) vanish. There are four cases giving a nonzero average:
\begin{enumerate}
    \item \(\sigma_1(i) = \sigma_2(i)\), \(\sigma_3(i) = \sigma_4(i)\) and \(\sigma_1(i) \neq \sigma_3(i)\) gives \(\mathbb{E}[B_{i\sigma_1(i)}B_{i\sigma_2(i)}B_{i\sigma_3(i)}B_{i\sigma_4(i)}]=1\).
    \item \(\sigma_1(i) = \sigma_3(i)\), \(\sigma_2(i) = \sigma_4(i)\) and \(\sigma_1(i) \neq \sigma_2(i)\) gives \(\mathbb{E}[B_{i\sigma_1(i)}B_{i\sigma_2(i)}B_{i\sigma_3(i)}B_{i\sigma_4(i)}]=1\).
    \item \(\sigma_1(i) = \sigma_4(i)\), \(\sigma_2(i) = \sigma_3(i)\) and \(\sigma_1(i) \neq \sigma_3(i)\) gives \(\mathbb{E}[B_{i\sigma_1(i)}B_{i\sigma_2(i)}B_{i\sigma_3(i)}B_{i\sigma_4(i)}]=1\).
    \item \(\sigma_1(i) =\sigma_2(i) = \sigma_3(i) = \sigma_4(i)\) gives \(\mathbb{E}[B_{i\sigma_1(i)}B_{i\sigma_2(i)}B_{i\sigma_3(i)}B_{i\sigma_4(i)}]=3\).
\end{enumerate}
We define \(a := \{12|34\}\), \(b := \{13|24\}\), and \(c:= \{14|23\}\), where, for each \(i \in T \cap T'\), \(\{pq|rs\}\) denotes the case \(\sigma_{p}(i) = \sigma_{q}(i)\) and \(\sigma_{r}(i) = \sigma_{s}(i)\). Since there are three types \(a\), \(b\), and \(c\), the value \(3\) in the fourth case is precisely the number of types: if all \(\sigma_j(i)\) are the same, the case can be counted as each of \(a\), \(b\), and \(c\). Therefore, every nonzero contribution for each row \(i \in T \cap T'\) is counted exactly once by assigning one of the labels \(a\), \(b\), \(c\). Note that if \(i \in T \cap T'\) satisfies either \(b\) or \(c\), then \(\sigma_1(i)\) and \(\sigma_2(i)\) must be chosen in \(V \cap V'\). Let \( n_a, n_b, n_c \geq 0\) be the numbers of \(i \in T \cap T'\) of type \(a\), \(b\) and \(c\), respectively. Then \(n_a + n_b + n_c = j\) with \(s:=n_b + n_c \leq k\).

Fix \(s\), \((n_a,n_b,n_c)\), and a subset \(S = S_b \cup S_c \subseteq T \cap T'\) in which all \(i \in S_b\) and \(i \in S_c\) are rows of type \(b\) and \(c\), respectively. Since \(\sigma_1(S) \subseteq V \cap V'\), the number of \(\sigma_1\) satisfying these conditions is \(\frac{k!}{(k-s)!}(m-s)!\). Once \(\sigma_1\) is chosen, then \(\sigma_2(i) = \sigma_1(i)\) for \(i \notin S\). Since \(\sigma_2(S_b)\) and \(\sigma_2(S_c)\) must be \(\sigma_1(S_b)\) and \(\sigma_1(S_c)\), respectively (otherwise \(\sigma_3\) and \(\sigma_4\) would not be bijections), the number of possible \(\sigma_2\) is \(n_b! n_c!\). Given \(\sigma_1\) and \(\sigma_2\), \(\sigma_3\) is determined on \(S\) (\(\sigma_3=\sigma_1\) on \(S_b\) and \(\sigma_3=\sigma_2\) on \(S_c\)) and is an arbitrary bijection from \(T'\setminus S\) onto \(V'\setminus\sigma_1(S)\), where it coincides with \(\sigma_4\). Hence the number of \(\sigma_3\) is \((m-s)!\), and \(\sigma_4\) is completely determined by the other \(\sigma\)'s. For a fixed \(s\) and \((n_a,n_b,n_c)\), \(n_a = j-s\) and the number of \(S\) is \(j!/[(j-s)!n_b!n_c!]\). Therefore, the number of possible \(\sigma\)'s is
\begin{multline}
   \sum_{\substack{0 \leq n_b,n_c \\ n_b + n_c = s}}\frac{j!}{(j-s)!n_b!n_c!}n_b!n_c!\frac{k!}{(k-s)!}[(m-s)!]^2
   =
   \\\sum_{\substack{0 \leq n_b,n_c \\ n_b + n_c = s}}\frac{j!}{(j-s)!}\frac{k!}{(k-s)!}[(m-s)!]^2
   =
   (s+1)\frac{j!}{(j-s)!}\frac{k!}{(k-s)!}[(m-s)!]^2.
\end{multline}
Therefore,
\begin{multline}
    \mathbb{E}[\Per(B_{T,V})^2\Per(B_{T',V'})^{2}] = \sum_{s=0}^{\min(j,k)}(s+1)\frac{j!}{(j-s)!}\frac{k!}{(k-s)!}[(m-s)!]^2 \\= \sum_{s=0}^{m}(s+1)\frac{j!}{(j-s)!}\frac{k!}{(k-s)!}[(m-s)!]^2.
\end{multline}
In the sum, \(\min(j,k)\) can be replaced by \(m\), because one of \(j!/(j-s)! = \prod_{l=0}^{s-1}(j-l)\) or \(k!/(k-s)! = \prod_{l=0}^{s-1}(k-l)\) becomes zero if \(s > \min(j,k)\). 

\subsection{Sum of the squared permanents of submatrices}
\label{subapp:sum_perm}
Let \(B \sim \mathcal{N}(0,1)^{n \times n}\) and \(S_m = \sum_{|T|=|V|=m}\mathrm{Per}(B_{T,V})^2\). We derive the average and the variance of \(S_m\). First, since there are \(\binom{n}{m}^2\) pairs \((T,V)\), the average becomes
\begin{align}
    \mathbb{E}[S_m] = \sum_{T,V}\mathbb{E}[\Per(B_{T,V})^2] = \sum_{T,V}m! = \binom{n}{m}^2m!.
\end{align}
By Appendix~\ref{subapp:avg_per_22}, the variance of \(S_m\) is
\begin{align}
    \mathrm{Var}(S_m) = \mathbb{E}[S_m^2] - \mathbb{E}[S_m]^2 &= \sum_{T,V,T',V'}\left(\mathbb{E}[\Per(B_{T,V})^2\Per(B_{T',V'})^2] - \mathbb{E}[\Per(B_{T,V})^2]\mathbb{E}[\Per(B_{T',V'})^2]\right) \nonumber\\
    &= \sum_{T,V,T',V'}\left(\sum_{s=1}^{m}(s+1)\frac{j!}{(j-s)!}\frac{k!}{(k-s)!}[(m-s)!]^2\right),
\end{align}
where \(j = |T \cap T'|\) and \(k= |V \cap V'|\) depend on \((T,V,T',V')\). The \(s=0\) term equals \((m!)^2\) and cancels against \(\mathbb{E}[\Per(B_{T,V})^2]\mathbb{E}[\Per(B_{T',V'})^2]\). Since the inner sum over \((T',V')\) depends on \((T,V)\) only through the overlaps \((j,k)\), and the number of \((T',V')\) with given \((j,k)\) does not depend on the choice of \((T,V)\), the inner sum takes the same value for every \((T,V)\). Hence we may fix \(T\) and \(V\) with factor \(\binom{n}{m}^2\):
\begin{align}
    \sum_{T,V,T',V'}\left(\sum_{s=1}^{m}(s+1)\frac{j!}{(j-s)!}\frac{k!}{(k-s)!}[(m-s)!]^2\right) &= \binom{n}{m}^2\sum_{T',V'}\left(\sum_{s=1}^{m}(s+1)\frac{j!}{(j-s)!}\frac{k!}{(k-s)!}[(m-s)!]^2\right) \nonumber \\ &=\binom{n}{m}^2\sum_{s=1}^{m}(s+1)\left(\sum_{T',V'}\frac{j!}{(j-s)!}\frac{k!}{(k-s)!}\right)[(m-s)!]^2.
\end{align}
We now carry out the sum over \(T',V'\) directly in terms of \(j\) and \(k\). The number of \(T'\) with \(|T \cap T'| = j\) is \(\binom{m}{j}\binom{n-m}{m-j}\), and similarly for \(V'\) with \(|V \cap V'| = k\).
\begin{multline}
    \sum_{T',V'}\frac{j!}{(j-s)!}\frac{k!}{(k-s)!} = \sum_{j,k=0}^{m}\binom{m}{j}\binom{n-m}{m-j}\frac{j!}{(j-s)!}\binom{m}{k}\binom{n-m}{m-k}\frac{k!}{(k-s)!}
    \\= \left[\sum_{j=0}^{m}\binom{m}{j}\binom{n-m}{m-j}\frac{j!}{(j-s)!}\right]\cdot \left[\sum_{k=0}^{m}\binom{m}{k}\binom{n-m}{m-k}\frac{k!}{(k-s)!}\right] = \left[\sum_{j=0}^{m}\binom{m}{j}\binom{n-m}{m-j}\frac{j!}{(j-s)!}\right]^2.
\end{multline}

By Vandermonde's identity,
\begin{multline}
    \sum_{j=0}^{m}\binom{m}{j}\binom{n-m}{m-j}\frac{j!}{(j-s)!} =  \frac{m!}{(m-s)!}\sum_{j=0}^{m}\binom{m-s}{j-s}\binom{n-m}{m-j} 
   =\frac{m!}{(m-s)!}\sum_{j=s}^{m}\binom{m-s}{j-s}\binom{n-m}{m-j}\\ =\frac{m!}{(m-s)!}\sum_{t=0}^{m-s}\binom{m-s}{t}\binom{n-m}{m-s-t} = \frac{m!}{(m-s)!}\binom{n-s}{m-s}.
\end{multline}

Therefore,
\begin{align}
    \mathrm{Var}(S_m) = \binom{n}{m}^2 \sum_{s=1}^m (s+1)\frac{(m!)^2}{(m-s)!^2}\binom{n-s}{m-s}^2(m-s)!^2 = \binom{n}{m}^4(m!)^2\sum_{s=1}^{m}(s+1)\left(\frac{m!(n-s)!}{n!(m-s)!}\right)^2.
\end{align}

Then the relative variance \(\mathrm{Var}(S_m)/\mathbb{E}[S_m]^2\) becomes
\begin{align}
    \frac{\mathrm{Var}(S_m)}{\mathbb{E}[S_m]^2} = \sum_{s=1}^{m}(s+1)\left(\frac{m!(n-s)!}{n!(m-s)!}\right)^2 = \sum_{s=1}^{m}(s+1)\prod_{l=0}^{s-1}\left(\frac{m-l}{n-l}\right)^2.
\end{align}
Since \((m-l)/(n-l) \leq m/n\) for \(0 \leq l \leq m \leq n\), the relative variance is bounded above by 
\begin{align}
    \frac{\mathrm{Var}(S_m)}{\mathbb{E}[S_m]^2} \leq \sum_{s=1}^{\infty}(s+1)\left(\frac{m}{n}\right)^{2s} = \frac{(m^2/n^2)(2-m^2/n^2)}{(1-m^2/n^2)^2}.
\end{align}

\subsection{Calculation of \(\mathbb{E}[\Haf(A)^2]\)}
\label{app:avg_haf_2}
For a perfect matching \(p \in \mathrm{PMP}_{2n}\), we align its pairs in the canonical order: \(p = \{(v_i,w_i)\}_{i=1}^{n}\) with \(v_i < w_i\) and \(v_i < v_{i+1}\). For \(p_j\), we denote its pairs by \((v_i^{(j)},w_i^{(j)})\). Then
\begin{align}
    \Haf(A)^2 = \sum_{p_1,p_2 \in \mathrm{PMP}_{2n}}\prod_{i=1}^{n}A_{v_i^{(1)}w_i^{(1)}}A_{v_i^{(2)}w_i^{(2)}}.
\end{align}
The average value is
\begin{align}
    \mathbb{E}[\Haf(A)^2] = \sum_{p_1,p_2 \in \mathrm{PMP}_{2n}}\mathbb{E}\left[\prod_{i=1}^{n} A_{v_i^{(1)}w_i^{(1)}}A_{v_i^{(2)}w_i^{(2)}}\right].
\end{align}

Since the pairs within a perfect matching are distinct entries of \(A\), a nonzero contribution in Wick's theorem must pair each \(A_{v_i^{(1)}w_i^{(1)} }\) with \(A_{v_{\sigma(i)}^{(2)}w_{\sigma(i)}^{(2)} }\) for some \(\sigma \in S_n\), and each factor is nonzero only if \(\left(v_i^{(1)},w_i^{(1)}\right) = \left(v_{\sigma(i)}^{(2)},w_{\sigma(i)}^{(2)}\right)\). Hence, every pair of \(p_1\) must belong to \(p_2\), which forces \(p_1 = p_2\). In this case the canonical orders of \(p_1\) and \(p_2\) coincide, so only \(\sigma = \mathrm{id}\) contributes, with value \(1\). Therefore
\begin{align}
    \mathbb{E}\left[\Haf(A)^2\right] = \sum_{p_1,p_2 \in \mathrm{PMP}_{2n}}\mathbb{E}\left[\prod_{i=1}^n A_{v_i^{(1)}w_i^{(1)}}A_{v_i^{(2)}w_i^{(2)} }\right] =\sum_{p_1,p_2\in\mathrm{PMP}_{2n}}\delta_{p_1,p_2} = \sum_{p \in \mathrm{PMP}_{2n}}1 = (2n-1)!!.
\end{align}

\subsection{Calculation of \(\mathbb{E}[\Haf(A_S)^2\Haf(A_{S'})^2]\)}
\label{subapp:avg_haf_22}
Let \(A \sim \mathcal{N}_{\mathrm{sym}}(0,1)^{2n \times 2n}\), and choose \(S,S' \subseteq [2n]\) such that \(|S|= |S'|=2m\) with \(|S \cap S'| = j\). We want to compute
\begin{align}
    \mathbb{E}[\Haf(A_S)^2\Haf(A_{S'})^2].
\end{align}
Let \(P(S)\) be the set of perfect matchings of \(S\). In this section, for a perfect matching \(p \in P(S)\) we write \(p = \{e_1,\dots,e_m\}\) with \(e_i = (v_i,w_i)\) in the canonical order, and for \(e = (v,w)\) we write \(A_e := A_{vw}\). Then
\begin{align}
    \mathbb{E}[\Haf(A_S)^2\Haf(A_{S'})^2] = \sum_{\substack{p_1,p_2 \in P(S) \\ p_3,p_4 \in P(S')}}\mathbb{E}\left[\prod_{e^{(1)} \in p_1}A_{e^{(1)}}\prod_{e^{(2)}\in p_2}A_{e^{(2)}}\prod_{e^{(3)} \in p_3}A_{e^{(3)}}\prod_{e^{(4)} \in p_4}A_{e^{(4)}}\right].
\end{align}
By Wick's theorem, each summand equals the number of ways to partition its \(4m\) factors into pairs of equal entries, and hence vanishes unless every edge appears an even number of times among \(p_1,\dots,p_4\). Each pair \(e^{(1)} \in p_1\) must be contained in exactly one of \(p_2\), \(p_3\), \(p_4\), or in all of them. As in Appendix~\ref{subapp:avg_per_22}, we define the type of a pair \(e^{(1)}\) by \(a\), \(b\), or \(c\) when it belongs to \(p_2\), \(p_3\), or \(p_4\), respectively. If it belongs to all of them, any of the three types may be assigned, which accounts for the factor \(3!!=3\) from Wick's theorem. Note that if a pair \(e^{(1)} = (v^{(1)},w^{(1)})\) is of type \(b\) or \(c\), then it belongs to a perfect matching of \(S'\), so \(v^{(1)},w^{(1)} \in S \cap S'\). Let \(n_a, n_b,n_c \geq 0\) be the numbers of pairs \(e^{(1)}\in p_1\) of type \(a\), \(b\), and \(c\), respectively. Then \(n_a+n_b+n_c=m\) with \(s:=n_b+n_c \leq \lfloor j/2\rfloor\).

Fix \(s\) and \((n_a,n_b,n_c)\). For \(p_1\), there are \(\binom{j}{2s}\) ways to choose \(2s\) elements of \(S \cap S'\) and \((2s-1)!!\) ways to choose a perfect matching on them, which gives the \(s\) pairs of type \(b\) or \(c\). Then there are \(\binom{s}{n_b}\) ways to choose \(n_b\) of them to be of type \(b\), and the rest are of type \(c\). The remaining \(2m-2s\) elements of \(S\) are matched by the pairs of type \(a\), which can be chosen in \((2m-2s-1)!!\) ways. Hence the number of such choices is \(\binom{j}{2s}(2s-1)!!\binom{s}{n_b}(2m-2s-1)!!\).

Once \(p_1\) and the types of its pairs are fixed, let \(E_b\) and \(E_c\) be the sets of elements of the pairs \(e^{(1)}=(v^{(1)},w^{(1)})\) of type \(b\) and \(c\), respectively, so that \(|E_b|=2n_b\) and \(|E_c|=2n_c\). Then
\begin{enumerate}
    \item the \(m-s\) pairs of type \(a\) belong to \(p_2\), and the remaining \(s\) pairs of \(p_2\) cover \(E_b \cup E_c\).
    \item the \(n_b\) pairs of type \(b\) belong to \(p_3\), and the remaining \(m-n_b\) pairs of \(p_3\) cover \(S' \setminus E_b\).
    \item the \(n_c\) pairs of type \(c\) belong to \(p_4\), and the remaining \(m-n_c\) pairs of \(p_4\) cover \(S' \setminus E_c\).
\end{enumerate}
For \(p_2\), each remaining pair \(e^{(2)} \in p_2\) must belong to either \(p_3\) or \(p_4\). Thus, a remaining pair \(e^{(2)} = (v^{(2)},w^{(2)})\) is allowed only when \(v^{(2)},w^{(2)} \in E_b\), in which case \(e^{(2)} \in p_4\), or \(v^{(2)},w^{(2)} \in E_c\), in which case \(e^{(2)} \in p_3\), since otherwise \(e^{(2)}\) belongs to neither \(p_3\) nor \(p_4\). Therefore, there are \((2n_b-1)!!(2n_c-1)!!\) ways to determine the remaining pairs of \(p_2\). Once \(p_2\) is chosen, the \(n_c\) pairs of \(p_3\) on \(E_c\) and the \(n_b\) pairs of \(p_4\) on \(E_b\) are also determined, so the remaining \(m-n_b-n_c = m-s\) pairs of \(p_3\) and \(p_4\) covering \(S'\setminus(E_b \cup E_c)\) must coincide. There are \((2m-2s-1)!!\) ways to determine them. Therefore, the number of possible \(p\)'s is  
\begin{align}
    \binom{j}{2s}(2s-1)!![(2m-2s-1)!!]^2\sum_{\substack{0 \leq n_b,n_c \\ n_b + n_c = s}}\binom{s}{n_b}(2n_b-1)!!(2n_c-1)!!.
\end{align}
Note that
\begin{align}
    \sum_{\substack{0 \leq n_b,n_c \\ n_b + n_c = s}}\binom{s}{n_b}(2n_b-1)!!(2n_c-1)!! = s! [x^s](1-2x)^{-1} = s![x^s]\left(\sum_{l=0}^\infty 2^lx^l\right) = (2s)!!.
\end{align}
Therefore,
\begin{align}
    \mathbb{E}[\Haf(A_S)^2\Haf(A_{S'})^2] = \sum_{s=0}^{\lfloor j/2\rfloor}\frac{j!}{(j-2s)!}[(2m-2s-1)!!]^2 = \sum_{s=0}^{m}\frac{j!}{(j-2s)!}[(2m-2s-1)!!]^2.
\end{align}
In the sum, \(\lfloor j/2 \rfloor\) can be replaced by \(m\), because \(j!/(j-2s)! = \prod_{l=0}^{2s-1}(j-l)\) becomes zero if \(s > \lfloor j/2 \rfloor\).

\subsection{Sum of the squared hafnians of submatrices}
\label{subapp:sum_haf}
Let \(A \sim \mathcal{N}_{\mathrm{sym}}(0,1)^{2n \times 2n}\) and \(S_m^H = \sum_{|S| = 2m}\Haf(A_S)^2\). We derive the average and the variance of \(S_m^{H}\). First, since there are \(\binom{2n}{2m}\) subsets \(S\), the average becomes
\begin{align}
    \mathbb{E}[S_m^H] = \sum_{S}\mathbb{E}[\Haf(A_S)^2] = \binom{2n}{2m}(2m-1)!!.
\end{align}
By Appendix~\ref{subapp:avg_haf_22}, the variance of \(S_m^H\) is
\begin{align}
    \mathrm{Var}(S_m^H) = \mathbb{E}[(S_m^H)^2] - \mathbb{E}[S_m^H]^2 &= \sum_{S,S'}\left(\mathbb{E}[\Haf(A_S)^2\Haf(A_{S'})^2] - \mathbb{E}[\Haf(A_S)^2]\mathbb{E}[\Haf(A_{S'})^2]\right) \nonumber
    \\&=\sum_{S,S'}\left(\sum_{s=1}^m\frac{j!}{(j-2s)!}[(2m-2s-1)!!]^2\right),
\end{align}
where \(j= |S \cap S'|\) depends on \((S,S')\). The \(s=0\) term equals \([(2m-1)!!]^2\) and cancels against \(\mathbb{E}[\Haf(A_S)^2]\mathbb{E}[\Haf(A_{S'})^2]\). As in the permanent case, we fix \(S\) with factor \(\binom{2n}{2m}\):
\begin{align}
    \sum_{S,S'}\left(\sum_{s=1}^m\frac{j!}{(j-2s)!}[(2m-2s-1)!!]^2\right) &= \binom{2n}{2m}\sum_{S'}\left(\sum_{s=1}^m\frac{j!}{(j-2s)!}[(2m-2s-1)!!]^2\right) \nonumber\\
    &=\binom{2n}{2m}\sum_{s=1}^m\left(\sum_{S'}\frac{j!}{(j-2s)!}\right)[(2m-2s-1)!!]^2.
\end{align}
We now carry out the sum over \(S'\) in terms of \(j\). The number of \(S'\) with \(|S \cap S'| = j\) is \(\binom{2m}{j}\binom{2n-2m}{2m-j}\).
\begin{align}
    \sum_{S'}\frac{j!}{(j-2s)!} = \sum_{j=0}^{2m}\binom{2m}{j}\binom{2n-2m}{2m-j}\frac{j!}{(j-2s)!}.
\end{align}
By Vandermonde's identity,
\begin{align}
    \sum_{j=0}^{2m}\binom{2m}{j}\binom{2n-2m}{2m-j}\frac{j!}{(j-2s)!} = \frac{(2m)!}{(2m-2s)!}\sum_{j=0}^{2m}\binom{2m-2s}{j-2s}\binom{2n-2m}{2m-j} = \frac{(2m)!}{(2m-2s)!}\sum_{j=2s}^{2m}\binom{2m-2s}{j-2s}\binom{2n-2m}{2m-j} \nonumber
    \\ = \frac{(2m)!}{(2m-2s)!}\sum_{t=0}^{2m-2s}\binom{2m-2s}{t}\binom{2n-2m}{2m-t-2s} = \frac{(2m)!}{(2m-2s)!}\binom{2n-2s}{2m-2s}.
\end{align}
Therefore,
\begin{multline}
    \mathrm{Var}(S_m^H) = \binom{2n}{2m}\sum_{s=1}^{m}\frac{(2m)!}{(2m-2s)!}\binom{2n-2s}{2m-2s}[(2m-2s-1)!!]^2 \\= \binom{2n}{2m}^2\sum_{s=1}^{m}\left[\frac{(2m)!}{(2m-2s)!}\right]^2\frac{(2n-2s)!}{(2n)!}[(2m-2s-1)!!]^2.
\end{multline}

Then the relative variance \(\mathrm{Var}(S_m^H)/\mathbb{E}[S_m^H]^2\) becomes
\begin{align}
    \frac{\mathrm{Var}(S_m^H)}{\mathbb{E}[S_m^H]^2} = \sum_{s=1}^{m}\left[\frac{(2m)!}{(2m-2s)!}\right]^2\frac{(2n-2s)!}{(2n)!}\left[\frac{(2m-2s-1)!!}{(2m-1)!!}\right]^2
    =\sum_{s=1}^{m}\prod_{l=0}^{s-1}\frac{(2m-2l)^2}{(2n-2l)(2n-2l-1)}.
\end{align}
For \(0 \leq l \leq m <n\), \((2m-2l)^2/[(2n-2l)(2n-2l-1)] \leq 2m^2/[n(2n-1)] <1\), so the relative variance is bounded above by
\begin{align}
    \frac{\mathrm{Var}(S_m^H)}{\mathbb{E}[S_m^H]^2} \leq \sum_{s=1}^{\infty}\left[\frac{2m^2}{n(2n-1)}\right]^s = \frac{2m^2}{n(2n-1)-2m^2}.
\end{align}

\section{Evidence for Conjectures~\ref{conj:SPGC} and \ref{conj:SHGC}}
\label{app:evidence}
In this section, we give evidence for Conjectures~\ref{conj:SPGC} and \ref{conj:SHGC} by showing that exactly computing the squared permanent of a real Gaussian matrix and the squared hafnian of a real symmetric Gaussian matrix with \(m\) drawn uniformly from \(I\) is \#P-hard on average. As in boson sampling~\cite{aaronson2011}, we use the Berlekamp--Welch algorithm~\cite{welch1986error,GEMMELL1992169}:

\begin{theorem}[Berlekamp--Welch algorithm]
    \label{thm:BW_algo}
    Let \(q(t)\) be a degree at most \(d\) polynomial. Suppose we are given \(L\) pairs \((t_i,y_i)\) with distinct \(t_i\) such that \(y_i = q(t_i)\) for more than \(\frac{L+d}{2}\) of them. Then \(q(t)\) can be reconstructed in \(\poly(L,d)\) deterministic time.
\end{theorem}

\subsection{Evidence for Conjecture~\ref{conj:SPGC}}
\label{subapp:balanced_evidence}

\begin{lemma}
    \label{lemm:balanced_dist}
    For \(V \in \mathbb{R}^{m \times m}\), let \(\mathcal{G}(V)\) denote the distribution of \(V+X\) with \(X \sim \mathcal{N}(0,1)^{m \times m}\). Then
    \begin{align}
        \|\mathcal{G}(V) - \mathcal{N}(0,1)^{m \times m}\| \leq \|V\|_F.
    \end{align}
\end{lemma}
\begin{proof}
    Regard \(\mathbb{R}^{m \times m}\) as \(\mathbb{R}^{m^2}\). Then \(\mathcal{G}(V) = \mathcal{N}(\vec{v},I)\) with \(\|\vec{v}\|_2=\|V\|_F=:\ell\). By the rotational invariance of the Gaussian distribution, the total variation distance is unaffected if we replace \(\vec{v}\) by any vector with the same \(2\)-norm. So let \(\vec{v}' = (\ell,0,\dots,0)\). Then
    \begin{align}
        \|\mathcal{G}(V) - \mathcal{N}(0,1)^{m \times m}\| &= \frac{1}{2}\int_{x_1,\dots,x_{m^2}=-\infty}^{\infty}\left|\frac{e^{-(x_1-\ell)^2/2}}{\sqrt{2\pi}}\frac{e^{-x_2^2/2}}{\sqrt{2\pi}}\cdots\frac{e^{-x_{m^2}^2/2}}{\sqrt{2\pi}} - \frac{e^{-x_1^2/2}}{\sqrt{2\pi}}\frac{e^{-x_2^2/2}}{\sqrt{2\pi}}\cdots\frac{e^{-x_{m^2}^2/2}}{\sqrt{2\pi}}\right|dx_1\cdots dx_{m^2} \nonumber
        \\ &=\frac{1}{2\sqrt{2\pi}}\int_{-\infty}^{\infty}\left|e^{-(x-\ell)^2/2} - e^{-x^2/2}\right|dx.
    \end{align}
    Here
    \begin{align}
        \int_{-\infty}^{\infty}|e^{-(x-\ell)^2/2} - e^{-x^2/2}|dx = \int_{\ell/2}^\infty\left(e^{-(x-\ell)^2/2} - e^{-x^2/2}\right)dx -\int_{-\infty}^{\ell/2}\left(e^{-(x-\ell)^2/2} - e^{-x^2/2}\right)dx \nonumber
        \\= 2\int_{\ell/2}^{\infty}\left(e^{-(x-\ell)^2/2}-e^{-x^2/2}\right)dx = 2\left[\int_{-\ell/2}^{\infty}e^{-x^2/2}dx - \int_{\ell/2}^{\infty}e^{-x^2/2}dx\right] = 2\int_{-\ell/2}^{\ell/2}e^{-x^2/2}dx \leq 2\ell.
    \end{align}
    Therefore,
    \begin{align}
        \|\mathcal{G}(V) - \mathcal{N}(0,1)^{m\times m}\| \leq \frac{\ell}{\sqrt{2\pi}} \leq \ell =\|V\|_F.
    \end{align}
\end{proof}

\begin{theorem}
     Let \(n = \poly(s)\), and let \(I \subseteq [n]\) be a subset with \(s \leq \min I\). Then for all \(\delta \geq 1/\poly(n)\), the following problem is \#P-hard: given \(m\) drawn uniformly from \(I\) and \(X\) drawn from \(\mathcal{N}(0,1)^{m \times m}\), output \(\Per(X)^2\) with probability at least \(\frac{3}{4} + \delta\).
\end{theorem}
\begin{proof}
    We first consider \(Y \in \{0,1\}^{s \times s}\). Since computing \(\Per(Y)\) is \#P-hard~\cite{Valiant1979}, so is computing \(\Per(Y)^2\).
    Assume there is an oracle \(\mathcal{O}\) such that
    \begin{align}
        \underset{\substack{m \sim \unif(I) \\ X \sim \mathcal{N}(0,1)^{m \times m}}}{\mathrm{Pr}} \left[\mathcal{O}(X) = \Per(X)^2\right] \geq \frac{3}{4} + \delta.
    \end{align}
    Draw \(m \sim \unif(I)\) and \(X \sim \mathcal{N}(0,1)^{m \times m}\). We define
\begin{align}
    X(t) := tY' + X,
\end{align}
where \(Y' = Y \oplus I_{m-s}\) with the identity matrix \(I_{m-s}\) of size \(m-s\), and
\begin{align}
    q(t) := \Per(X(t))^2.
\end{align}
Then \(q(t)\) is a real polynomial of degree at most \(2m\) and the coefficient of \(t^{2m}\) is \(\Per(Y')^2 = \Per(Y)^2\). Since \(X\sim \mathcal{N}(0,1)^{m \times m}\), \(X(t)\) is drawn from \(\mathcal{G}(tY')\), the distribution of \(tY' +X\) with \(X \sim \mathcal{N}(0,1)^{m \times m}\). By Lemma~\ref{lemm:balanced_dist}, the total variation distance between \(\mathcal{G}(tY')\) and \(\mathcal{N}(0,1)^{m \times m}\) is
\begin{align}
    \|\mathcal{G}(tY') -\mathcal{N}(0,1)^{m \times m}\| \leq \|tY'\|_F =t\|Y'\|_F \leq t\sqrt{s^2 + m} \leq t\sqrt{s^2 + \max I}.
\end{align}
Therefore,
\begin{align}
    \underset{\substack{m \sim \unif(I) \\ X \sim \mathcal{N}(0,1)^{m \times m}}}{\mathrm{Pr}} \left[\mathcal{O}(X(t)) = q(t)\right] \geq \frac{3}{4} +\delta - \|\mathcal{G}(tY') - \mathcal{N}(0,1)^{m \times m}\| \geq \frac{3}{4} +\delta - t\sqrt{s^2 + \max I}.
\end{align}
Let \( L := \lceil(2\max I)/\delta\rceil\) and \(t_l = l\delta/(2L\sqrt{s^2 + \max I})\) with \( l \in [L]\). Then
\begin{align}
    \underset{\substack{m \sim \unif(I) \\ X \sim \mathcal{N}(0,1)^{m \times m}}}{\mathrm{Pr}} \left[\mathcal{O}(X(t_l)) = q(t_l)\right] \geq \frac{3}{4} +\frac{\delta}{2}.
\end{align}
Let \(S\) be the set of \(t_l\) such that \(\mathcal{O}(X(t_l)) = q(t_l)\). Then the average number of \(t_l\) such that \(\mathcal{O}(X(t_l)) \neq q(t_l)\) is at most \(\left(\frac{1}{4} - \frac{\delta}{2}\right)L\), so by Markov's inequality,
\begin{align}
    \Pr\left[L-|S| \geq \left(\frac{1}{2} - \frac{\delta}{2}\right)L\right] \leq \frac{\frac{1}{4} - \frac{\delta}{2}}{\frac{1}{2} - \frac{\delta}{2}}\leq \frac{1}{2} - \frac{\delta}{2},
\end{align}
so
\begin{align}
    \mathrm{Pr}\left[|S| > \left(\frac{1}{2}+\frac{\delta}{2}\right)L\right] \geq \frac{1}{2} + \frac{\delta}{2}.
\end{align}

On the event \(|S| > \left(\frac{1}{2}+\frac{\delta}{2}\right)L\), we have  \( |S| > \frac{L}{2} + \max I \geq \frac{L+2m}{2}\) by the choice of \(L\), so the Berlekamp--Welch algorithm reconstructs \(q\) and hence we obtain \(\Per(Y)^2\) with probability at least \(\frac{1}{2} + \frac{\delta}{2}\). If we run this algorithm \(K = O(\delta^{-2}\log(1/\gamma))\) times with independent \(m\) and \(X\), then we obtain \(\Per(Y)^2\) with probability at least \(1- \gamma\) by taking the majority. Therefore, \(\Per(Y)^2\) is computed in \(\poly(n,1/\delta)\) time with the oracle \(\mathcal{O}\), so \(\mathrm{P}^{\#\mathrm{P}} \subseteq \mathrm{BPP}^{\mathcal{O}}\).
\end{proof}

\subsection{Evidence for Conjecture~\ref{conj:SHGC}}
\label{subapp:general_evidence}
\begin{lemma}
    \label{lemm:general_dist}
    For a symmetric matrix \(V \in \mathbb{R}^{2m \times 2m}\) with zero diagonal, let \(\mathcal{G}_{\mathrm{sym}}(V)\) denote the distribution of \(V+X\) with \(X \sim \mathcal{N}_{\mathrm{sym}}(0,1)^{2m \times 2m}\). Then
    \begin{align}
        \|\mathcal{G}_{\mathrm{sym}}(V) - \mathcal{N}_{\mathrm{sym}}(0,1)^{2m \times 2m}\| \leq \frac{\|V\|_F}{\sqrt{2}}.
    \end{align}
\end{lemma}
\begin{proof}
    By symmetry and zero diagonal, we can treat both \(\mathcal{N}_{\mathrm{sym}}(0,1)^{2m \times 2m}\) and \(\mathcal{G}_{\mathrm{sym}}(V)\) as the \(m(2m-1)\)-dimensional Gaussian vector consisting of the entries \((i,j)\) with \(i < j\). Then \(\mathcal{G}_{\mathrm{sym}}(V) = \mathcal{N}(\vec{v},I)\) with \(\|\vec{v}\|_2 = \|V\|_F/\sqrt{2} =: \ell\). As in the proof of Lemma~\ref{lemm:balanced_dist}, by the rotational invariance of the Gaussian distribution,
    \begin{align}
        \|\mathcal{G}_{\mathrm{sym}}(V) - \mathcal{N}_{\mathrm{sym}}(0,1)^{2m \times 2m}\| \nonumber \\ = \frac{1}{2(\sqrt{2\pi})^{m(2m-1)}}\int_{x_1,\dots,x_{m(2m-1)}=-\infty}^{\infty}|e^{-(x_1-\ell)^2/2}e^{-x_2^2/2}\cdots e^{-x_{m(2m-1)}^2/2} - e^{-x_1^2/2}\cdots e^{-x_{m(2m-1)}^2/2}|dx_1\cdots dx_{m(2m-1)} \nonumber
        \\ = \frac{1}{2\sqrt{2\pi}}\int_{-\infty}^{\infty}\left|e^{-(x-\ell)^2/2} - e^{-x^2/2}\right|dx \leq \frac{\ell}{\sqrt{2\pi}} \leq \ell = \|V\|_F/\sqrt{2}.
    \end{align}
\end{proof}
Note that if a symmetric matrix \(V \in \mathbb{R}^{2m \times 2m}\) with zero diagonal has the form 
\begin{align}
    V = \begin{pmatrix}
        O_m & W \\ W^{\top} & O_m
    \end{pmatrix},
\end{align}
where \(O_m\) is the \(m \times m\) zero matrix and \(W \in \mathbb{R}^{m \times m}\), then
\begin{align}
    \|V\|_F^2 = \sum_{i,j=1}^{2m}V_{ij}^2 = 2\sum_{1 \leq i<j \leq 2m}V_{ij}^2 = 2 \sum_{i,j=1}^{m}W_{ij}^2 = 2\|W\|_F^2,
\end{align}
so that \(\|V\|_F/\sqrt{2} = \|W\|_F\).

\begin{theorem}
     Let \(n = \poly(s)\), and let \(I \subseteq [n]\) be a subset with \(s \leq \min I\). Then for all \(\delta \geq 1/\poly(n)\), the following problem is \#P-hard: given \(m\) drawn uniformly from \(I\) and \(X\) drawn from \(\mathcal{N}_{\mathrm{sym}}(0,1)^{2m \times 2m}\), output \(\Haf(X)^2\) with probability at least \(\frac{3}{4} + \delta\).
\end{theorem}
\begin{proof}
    We first consider \(Y \in \{0,1\}^{s \times s}\). Since computing \(\Per(Y)\) is \#P-hard~\cite{Valiant1979}, so is computing \(\Per(Y)^2\).
    Assume there is an oracle \(\mathcal{O}\) such that
    \begin{align}
        \underset{\substack{m \sim \unif(I) \\ X \sim \mathcal{N}_{\mathrm{sym}}(0,1)^{2m \times 2m}}}{\mathrm{Pr}} \left[\mathcal{O}(X) = \Haf(X)^2\right] \geq \frac{3}{4} + \delta.
    \end{align}
    Draw \(m \sim \unif(I)\) and \(X \sim \mathcal{N}_{\mathrm{sym}}(0,1)^{2m \times 2m}\). We define
\begin{align}
    X(t) := tY'' + X,
\end{align}
where 
\begin{align}
    Y'' = \begin{pmatrix}
        O_m & Y' \\
        Y'^\top & O_m
    \end{pmatrix}
\end{align}
with the \(m \times m\) zero matrix \(O_m\), \(Y' = Y \oplus I_{m-s}\), and
\begin{align}
    q(t) := \Haf(X(t))^2.
\end{align}
Then \(q(t)\) is a real polynomial of degree at most \(2m\) and the coefficient of \(t^{2m}\) is \(\Haf(Y'')^2 = \Per(Y)^2\). Since \(X\sim \mathcal{N}_{\mathrm{sym}}(0,1)^{2m \times 2m}\), \(X(t)\) is drawn from \(\mathcal{G}_{\mathrm{sym}}(tY'')\), the distribution of \(tY'' +X\) with \(X \sim \mathcal{N}_{\mathrm{sym}}(0,1)^{2m \times 2m}\). By Lemma~\ref{lemm:general_dist}, the total variation distance between \(\mathcal{G}_{\mathrm{sym}}(tY'')\) and \(\mathcal{N}_{\mathrm{sym}}(0,1)^{2m \times 2m}\) is
\begin{align}
    \|\mathcal{G}_{\mathrm{sym}}(tY'') -\mathcal{N}_{\mathrm{sym}}(0,1)^{2m \times 2m}\| \leq \|tY''\|_F/\sqrt{2} =t\|Y'\|_F \leq t\sqrt{s^2 + m} \leq t\sqrt{s^2 + \max I}.
\end{align}
Therefore,
\begin{align}
    \underset{\substack{m \sim \unif(I) \\ X \sim \mathcal{N}_{\mathrm{sym}}(0,1)^{2m \times 2m}}}{\mathrm{Pr}} \left[\mathcal{O}(X(t)) = q(t)\right] \geq \frac{3}{4} +\delta - \|\mathcal{G}_{\mathrm{sym}}(tY'') - \mathcal{N}_{\mathrm{sym}}(0,1)^{2m \times 2m}\| \geq \frac{3}{4} +\delta - t\sqrt{s^2 + \max I}.
\end{align}
Let \( L := \lceil(2\max I)/\delta\rceil\) and \(t_l = l\delta/(2L\sqrt{s^2 + \max I})\) with \( l \in [L]\). Then
\begin{align}
    \underset{\substack{m \sim \unif(I) \\ X \sim \mathcal{N}_{\mathrm{sym}}(0,1)^{2m \times 2m}}}{\mathrm{Pr}} \left[\mathcal{O}(X(t_l)) = q(t_l)\right] \geq \frac{3}{4} +\frac{\delta}{2}.
\end{align}
Let \(S\) be the set of \(t_l\) such that \(\mathcal{O}(X(t_l)) = q(t_l)\). Then the average number of \(t_l\) such that \(\mathcal{O}(X(t_l)) \neq q(t_l)\) is at most \(\left(\frac{1}{4} - \frac{\delta}{2}\right)L\), so by Markov's inequality,
\begin{align}
    \Pr\left[L-|S| \geq \left(\frac{1}{2} - \frac{\delta}{2}\right)L\right] \leq \frac{\frac{1}{4} - \frac{\delta}{2}}{\frac{1}{2} - \frac{\delta}{2}}\leq \frac{1}{2} - \frac{\delta}{2},
\end{align}
so
\begin{align}
    \mathrm{Pr}\left[|S| > \left(\frac{1}{2}+\frac{\delta}{2}\right)L\right] \geq \frac{1}{2} + \frac{\delta}{2}.
\end{align}

On the event \(|S| > \left(\frac{1}{2}+\frac{\delta}{2}\right)L\), we have  \( |S| > \frac{L}{2} + \max I \geq \frac{L+2m}{2}\) by the choice of \(L\), so the Berlekamp--Welch algorithm reconstructs \(q\) and hence we obtain \(\Per(Y)^2\) with probability at least \(\frac{1}{2} + \frac{\delta}{2}\). If we run this algorithm \(K = O(\delta^{-2}\log(1/\gamma))\) times with independent \(m\) and \(X\), then we obtain \(\Per(Y)^2\) with probability at least \(1- \gamma\) by taking the majority. Therefore, \(\Per(Y)^2\) is computed in \(\poly(n,1/\delta)\) time with the oracle \(\mathcal{O}\), so \(\mathrm{P}^{\#\mathrm{P}} \subseteq \mathrm{BPP}^{\mathcal{O}}\).
\end{proof}

\bibliography{reference}

\end{document}